\PassOptionsToPackage{table}{xcolor}
\documentclass[sigconf, nonacm]{acmart}
\usepackage{adjustbox}
\usepackage{placeins}
\usepackage{multirow}
\usepackage{subcaption}

\usepackage{textcase}
\makeatletter
\expandafter\def\expandafter\@secfont\expandafter{\@secfont\MakeTextUppercase}
\makeatother

 \usepackage[table]{xcolor}

\begin{document}
\title{ENDOR: The Battle of Declarative Recall in Vector Search}

\author{Manos Chatzakis}
\orcid{0000-0001-5109-3700}
\affiliation{%
  \institution{Université Paris Cité}
  \country{}
}
\email{manos.chatzaki@gmail.com}

\author{Chao Zhang}
\orcid{0000-0003-4972-9380}
\affiliation{%
  \institution{Université Lyon 1}
  \country{}
}
\email{chao.zhang@univ-lyon1.fr}

\author{Renée J. Miller}
\orcid{0000-0002-1484-4787}
\affiliation{%
  \institution{University of Waterloo}
  \country{}
}
\email{rjmiller@uwaterloo.ca}

\author{Themis Palpanas}
\orcid{0000-0002-8031-0265}
\affiliation{%
  \institution{Université Paris Cité}
  \country{}
}
\email{themis@mi.parisdescartes.fr}

\begin{abstract}
Approximate Nearest Neighbor Search (ANNS) trades result quality for search time through static hyperparameters, such as $efSearch$ for $k$-NN graphs and $nProbe$ for inverted files (IVF), tuned to meet a recall target on average: hard queries fall below the target, while easy ones waste search effort.
Early termination-based declarative recall methods instead adaptively terminate individual queries to meet a user-declared recall target.
Existing methods have been evaluated in isolation, using different datasets, workloads, baselines, and aggregate measures that hide per-query behavior.
We present ENDOR, the first systematic benchmark of early termination-based declarative recall methods for ANNS, integrating state-of-the-art approaches for $k$-NN graphs and IVF and evaluating them beyond average recall.
We examine datasets of varying sizes, dimensionalities, and distance measures, across different values of $k$, recall targets, and workloads.
Our results reveal clear trade-offs: hardness-aware budget estimation and direct recall prediction achieve the best result quality, but typically sacrifice speed and may require longer preparation.
Patience-based methods achieve high throughput and low memory overheads, but lower result quality and require extensive tuning.
Geometry-based methods may require little to no preparation, but their performance varies significantly across datasets, distance measures, and workloads.
We distill guidelines for method selection based on deployment requirements, considering per-query quality, throughput, and preparation costs.
\end{abstract}

\maketitle

\pagestyle{plain}
\begingroup\small\noindent\raggedright\textbf{Artifact Availability:}\\
The source code, data, and/or other artifacts have been made available at \url{https://github.com/MChatzakis/ENDOR}.
\par\endgroup

\section{Introduction}
\label{sec:introduction}

Approximate Nearest Neighbor vector Search (ANNS) has become a fundamental operation in modern data management~\cite{DBLP:conf/wims/EchihabiZP20,pan2024vdmssurvey,wang2023bulletin}, powering applications such as semantic search~\cite{chatzakis2021rdfsim,sanca2023context}, dataset discovery~\cite{DBLP:journals/pvldb/FanWLZM23,DBLP:journals/pvldb/AbedjanEG25}, Text2SQL interfaces~\cite{hong2024sqlGenAI,tian2023sqlGenAI,deng2022sqlGenAIsurvey}, and Retrieval Augmented Generation (RAG)~\cite{lewis2020rag,li2022ragsurvey,gao2023ragsurvey, pariskv, zoomkv}.
Given a query vector, ANNS retrieves an approximation of its $k$ nearest neighbors ($k$-NN) in a high-dimensional vector collection, trading exactness for millisecond-scale response times~\cite{echihabi2020hydra1,echihabi2020hydra2}.
Its importance is evident in industry, where relational systems now support vector search~\cite{oracle_ai_vector_search,google_alloydb,aws_aurora_postgresql,pgvector,kuffo2026duckir} and dedicated vector databases have emerged~\cite{wang2021milvus,weaviate,pinecone}.
ANNS has also attracted significant academic interest, with numerous proposed indexes~\cite{han2023vdmssurvey,xie2023vdmssurvey,wang2023bulletin} based on \emph{$k$-NN graphs}~\cite{malkov2018hnsw,jayaram2019diskann,fu2017nsg,azizi2025benchmark} and \emph{inverted files (IVF)}~\cite{douze2024faiss,guo2020scann,chen2021spann}.

\begin{figure}[tb]
    \centering
    \includegraphics[width=0.95\columnwidth]{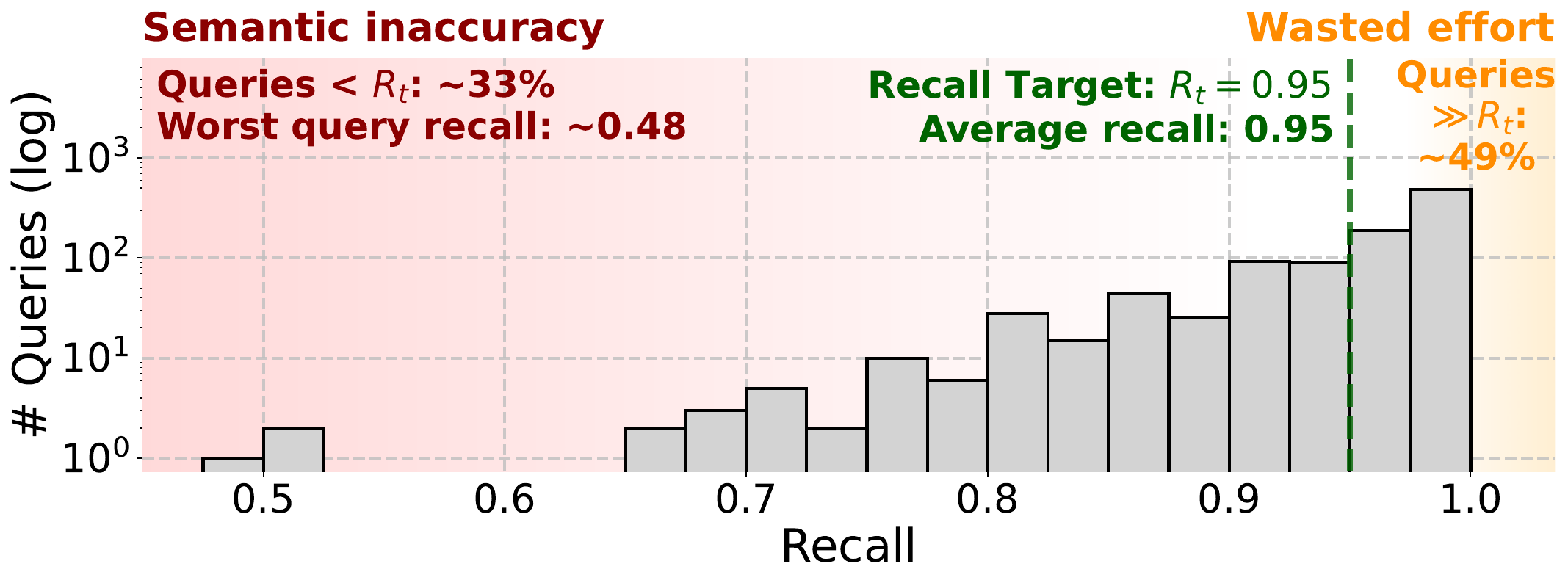}
    \vspace{-0.5cm}
    \caption{Recall distribution of 1K DEEP100M queries on HNSW for recall target $R_t=0.95$.
    The average recall equals the target, but applying the same $efSearch$ value to all queries leaves many queries below the target, while other queries significantly oversearch and waste effort.}
    \vspace{-0.5cm}
    \label{fig:recall-motivation}
\end{figure}

\noindent \textbf{The Cost of Static Search Hyperparameters.}
The effectiveness of an ANNS algorithm is judged along two competing axes: search quality, typically measured by \emph{recall} (the fraction of correctly retrieved $k$ nearest neighbors), and search time.
Indexes expose this trade-off through low-level search hyperparameters, such as $efSearch$ for $k$-NN graphs and $nProbe$ for IVF, which control search effort: larger values improve recall at the expense of latency, and vice versa.
Consequently, users must translate their recall requirements into hyperparameter values, typically by building a \emph{Recall to search Effort Mapping (REM)} over a representative tuning workload, either manually or using automated approaches~\cite{yang2024vdtuner,daulton2020mobo,sun2023containedtuning,ansel2014opentuner}.
This process is expensive, as each candidate configuration must be evaluated over the entire tuning workload, and repeated whenever the recall requirement changes.
More importantly, even a perfectly tuned REM meets the recall target only on average.
Since all queries use the same hyperparameter values, easy queries exceed the target, wasting search effort, while hard queries fall below it.
Figure~\ref{fig:recall-motivation} demonstrates this phenomenon for DEEP100M~\cite{babenko2016deep} on HNSW~\cite{malkov2018hnsw}, with REM tuned to achieve an average recall of exactly 0.95 across 1K queries.
As the figure shows, and prior work has repeatedly observed~\cite{chatzakis2025darth,chatzakis2026darthplus,zhang2026adaef,wang2025towardsrobustness,wang2026annie,chatzakis2026senate,chatzakis2026vectorsearchtutorial}, several queries oversearch, wasting effort and incurring unnecessary monetary costs, while a considerable fraction falls below the target, often by a large margin.
In applications such as RAG, these queries may retrieve semantically irrelevant context, even when workload-level measures suggest that the system satisfies its recall requirements.

\noindent \textbf{Declarative Recall.}
A query search that eventually reaches a high recall passes through all lower recall levels, with different queries progressing at very different speeds~\cite{li2020laet,chatzakis2025darth,chatzakis2026darthplus,chatzakis2026vader}.
\emph{Early termination} methods for ANNS exploit this observation:
instead of relying on a fixed search budget, they dynamically determine when enough work has been done for each individual query and terminate its search~\cite{chatzakis2026vectorsearchtutorial,chatzakis2026senate}.
Existing methods rely on various signals and strategies: geometry-based pruning rules or thresholds~\cite{chen2021spann, mohoney2025quake, zhang2023auncel, horchidan2025conann, zeng2025lira}, intermediate $k$-NN result stability with patience-based termination~\cite{busolin2024pee,teofili2025pip}, budget-estimation-based methods that predict a query-specific search budget~\cite{li2020laet, zheng2023pceivfpq, zhang2026adaef, wang2026annie, bae2026qbat}, and methods that directly predict the recall of a query during search~\cite{chatzakis2025darth, chatzakis2026darthplus}.
The ultimate goal of these methods is to provide \emph{declarative recall}~\cite{chatzakis2025darth}: the user declares a target recall $R_t$ per query, and the method aims to meet it with high probability at the lowest possible cost, eliminating hyperparameter tuning and optimizing search effort for individual queries.

\noindent \textbf{Problems.}
Despite the rapid growth of this area, it remains unclear how these methods compare.
First, each method has been evaluated in isolation, using different datasets, workloads, recall targets, and baselines, making results across papers hard to compare.
Second, methods differ substantially in their preparation requirements: some require extensive tuning, others train a model, and others can be deployed instantly.
These requirements are rarely explored in depth and have never been compared.
Third, most evaluations report average recall and \emph{queries per second (QPS)}, i.e., the very workload-level measures whose shortcomings motivate
declarative recall.
These measures reveal neither how many queries miss the target, how far the worst queries fall below it, nor how close the retrieved neighbors are to the true ones~\cite{patella2008annmeasures,chatzakis2025darth}.
Finally, little is known about how methods behave on queries harder than those seen during tuning or training, precisely where per-query adaptivity should matter most~\cite{zoumpatianos2015workloads,zoumpatianos2018workloads,ceccarello2025hardness,wang2024steiner}.

\noindent \textbf{ENDOR.}
In this paper, we present ENDOR, the first systematic benchmark of early termination-based declarative recall methods for ANNS.
ENDOR integrates state-of-the-art methods for $k$-NN graph and IVF indexes into a common framework, evaluating them under the same datasets, workloads, and configurations.
Beyond average recall and QPS, ENDOR evaluates per-query result quality, including distance-based measures~\cite{patella2008annmeasures}.
ENDOR measures workload-level quality using the ratio of queries missing the recall target, worst-1\% recall, and per-query recall deviation from the target.
Our evaluation uses six datasets of varying sizes, dimensionalities, and distance measures, across multiple recall targets.
We report results over increasing dataset sizes and progressively harder query workloads, also report each method's setup time.

\noindent \textbf{Contributions.}
We summarize our contributions as follows.

\noindent $\bullet$
We present ENDOR, an open-source benchmark for early termination-based declarative recall in ANNS, integrating state-of-the-art methods and a REM baseline on common IVF and $k$-NN graph indexes, with a unified pipeline for method preparation, workload execution, and quality evaluation.

\noindent $\bullet$
We survey state-of-the-art declarative recall methods, organizing them by supported index, type, preparation requirements (tuning and training), and design characteristics.

\noindent $\bullet$
We define an evaluation methodology complementing average recall and QPS with per-query measures (recall and relative distance error), workload-level measures (ratio of queries under the recall target (RQUT), worst-1\% recall, and recall deviation), and setup time.

\noindent $\bullet$
We conduct an extensive evaluation on six datasets across various configurations (Section~\ref{sec:experiments}), revealing clear performance trade-offs.
Budget-estimation methods incorporating query hardness and methods directly predicting recall from the search state achieve the best result quality, but typically sacrifice query speed and may require longer setup times.
In contrast, patience-based methods achieve high throughput and low memory overheads, but exhibit lower result quality and require extensive tuning.
Geometry-based methods may require little to no preparation, but their performance varies significantly across datasets, distance measures, and workloads.

\noindent $\bullet$
We distill practical guidelines for method selection and identify open research problems.
Despite the novelty of early termination-based declarative recall in ANNS, we show that some methods are mature enough for real-world applications and advocate their adoption as baselines or foundations for future ANNS methods, enabling more practical evaluations and faster research progress.

\section{Preliminaries}
\label{sec:preliminaries}

\subsection{Background}

\subsubsection{k-Nearest Neighbor Search (NNS)}
Given a collection of vectors $V$, a query $q$, a distance (or similarity) measure $D$, and a number $k$, $k$-Nearest Neighbor vector similarity Search (NNS) refers to the task of finding the $k$ most similar vectors (nearest neighbors) to $q$ in $V$, according to $D$.
The nearest neighbors can be exact~\cite{palpanas2019indexevolution,chatzakis2023odyssey,chatzakis2026odysseyplus,del2026daisy,echihabi2020hydra1,chatzakis2026tremor} or approximate~\cite{echihabi2020hydra2} (in the case of Approximate Nearest Neighbor vector Search, ANNS).
Approximate search, which is the focus of this paper, is evaluated using two key measures:
(i) \emph{search quality}, usually quantified by recall (the fraction of actual nearest neighbors correctly identified), and
(ii) \emph{search time}, i.e., the time required to answer the query.

\subsubsection{ANNS indexes.}
\begin{figure}[t]
  \centering
  \includegraphics[page=4, trim={0 0.1cm 10cm 0}, clip, width=\columnwidth]{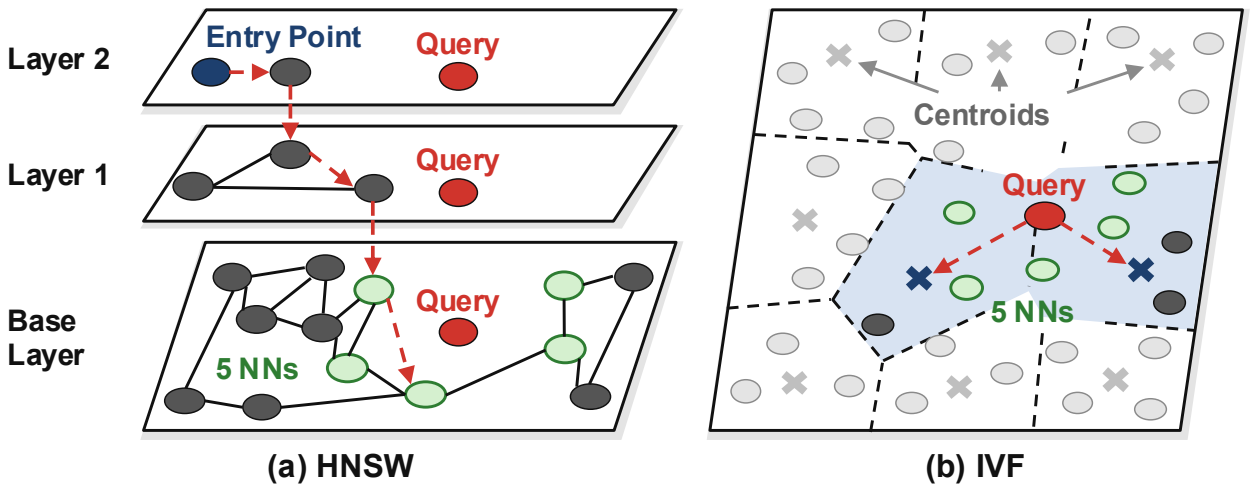}
  \vspace{-0.55cm}
  \caption{ANNS in (a) HNSW and (b) IVF.}
  \vspace{-0.5cm}
  \label{fig:indexes}
\end{figure}

ANNS tasks are efficiently addressed using specialized indexes~\cite{wang2023bulletin}, constructed over the vector collection $V$ to enable fast query answering.
The most widely used ANNS indexes are $k$-NN graphs, e.g., HNSW~\cite{malkov2018hnsw}, DiskANN~\cite{jayaram2019diskann}, and NSG~\cite{fu2017nsg}, and inverted files (IVF), such as FAISS-IVF~\cite{douze2024faiss} and ScaNN~\cite{guo2020scann}.
The $k$-NN graph index family creates a graph over $V$, representing vectors as nodes and edges as relationships reflecting proximity.
Although different variants adopt different graph construction strategies, the search process remains largely consistent, with graph traversal as the main operation.
To retrieve the nearest neighbors of a query, the search begins from a predefined entry point and proceeds greedily through the graph, exploring nodes progressively closer to the query, as shown in Figure~\ref{fig:indexes}(a) for an HNSW graph.
The extent of this search is controlled by the $efSearch$ parameter, which governs the trade-off between efficiency and accuracy: higher values improve retrieval quality at the cost of increased search time, and vice versa.
IVF methods cluster vectors into $nList$ partitions using $k$-means and retrieve the nearest neighbors by examining vectors belonging to the closest $nProbe$ partitions, as shown in Figure~\ref{fig:indexes}(b).
Similar to $efSearch$, $nProbe$ controls the trade-off between efficiency and accuracy at query time.

\subsubsection{Declarative Target Recall.}
Declarative recall was formalized in the DARTH early termination approach~\cite{chatzakis2025darth} and has been supported by several methods, e.g.,~\cite{mohoney2025quake,zhang2026adaef,chatzakis2026darthplus,zhang2023auncel,horchidan2025conann,wang2026annie}.
Declarative recall defines a novel ANNS interface supporting queries of the form $ANNS(q, I, k, R_t)$, where $q$ is the query vector, $I$ is the vector search index, $k$ is the number of nearest neighbors to retrieve, and $R_t$ is the declarative recall target.
The objective is to approximately retrieve the $k$ nearest neighbors of $q$ using $I$, achieving a recall of at least $R_t$ with high probability while minimizing search time.
We assume that $R_t$ is attainable by $I$.
This interface eliminates the need for extensive hyperparameter tuning, allowing users to directly declare their recall targets.
Although effectively implemented by several early termination methods, declarative recall is not naturally supported by all such methods, as some require separate tuning to derive a termination policy for each recall target~\cite{chen2021spann,zheng2023pceivfpq,bae2026qbat,busolin2024pee,zeng2025lira,teofili2025pip,li2020laet}.

\subsection{Related Work}

\subsubsection{Nearest Neighbor Vector Search Benchmarks}
There are several benchmarks on various aspects of NNS, spanning comparisons of different NNS algorithms and indexes for exact~\cite{echihabi2020hydra1} and approximate NNS~\cite{aumuller2020annbenchmarks, jaasaari2026vibe, simhadri2024bigannresults,echihabi2020hydra2}, structural design of $k$-NN graphs~\cite{azizi2025benchmark}, and filtered ANNS~\cite{zhang2026vecbench, lu2026depth}.
However currently, there is no systematic comparison of declarative recall approaches for ANNS.

\subsubsection{Declarative Recall Methods}
Recently, several methods that implement declarative recall for ANNS have been proposed, that base their implementation of early termination and adaptive query search.
Such methods are designed for $k$-NN graphs~\cite{wang2026annie, zhang2026adaef, teofili2025pip}, IVF indexes~\cite{chen2021spann, horchidan2025conann, mohoney2025quake, busolin2024pee, zhang2023auncel, zeng2025lira, zheng2023pceivfpq, bae2026qbat} or both~\cite{li2020laet, chatzakis2025darth, chatzakis2026darthplus}, as well as for filtered ANNS~\cite{chatzakis2026vader, xia2026e2e}.
These methods can either support declarative recall naturally (i.e., without specific tuning per recall target)~\cite{chatzakis2025darth, chatzakis2026darthplus, mohoney2025quake, zhang2023auncel, zhang2026adaef, horchidan2025conann, wang2026annie} or by requiring specific tuning per recall target to provide accurate early termination~\cite{li2020laet, zeng2025lira, chen2021spann, zheng2023pceivfpq, bae2026qbat, teofili2025pip, busolin2024pee}.
There have been related tutorials~\cite{chatzakis2026vectorsearchtutorial} and surveys~\cite{chatzakis2026senate} providing in-depth analysis and taxonomies based on the structural characteristics of these methods, but to the best of our knowledge, there is currently neither a systematic evaluation of methods or a common evaluation pipeline to allow detailed analysis of the performance of such methods.

\section{ENDOR}
\label{sec:endor-design}
\begin{figure*}[tb]
    \centering
    \includegraphics[width=\textwidth, page=1]{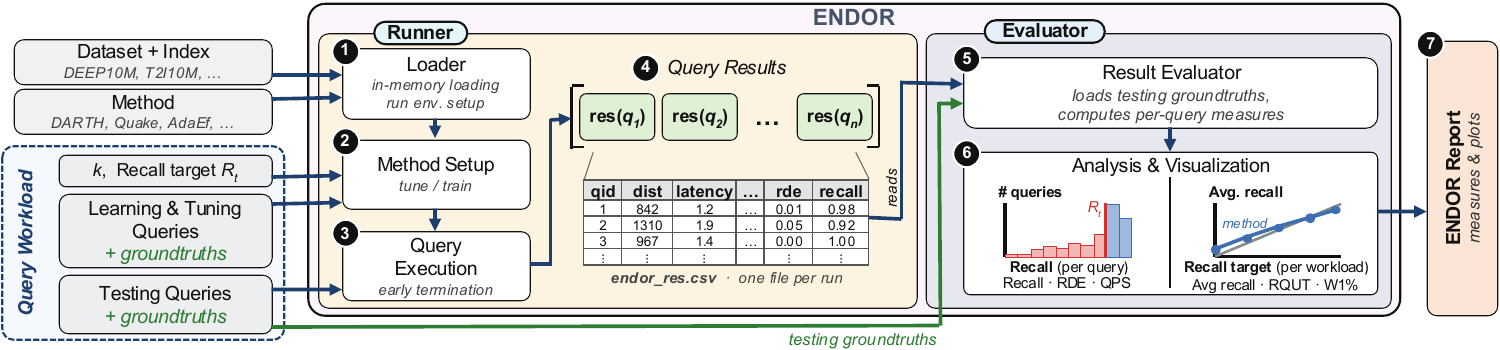}
    \vspace{-0.7cm}
    \caption{Overview of ENDOR.}
    \label{fig:endor-overview}
\end{figure*}

An overview of ENDOR is presented in Figure~\ref{fig:endor-overview}.
ENDOR is comprised of two main components; the runner component, which is responsible for setting up each declarative recall method and deploying it in the queries of given workload, while the evaluator component is responsible for providing an in-depth analysis of the generated per-query results of the method.
We provide a description of all the early termination methods the runner deploys in Section~\ref{sec:declarative-recall-approaches}, while we describe the measures computed by the evaluator in Section~\ref{sec:quality-measures}.

\subsection{Declarative Recall Approaches}
\label{sec:declarative-recall-approaches}

\begin{table*}[t]
\footnotesize
\centering
\begin{adjustbox}{max width=\textwidth}
\begin{tabular}{@{}lccccc@{}}
\toprule
\textbf{Method} &
\textbf{\shortstack{Supported\\Index}} &
\textbf{\shortstack{Method\\Type}} &
\textbf{\shortstack{Tuned per\\Recall Target}} &
\textbf{\shortstack{Termination\\Decision Mechanism}} &
\textbf{\shortstack{Implementation\\Repository}} \\
\midrule

SPANN~\cite{chen2021spann} &
IVF &
Rule-based &
error parameter &
\emph{geometry-based}: centroid distance thresholds &
Original~\cite{spannRepo}, Ours~\cite{endorsuppl} \\

PCE-IVFPQ~\cite{zheng2023pceivfpq} &
IVF &
Learned &
scaling factor &
\emph{budget-estimation-based}: query-specific $nProbe$ &
Ours~\cite{endorsuppl} \\

QBAT~\cite{bae2026qbat} &
IVF &
Learned &
budget factor &
\emph{budget-estimation-based}: query-specific $nProbe$ &
Ours~\cite{endorsuppl} \\

Auncel~\cite{zhang2023auncel} &
IVF &
Rule-based &
scan multiplier, margin &
\emph{geometry-based}: partition error estimation &
Original~\cite{auncelRepo} \\

PatienceEE~\cite{busolin2024pee} &
IVF &
Rule-based &
$\Phi$, $\Delta$ &
\emph{patience-based}: intermediate $k$-NN result stability &
Original~\cite{patienceeeRepo} \\

LIRA~\cite{zeng2025lira} &
IVF &
Learned &
threshold $\sigma$ &
\emph{partition-selection-based}: predicted $k$-NN probabilities &
Original~\cite{liraRepo}, Ours~\cite{endorsuppl} \\

Quake~\cite{mohoney2025quake} &
IVF &
Rule-based &
--- &
\emph{geometry-based}: partition recall estimation &
Original~\cite{quakeRepo} \\

ConANN~\cite{horchidan2025conann} &
IVF &
Rule-based &
threshold $\hat{\lambda}$ &
\emph{conformal-calibration-based}: query-specific score threshold &
Original~\cite{conannRepo} \\

\midrule

PiP~\cite{teofili2025pip} &
$k$-NN graph &
Rule-based &
$\gamma$, $\Delta$ &
\emph{patience-based}: intermediate $k$-NN result stability &
Original~\cite{pipRepo}, Ours~\cite{endorsuppl} \\

Ada-Ef~\cite{zhang2026adaef} &
$k$-NN graph &
Rule-based &
--- &
\emph{budget-estimation-based}: query-specific $efSearch$ &
Original~\cite{adaefRepo}, Ours~\cite{endorsuppl} \\

ANNiE~\cite{wang2026annie} &
$k$-NN graph &
Learned &
--- &
\emph{budget-estimation-based}: search effort estimation &
Original~\cite{annieRepo}, Ours~\cite{endorsuppl} \\

\midrule

REM~\cite{chatzakis2025darth} &
IVF / $k$-NN graph &
Rule-based &
$nProbe$ / $efSearch$ &
\emph{fixed effort}: recall-to-effort mapping &
Original~\cite{darthRepo} \\

LAET~\cite{li2020laet} &
IVF / $k$-NN graph &
Learned &
preliminary search, multiplier &
\emph{budget-estimation-based}: search effort estimation &
Original~\cite{laetRepo} \\

DARTH+~\cite{chatzakis2026darthplus} &
IVF / $k$-NN graph &
Learned &
--- &
\emph{recall-prediction-based}: search state with optional lower bounds &
Original~\cite{darthRepo} \\

\bottomrule
\end{tabular}
\end{adjustbox}
\caption{Overview of ENDOR declarative recall methods.}
\vspace{-0.5cm}
\label{tab:early-termination-methods}
\end{table*}

Table~\ref{tab:early-termination-methods} summarizes the methods included in ENDOR and their main characteristics, i.e., training requirements, supported ANNS indexes, parameters, and pointers to their code implementations.
Below, we briefly describe each method, grouping them by supported index type, along with their implementation details in ENDOR.
Since the vast majority of declarative recall methods is implemented in C++, we implement ENDOR in C++ as well, and we describe how we ported non-C++ methods.
Moreover, as most methods are implemented on top of FAISS-HNSW and FAISS-IVF, ENDOR re-implements non-FAISS-based methods for FAISS~\cite{douze2024faiss}.

\subsubsection{Early Termination for IVF}
\noindent

{\bf SPANN}~\cite{chen2021spann} employs a rule-based early termination strategy for IVF search, stopping when the distance between the query and the current partition's centroid exceeds a predefined threshold relative to the distance to the nearest centroid.
The termination criterion is governed by an error parameter that indirectly controls the aggressiveness of early termination and requires separate tuning per recall target.
Since the original SPANN implementation is disk-based~\cite{spannRepo}, we re-implement an in-memory version in ENDOR~\cite{endorsuppl}.

{\bf PCE-IVFPQ}~\cite{zheng2023pceivfpq} employs a learned early termination strategy for IVF search, training a model to predict $nProbe$ based on query-specific features.
The search terminates after probing the predicted number of partitions.
Since the training target is the minimum $nProbe$ needed to retrieve the exact $k$-NN, lower recall targets are achieved by scaling the prediction with a factor tuned separately per recall target.
As the original implementation is not publicly available, we implement it from scratch~\cite{endorsuppl}.

{\bf QBAT}~\cite{bae2026qbat} is a learned query budget autotuner for IVF search.
Before scanning any partition, it predicts the number of partitions to probe using two query-specific features: the distance to the nearest centroid relative to the mean distance to the $N$ nearest centroids, and the standard deviation of centroid distances between two percentiles.
A model with median quantile loss is trained per $k$ and recall target, labeling each training query with the minimum number of nearest partitions containing $\lceil R_t \cdot k \rceil$ of its exact $k$-NN.
The search probes the predicted number of partitions, requiring separate model training per recall target.
In ENDOR, we multiply the prediction by a budget factor tuned per recall target.
As the original implementation is not publicly available, we implement QBAT from scratch~\cite{endorsuppl}.

{\bf Auncel}~\cite{zhang2023auncel} terminates IVF search once a user-defined recall error bound is met.
It constructs an error-latency profile from sample queries, leveraging their local geometric properties and the IVF partition structure.
At query time, Auncel explores partitions until the estimated error falls within the specified bound.
Since Auncel defines query error as $1-\mathit{R_t}$, recall targets can be directly translated into error bounds, enabling declarative recall.
Two parameters control its aggressiveness and are tuned per recall target: a margin, in standard deviations, added to the error estimate, and a scan multiplier determining how many times the number of partitions already probed must be scanned in total once the estimate meets the bound.
ENDOR integrates the original Auncel implementation~\cite{auncelRepo}.

{\bf PatienceEE}~\cite{busolin2024pee} employs a patience-based early termination strategy for IVF search.
As partitions are visited in decreasing order of centroid similarity to the query, it measures the overlap between consecutive $k$-NN result sets.
The search terminates when at least a fraction $\Phi$ of the results remains unchanged for $\Delta$ consecutive iterations, indicating saturation.
While $\Phi$ determines the required stability, $\Delta$ prevents premature termination due to temporary plateaus.
Both parameters indirectly control the accuracy--latency trade-off and require tuning per recall target.
ENDOR integrates the original PatienceEE implementation~\cite{patienceeeRepo}.

{\bf LIRA}~\cite{zeng2025lira} is a learning-based approach for IVF search, training a model to predict the probability that each partition contains one of the query's exact $k$-NN, using the query and its centroid distances.
Only partitions with predicted probability above a threshold $\sigma$ are visited, yielding a query-specific $nProbe$ while avoiding unnecessary exploration.
Both the probability threshold and partition redundancy ratio require tuning per recall target.
Since the publicly available LIRA implementation is in Python~\cite{liraRepo}, we port it to C++ in ENDOR~\cite{endorsuppl}.

{\bf Quake}~\cite{mohoney2025quake} is an adaptive IVF-based index for dynamic workloads that employs rule-based early termination through adaptive partition scanning.
It models the search state as a query-centered hypersphere with radius equal to the distance to the current $k$-th nearest neighbor, estimating each partition's recall contribution from its volume overlap with the hypersphere.
Partitions are visited in decreasing order of estimated contribution until the accumulated recall estimate reaches the target, re-evaluating remaining contributions whenever the radius shrinks significantly.
By terminating directly on estimated recall, Quake supports declarative recall without per-target tuning.
ENDOR integrates the original Quake implementation~\cite{quakeRepo}.

{\bf ConANN}~\cite{horchidan2025conann} leverages Conformal Risk Control (CRC)~\cite{angelopoulos2024conformalriskcontrol} to provide statistical recall guarantees for IVF.
It frames IVF search as a black-box prediction task over partitions, defining a normalized non-conformity score based on the distance to the current $k$-th nearest neighbor.
Offline, using a calibration workload, CRC selects an acceptance threshold $\hat{\lambda}$ for a user-declared recall target $1-\alpha$; online, ConANN recomputes the score after each searched partition, terminating once it drops below $\hat{\lambda}$.
The guarantee is marginal, i.e., expected recall is at least $1-\alpha$ across the workload.
Although thresholds are derived separately per recall target, non-conformity scores, which dominate the calibration cost, are computed once and reused across targets, enabling declarative recall.
ENDOR integrates the original ConANN implementation~\cite{conannRepo}.

\subsubsection{Methods for $k$-NN graphs}
\noindent

{\bf PiP}~\cite{teofili2025pip} extends the patience-based early termination strategy of PatienceEE to $k$-NN graph search, detecting when the intermediate $k$-NN result set stabilizes.
It measures the overlap between consecutive top-$k$ candidate sets and terminates when at least a fraction $\gamma$ of the neighbors remains unchanged for $\Delta$ consecutive iterations.
The saturation threshold $\gamma$ and patience $\Delta$ indirectly control the accuracy--latency trade-off, requiring tuning per recall target.
Since PiP's public implementation is in Java~\cite{pipRepo}, we port it to C++ in ENDOR~\cite{endorsuppl}.

{\bf Ada-Ef}~\cite{zhang2026adaef} predicts the query-specific $efSearch$ needed to achieve a target recall in $k$-NN graph search.
It relies on the observation that query-to-vector distances in Maximum Inner Product and Cosine Similarity search can be modeled by a normal distribution.
Ada-Ef computes dataset statistics (e.g., mean and covariance), samples vectors, and builds a score table mapping query hardness to $efSearch$ values and expected recall levels.
At query time, it performs a preliminary search to collect intermediate $k$-NN distances, estimates the query's distance distribution and hardness score, and selects the corresponding $efSearch$ from the table, supporting declarative recall without per-target tuning.
Since the public Ada-Ef implementation~\cite{adaefRepo} uses hnswlib~\cite{hnswlib}, ENDOR ports it to FAISS-HNSW~\cite{endorsuppl}.

{\bf ANNiE}~\cite{wang2026annie} introduces learned query cost estimation for $k$-NN graph search, predicting the query-specific number of distance calculations needed to achieve a target recall rather than recall itself.
It performs a preliminary search, constructs an approximate local subgraph from visited nodes, and extracts structural density and reachability features.
Together with runtime statistics and the recall target, these features feed a model trained with quantile loss to overestimate the required budget with a user-specified probability.
The search terminates upon reaching the predicted budget, eliminating $efSearch$ tuning and supporting declarative recall.
ENDOR evaluates two budget model variants: ANNiE-s (simple), trained with L1 loss to predict the median budget, providing sufficient budget for about 50\% of queries, and ANNiE-q (quantile), trained with 0.9 quantile loss to provide sufficient budget for about 90\% of queries.
Since the public ANNiE implementation uses hnswlib~\cite{hnswlib} in C++ with Python components, we implement a fully C++ FAISS-HNSW-based version in ENDOR~\cite{endorsuppl}.

\subsubsection{Methods for both index types}
\noindent

{\bf REM}~\cite{chatzakis2025darth} is the standard tuning baseline, applicable to any index.
For each recall target, it selects a single search hyperparameter value ($nProbe$ for IVF, $efSearch$ for $k$-NN graphs) that achieves the target on average over a tuning workload and applies it to all queries.
Although not an early termination method, REM represents the standard tuning-based approaches in ENDOR~\cite{yang2024vdtuner,sun2023containedtuning,daulton2020differentiable}.
REM requires no training but needs re-tuning per recall target.
Among the available REM implementations, we port the one from the DARTH+ repository~\cite{darthRepo} to FAISS-IVF and FAISS-HNSW in ENDOR~\cite{endorsuppl}.

{\bf LAET}~\cite{li2020laet} is a learned early termination approach that predicts a query-specific search effort budget.
It performs a preliminary search, extracting features from the query and intermediate $k$-NN results, which are fed into a regression model.
The model predicts the required effort (distance calculations for HNSW or searched partitions for IVF), scaled by a multiplier to determine the termination budget.
LAET supports both IVF and $k$-NN graph indexes with minor feature adaptations, but requires tuning the preliminary search budget and multiplier per recall target.
ENDOR integrates the public FAISS implementation of LAET~\cite{laetRepo}, re-implementing its Python-based training scripts in C++~\cite{endorsuppl}.

{\bf DARTH+}~\cite{chatzakis2025darth,chatzakis2026darthplus} supports declarative recall by predicting recall during search using a model trained on search state features, terminating once the predicted recall reaches the user-specified target.
Since its features capture search progress and quality independently of the index, DARTH supports both IVF and $k$-NN graph indexes and different distance measures.
Its lower-bound variant (DARTH+LB) employs quantile regression, terminating only when a probabilistic lower-bound recall estimate at a user-specified confidence level reaches the target.
Neither variant requires per-target hyperparameter tuning (Table~\ref{tab:early-termination-methods}), thus natively supporting declarative recall.
ENDOR integrates the original DARTH+ implementation~\cite{darthRepo}.

\subsection{Result Quality Measures}
\label{sec:quality-measures}
Early termination methods adapt search effort to each individual query.
However, widely used ANNS benchmarks and evaluation pipelines report average recall across the workload~\cite{aumuller2020annbenchmarks,jaasaari2026vibe,simhadri2024bigannresults}, hiding the per-query behavior these methods aim to improve.
As Figure~\ref{fig:recall-motivation} shows, a workload may meet the recall target on average while many queries fall significantly below it, compensated by others that exceed it, potentially wasting search effort.
Moreover, recall does not capture how close incorrectly retrieved vectors are to the true nearest neighbors~\cite{chatzakis2025darth,chatzakis2026senate,kuffo2026semanticrecall, patella2008annmeasures}.
Thus, different termination strategies may achieve the same average recall despite substantially different per-query recall distributions and result quality.
To address these shortcomings, ENDOR evaluates the following quality and performance measures.
Let $N_k(q)=\{n_1,\dots,n_k\}$ and $\tilde{N}_k(q)=\{\tilde{n}_1,\dots,\tilde{n}_k\}$ denote the exact $k$-NN and returned results of query $q$, respectively, both sorted by increasing distance $d(q,\cdot)$.

\textbf{Recall} is the fraction of exact $k$-NN retrieved, $\mathit{Recall}(q)=|N_k(q)\cap\tilde{N}_k(q)|/k$, ranging from 0 (worst) to 1 (best). It is the measure targeted by declarative recall methods but ignores the distance errors of incorrectly retrieved vectors.
\textbf{Relative Distance Error (RDE)} measures the relative distance deviation between returned and exact neighbors at corresponding ranks: $\mathit{RDE}(q)=\frac{1}{k}\sum_{i=1}^{k}\left(\frac{d(q,\tilde{n}_i)}{d(q,n_i)}-1\right)$, ranging from 0 (exact result) to $\infty$. Unlike recall, RDE captures the magnitude of retrieval errors.
\textbf{Queries Per Second (QPS)} is the number of queries divided by the workload's wall-clock execution time, including all termination overheads (e.g., feature computation, model inference, and recall estimation).

Beyond aggregate statistics, distributions, and percentiles of these measures, ENDOR computes three additional measures of per-query recall performance.
\textbf{Ratio of Queries Under the Recall Target (RQUT)}~\cite{chatzakis2025darth,chatzakis2026darthplus,chatzakis2026senate} is the fraction of queries failing to meet the recall target, capturing a method's ability to satisfy declarative recall across the workload.
\textbf{Worst-1\% Recall (RecW1\%)} is the mean recall of the 1\% of queries with the lowest recall (at least one query), ranging from 0 (worst) to 1 (best). It captures the severity of poor recall, which neither average recall nor RQUT reveals.
\textbf{Recall Deviation (RecDev)} is the mean absolute deviation from the recall target over the testing workload $Q$, $\mathit{RecDev}=\frac{1}{|Q|}\sum_{q\in Q}|\mathit{Recall}(q)-R_t|$, ranging from 0 (best) to 1. It penalizes both unmet and exceeded recall targets, capturing per-query recall precision while accounting for potentially wasted search effort.

\section{Experiments}
\label{sec:experiments}

\noindent \textbf{Code and Hardware.}
We run every experiment on a server with two AMD EPYC 7H12 CPUs (128 cores in total, no hyperthreading) and 256GiB of RAM, running Red Hat Enterprise Linux 9.6.
Index construction, method preparation and search all use 128 threads.
All implementations are in C++, compiled with g++ version 11.5.0 with SIMD~\footnote{Single Instruction Multiple Data (SIMD): A parallel computing method where a single instruction operates simultaneously on multiple data points.
}
enabled for distance calculations.
We make our artifacts publicly available~\cite{endorsuppl}.

\noindent \textbf{Datasets.}
We perform our evaluation using six datasets that cover a wide range of sizes (1M-100M), dimensionalities (96-1532) and distance measures (L2 distance and Inner Product (IP)).
Their details are summarized in Table~\ref{table:datasets}.

\begin{table}[tb]
{\scriptsize
\centering
\begin{adjustbox}{max width=\columnwidth}
\begin{tabular}{|| c | c | c | c | c ||}
 \hline
 Dataset & Dim & Vectors & Description & Dist. Meas. \\
 \hline\hline
 GIST1M~\cite{jegou2010GIST} & 960 & 1M & Spatial Image Descriptors & L2 \\
 UCASELAW7M~\cite{annbench2025caselaw} & 1532 & 7.4M & Caselaw text embeddings & L2 \\
 DEEP10M-100M~\cite{babenko2016deep} & 96 & 10M-100M & Image Embeddings & L2 \\
 GLOVE1M~\cite{pennington2014glove,aumuller2020annbenchmarks} & 100 & 1.1M & Word Embeddings & IP \\
 MSMARCO8M~\cite{bajaj2016msmarco} & 1024 & 8.8M & Text Embeddings & IP \\
 T2I10M-100M~\cite{simhadri2024bigannresults} & 200 & 10M-100M & Image and Text Embeddings (OOD) & IP \\
 \hline
 \hline
\end{tabular}
\end{adjustbox}
\caption{Datasets used in our evaluation.}
\vspace{-1.0cm}
\label{table:datasets}
}
\end{table}

\noindent \textbf{Values of $k$, Recall Targets, and Indexing Parameters.}
We use values of $k$ and recall targets typical in related work~\cite{chatzakis2025darth,chatzakis2026darthplus,zhang2026adaef,mohoney2025quake,horchidan2025conann}, specifically $k \in \{10, 100, 250\}$ and $R_t \in \{0.80, 0.85, 0.90, 0.95, 0.99\}$.
Methods requiring per-target tuning are tuned for $R_t$ from $0.05$ to $0.95$ in steps of $0.05$, and for $R_t{=}0.99$, to offer the same interface as native declarative recall methods.
Since all methods operate on HNSW or IVF indexes, we build one HNSW index with $M=64$, $ef=500$, and $efSearch=5K$, and one IVF index with $nlist=nprobe=2048$ per dataset.
Each index is built once using 128 threads and shared across the corresponding methods.
IVF index construction takes between 1.5 and 9.8 minutes (1.5 on GLOVE1M, 2.5 on GIST1M, 2.0 on DEEP10M, 1.8 on T2I10M, 4.2 on MSMARCO8M, 5.4 on UCASELAW7M, 6.0 on DEEP50M, 5.4 on T2I50M, 8.2 on DEEP100M, and 9.8 on T2I100M).
HNSW (FAISS) construction takes 4.0, 16.4, 20.9, 13.9, 80.0, 171.0, 73.7, 196.4, 265.3, and 373.9 minutes, respectively.

\noindent \textbf{Query Workloads.}
\label{sec:experiments:queryworkloads}
We use several query workloads in ENDOR.
Each dataset ships with a set of learning and query vectors on top of the \emph{base vectors} used for creating the index.
The only exception is UCASELAW7M, which ships with its base vectors and approximately 85K query vectors.
In this dataset, we randomly split the query vectors into learning and query ones, by randomly sampling 80K queries to serve as learning vectors, and the rest serve as the queries.
For the testing of the declarative recall methods, we randomly sample 1K queries from the provided query vectors of each datasets.
We call these queries our \emph{testing query workloads}.
Such queries are never used for the preparation step of the methods, and are provided to the approaches by ENDOR without any changes, as they come from the original dataset repositories.
The testing query workloads follow the same distribution as the base dataset vectors, except from the ones of T2I10-100M~\cite{simhadri2024bigannresults}.
For this dataset, the testing query workload represents Out-Of-Distribution (OOD) query vectors.
To setup each declarative recall method, we utilize the learning query workloads provided with each dataset.
Those vectors are disjoint from the testing query workloads.
We split the learning vectors into two sets, specifically the \emph{training} query workloads and the \emph{tuning query workloads}.
In total, for each datasets, we derive 80K vectors for the training query workload, and 1K vectors for the tuning query workload.
We cap the size of the training query workload to 80K vectors for three reasons.
First, 80K vectors is an upper bound of training vectors we can have given the vectors provided with the UCASELAW7M dataset, second, the 80K size of the training query workload is already sufficient for the vast majority of the methods evaluated in this work, and third, even for the methods that require more training vectors in the corresponding publications, we found out that the cap of 80K vectors is already enough to make them achieve recall results very close to the declared targets.
We give precise information on how many of those vectors are used by each method, as each method comes with different setup requirements, in {\bf Method Configuration} paragraph below.

\noindent \textbf{Workloads of Varying Hardness.}
Besides the default testing workloads, we generate progressively harder query workloads (i.e., requiring greater search effort to meet a recall target) using the Hephaestus framework~\cite{ceccarello2025hardness}.
We generate 1K queries per hardness level: easy (E), medium (M), hard (H), and very hard (VH), using Relative Contrast, an index-independent hardness measure recommended in various studies~\cite{jaasaari2026vibe, ceccarello2025hardness, lu2026depth}.
We first compute the Relative Contrast distribution of the default testing queries and define target bands at the 85th--95th, 45th--55th, and 5th--15th percentiles for E, M, and H, respectively, and below almost all default queries for VH.
We refer to these as \emph{hardness-aware testing workloads} and evaluate them in Section~\ref{sec:experiments:queryworkloads}, while all other experiments use the default testing workloads.
The generation code and generated vectors are available in our repository~\cite{endorsuppl}.

\noindent \textbf{Method Configuration.}
\label{sec:method-configuration}
All methods in ENDOR operate on shared indexes and follow their original publications and implementations as closely as possible, setting up each method according to the number of training and tuning queries denoted in their corresponding publications.
Some methods do not originally support declarative recall (e.g., SPANN, LAET, LIRA, PCE-IVFPQ, PatienceEE, PiP), and thus we have to tune their parameters for each recall target.
For those methods, declarative recall experiments are not addressed in their corresponding publications.
We perform this tuning with 1K queries from the tuning query workload of each dataset.
\textbf{REM} uses binary search per $k$ and recall target to find the smallest $efSearch$ (up to 5K) or $nProbe$ (up to 2048) meeting the target on average.
For \textbf{SPANN}, we port its query-aware pruning to IVF, tuning $\epsilon$ over 60 values in $[0,3]$.
\textbf{PCE-IVFPQ} trains PCE-Net on 80K queries and operates on IVF, tuning its scaling factor in $[0.2,6]$ (step 0.025), with 16 additional values in $[0.001,0.175]$ for low recall targets.
\textbf{QBAT} trains its LightGBM model on 8K queries per $k$ and recall target, tuning its budget multiplier over 70 values in $[0.05,8]$.
\textbf{Auncel} fits recall curves on 5K queries using their 100 nearest candidates, tuning its scan multiplier ($\{1,1.5,2,3,4,8,16\}$) and uncertainty margin ($[-2,2]$, step 0.5).
For \textbf{PatienceEE}, we tune $\Delta$ (32 values in $[1,1024]$) and $\Phi$ (15 values in $[0.1,1]$).
\textbf{LIRA} builds redundant partitions via $k$-means on 1\% of the base vectors, preserving the partition count, trains on 80K queries, and tunes $\sigma$ over 32 values.
\textbf{Quake} uses the shared IVF index as static partitions, adaptively scanning up to 2048 partitions without training or tuning.
\textbf{ConANN} sets its regularization using 1K queries and calibrates $\hat{\lambda}$ per recall target.
For \textbf{PiP}, we jointly tune $efSearch$ (9 values in $[10,5000]$), $\Delta$ (13 values in $[1,300]$), and $\gamma$ (10 values in $[0.5,1]$), including plain HNSW search.
\textbf{Ada-Ef} builds its score table on 200 queries and operates only on inner-product datasets, as assumed by its distance model.
\textbf{ANNiE} trains its LightGBM budget model on 80K queries using L1 (ANNiE-simple) or 0.9 quantile loss (ANNiE-quantile).
\textbf{LAET} trains a LightGBM model per prediction point on 80K queries, jointly tuning the prediction point ($\{50,100,250,500,1000\}$ distance calculations for HNSW; $\{1,2,4,8\}$ partitions for IVF) and multiplier (23 values in $[0.01,64]$).
\textbf{DARTH+} trains its LightGBM recall predictor on 10K queries, using the 0.1 recall quantile for its lower-bound variant.

\subsection{Results}
ENDOR evaluates early termination methods across five performance pillars: setup time, memory efficiency (peak memory usage), query performance (QPS), result quality across query hardness levels, and dataset generality across dimensionalities and distance measures.

\begin{figure*}[tb]
    \centering

    \begin{minipage}[b]{0.78\textwidth}
        \centering

        \includegraphics[width=0.8\linewidth]{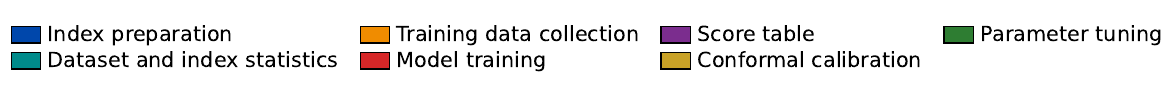}

        \vspace{0.35em}

        \begin{minipage}[t]{0.49\linewidth}
            \centering
            \textbf{HNSW}\\[0.25em]
            \begin{subfigure}[t]{0.48\linewidth}
                \centering
                \includegraphics[width=\linewidth]{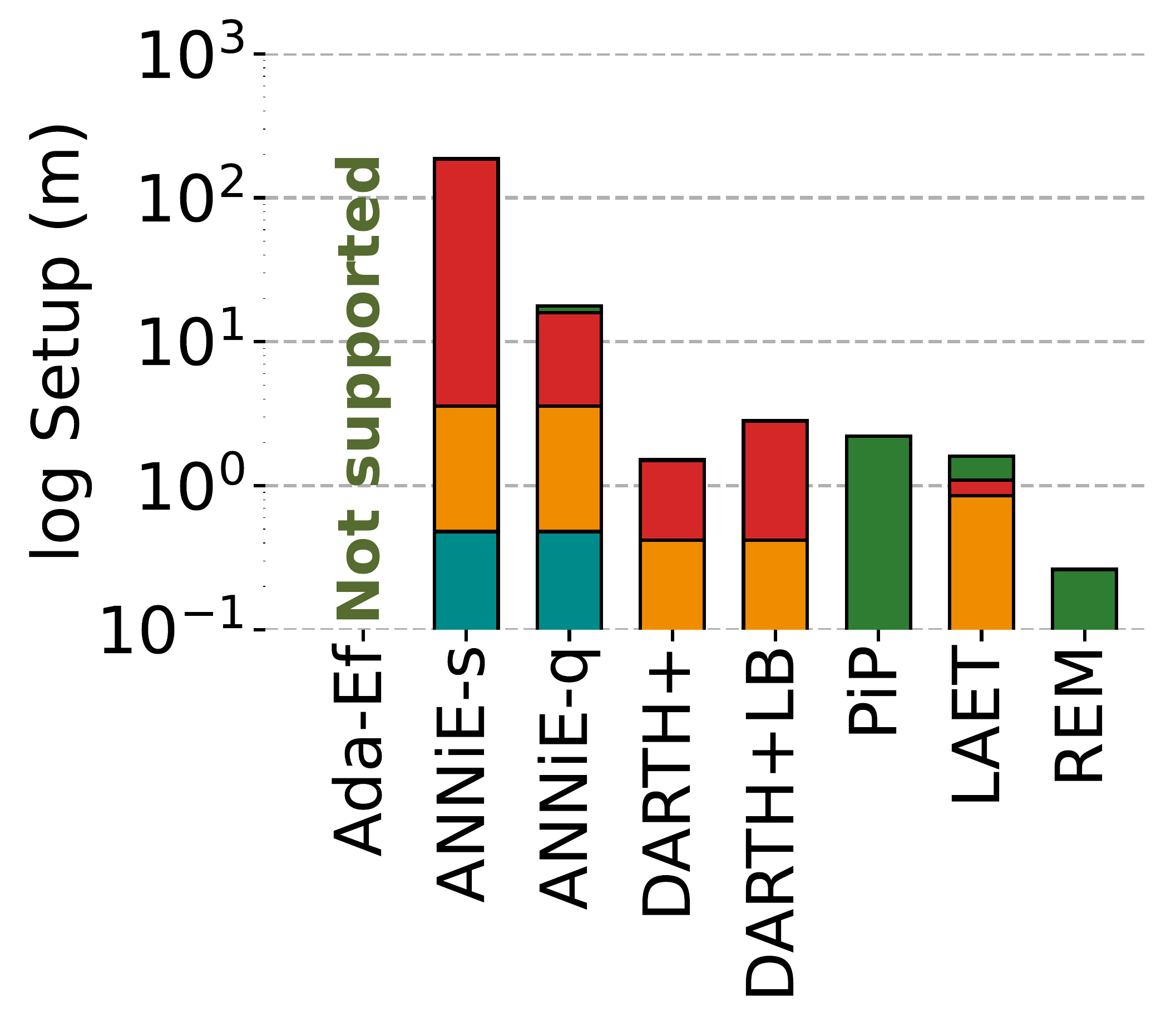}
                \caption{DEEP10M}
            \end{subfigure}
            \hfill
            \begin{subfigure}[t]{0.48\linewidth}
                \centering
                \includegraphics[width=\linewidth]{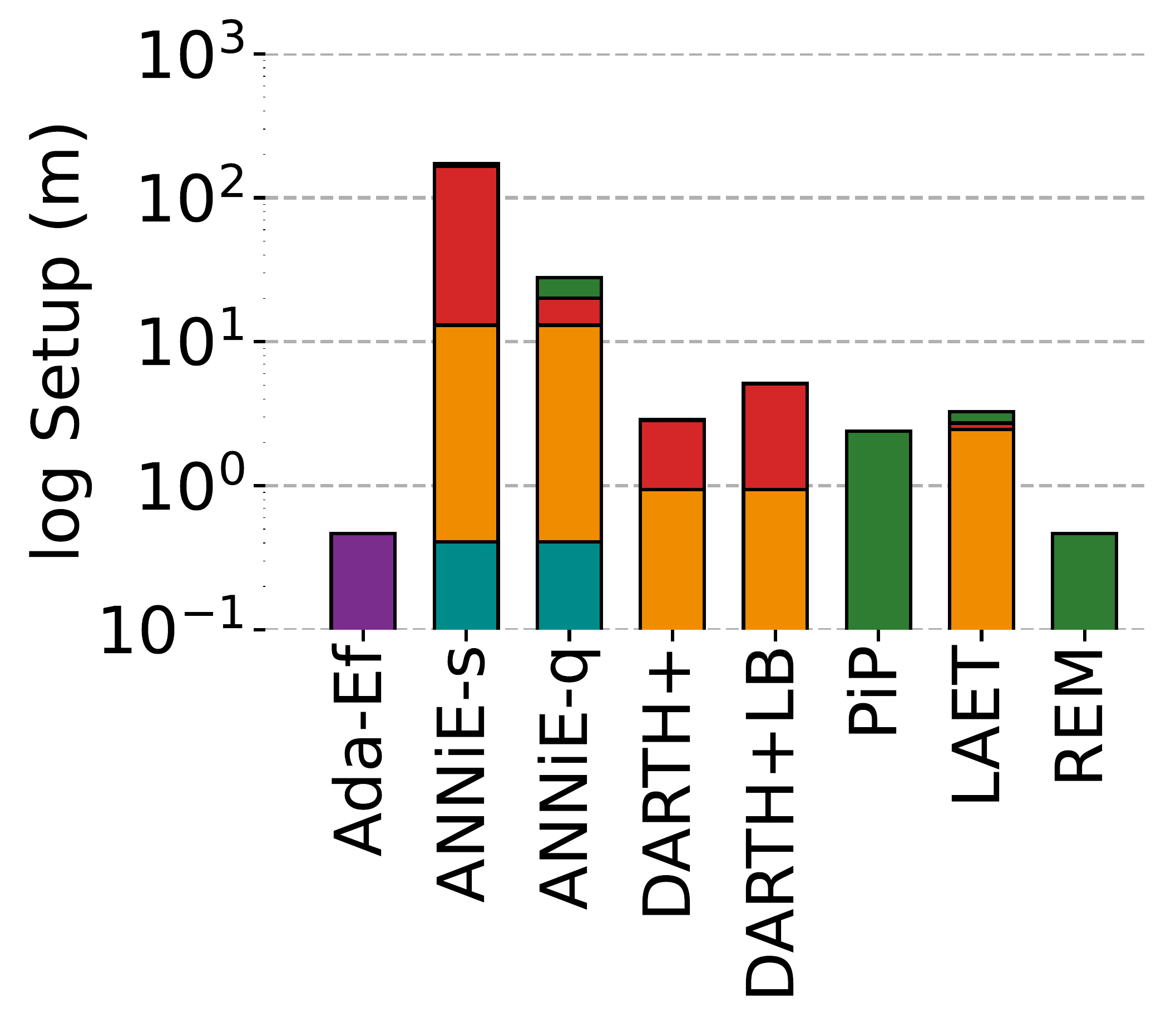}
                \caption{T2I10M}
            \end{subfigure}
        \end{minipage}
        \hfill
        \begin{minipage}[t]{0.49\linewidth}
            \centering
            \textbf{IVF}\\[0.25em]
            \begin{subfigure}[t]{0.48\linewidth}
                \centering
                \includegraphics[width=\linewidth]{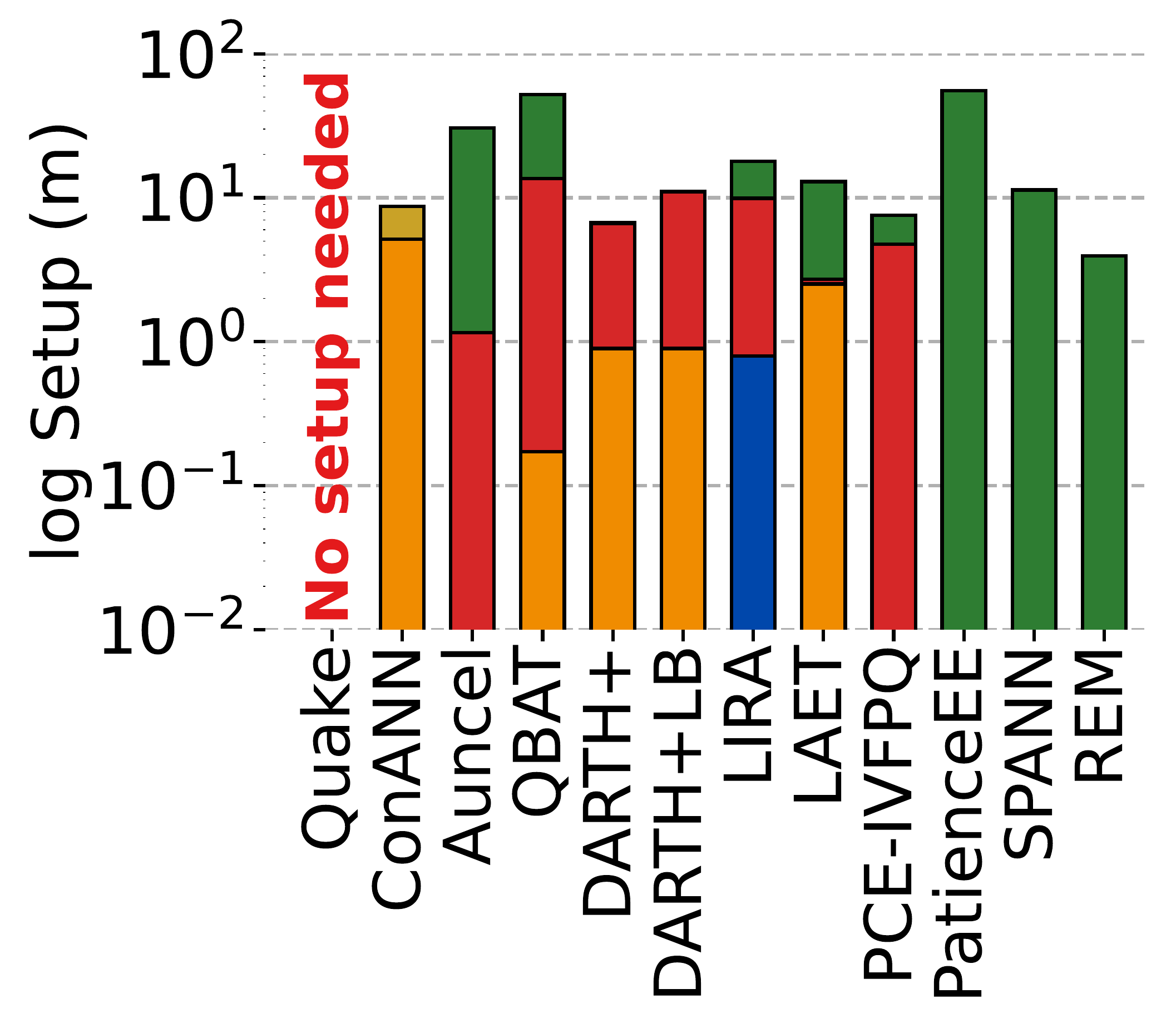}
                \caption{DEEP10M}
            \end{subfigure}
            \hfill
            \begin{subfigure}[t]{0.48\linewidth}
                \centering
                \includegraphics[width=\linewidth]{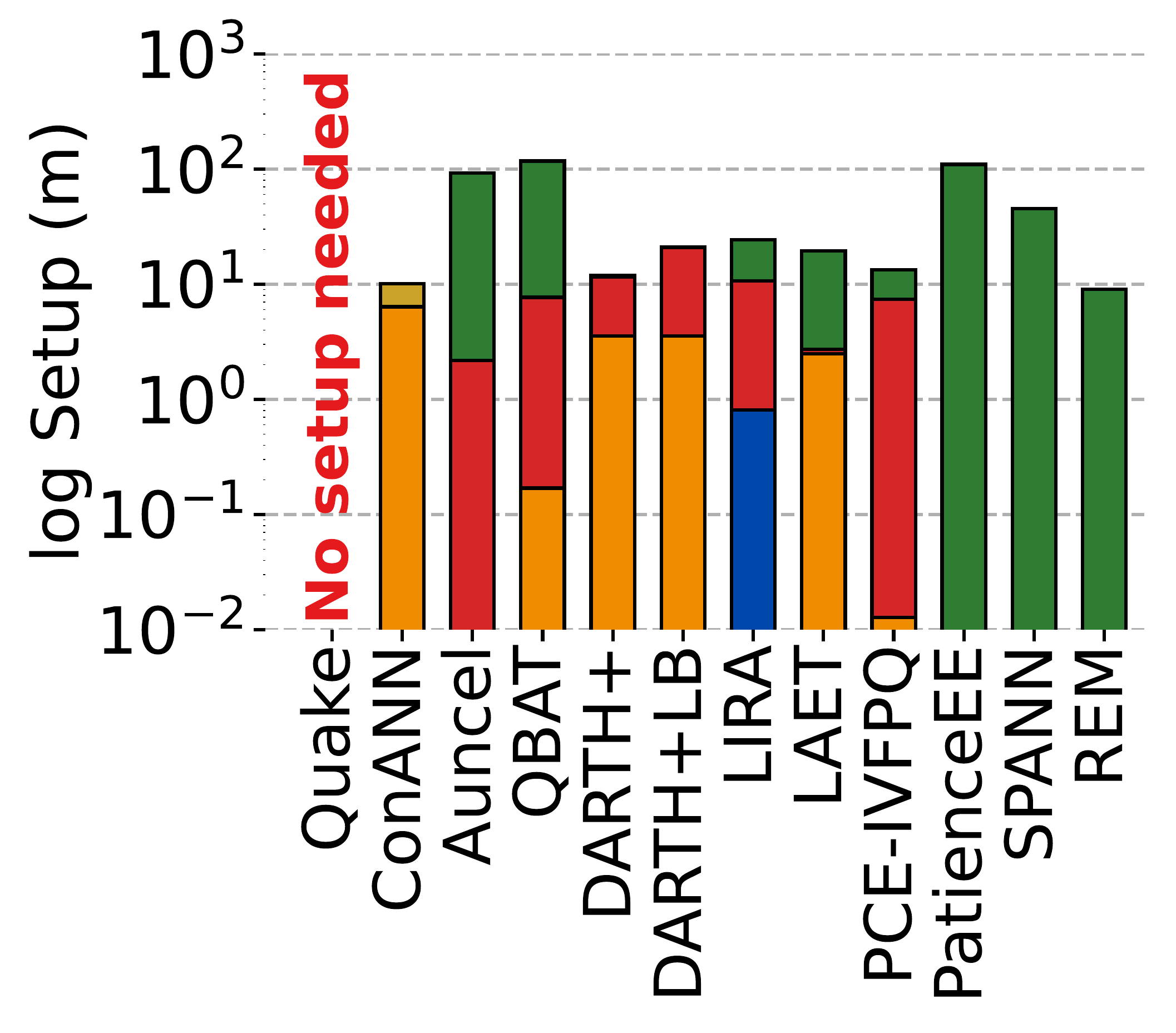}
                \caption{T2I10M}
            \end{subfigure}
        \end{minipage}

        \caption{Setup time of each method on DEEP10M and T2I10M.
        }
        \label{fig:setup-times}
    \end{minipage}
    \hfill
    \begin{minipage}[b]{0.21\textwidth}
        \centering

        \includegraphics[height=2.8cm, width=\linewidth, keepaspectratio]{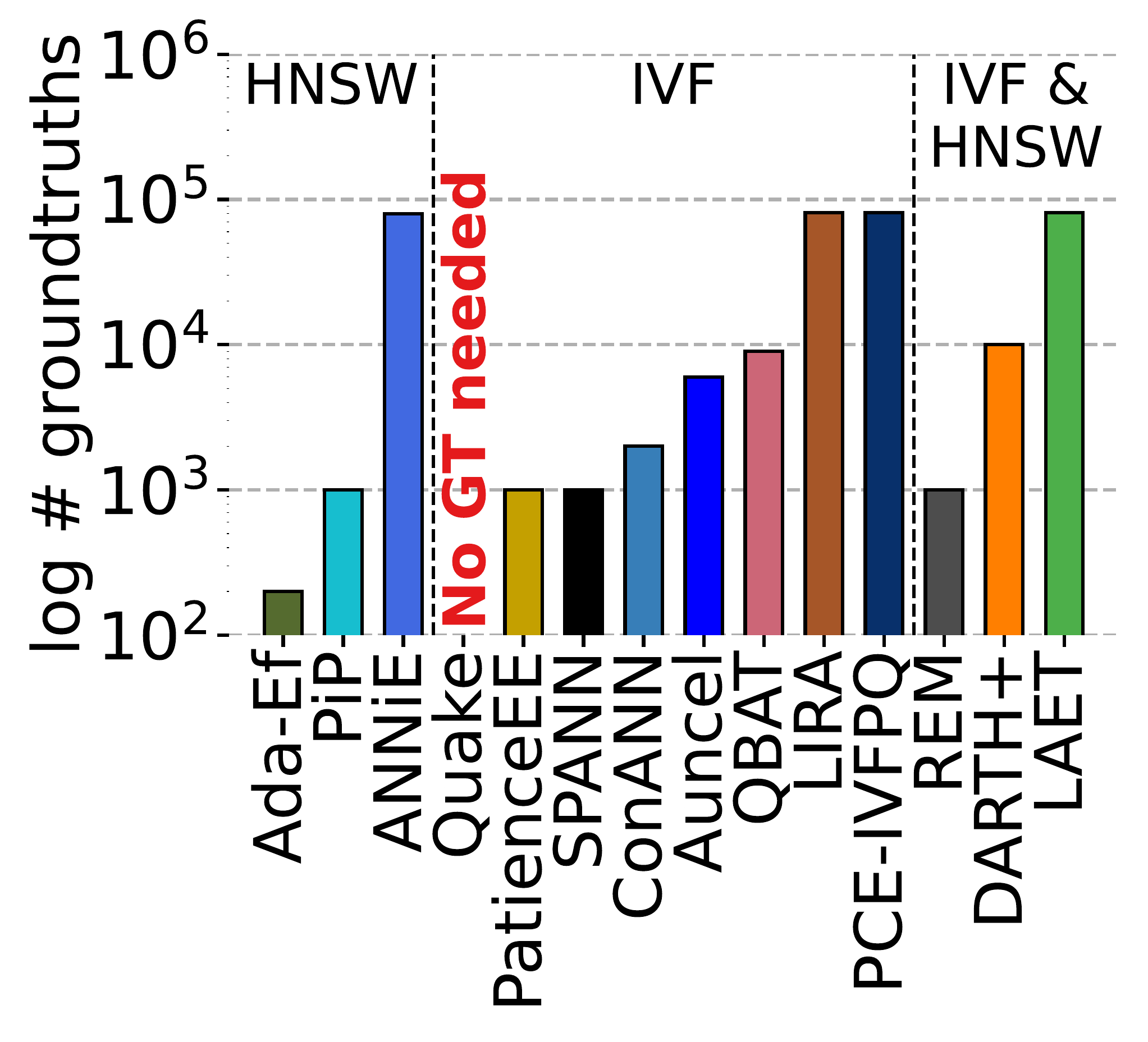}

        \caption{Groundtruth requirements.}
        \label{fig:gt-requirements}
    \end{minipage}

\end{figure*}

\begin{table*}[t]
\centering
\begin{minipage}[t]{0.42\textwidth}
\centering
\captionof{table}{Max setup \& search memory (GiB) on HNSW.}
\label{tab:memory-overhead-hnsw}
\footnotesize
\setlength{\tabcolsep}{0pt}
\renewcommand{\arraystretch}{1.05}
\renewcommand{\multirowsetup}{\centering}
\begin{adjustbox}{max width=\linewidth}
\begin{tabular}{@{}c@{\hspace{4pt}}c@{\hspace{2.5pt}}c@{\hspace{2.5pt}}c@{\hspace{2.5pt}}c@{\hspace{2.5pt}}c@{\hspace{2.5pt}}c@{\hspace{2.5pt}}c@{\hspace{2.5pt}}c@{\hspace{2.5pt}}c@{}}
\toprule
\textbf{Dataset} & \textbf{Memory} & \rotatebox{90}{\textbf{Ada-Ef}} & \rotatebox{90}{\textbf{ANNiE-s}} & \rotatebox{90}{\textbf{ANNiE-q}} & \rotatebox{90}{\textbf{DARTH+}} & \rotatebox{90}{\textbf{DARTH+LB}} & \rotatebox{90}{\textbf{PiP}} & \rotatebox{90}{\textbf{LAET}} & \rotatebox{90}{\textbf{REM}} \\
\midrule
\multirow{2}{1.65cm}{GIST1M} & Setup\,$\downarrow$ & --- & \cellcolor[rgb]{0.984,0.892,0.880}3.54 & \cellcolor[rgb]{0.990,0.953,0.880}2.40 & \cellcolor[rgb]{0.984,0.892,0.880}3.55 & \cellcolor[rgb]{0.980,0.870,0.880}3.89 & \cellcolor[rgb]{0.840,0.920,0.820}\textbf{0.14} & \cellcolor[rgb]{0.990,0.933,0.880}2.89 & \cellcolor[rgb]{0.840,0.920,0.820}0.14 \\
 & Search\,$\downarrow$ & --- & \cellcolor[rgb]{0.980,0.870,0.880}3.93 & \cellcolor[rgb]{0.851,0.924,0.824}0.31 & \cellcolor[rgb]{0.850,0.923,0.823}0.29 & \cellcolor[rgb]{0.883,0.934,0.834}0.81 & \cellcolor[rgb]{0.840,0.920,0.820}\textbf{0.14} & \cellcolor[rgb]{0.875,0.932,0.832}0.69 & \cellcolor[rgb]{0.840,0.920,0.820}0.14 \\
\addlinespace[3pt]
\multirow{2}{1.65cm}{UCASELAW7M} & Setup\,$\downarrow$ & --- & \cellcolor[rgb]{0.989,0.926,0.880}5.85 & \cellcolor[rgb]{0.990,0.938,0.880}5.44 & \cellcolor[rgb]{0.900,0.940,0.840}2.52 & \cellcolor[rgb]{0.925,0.948,0.851}2.96 & \cellcolor[rgb]{0.840,0.920,0.820}\textbf{0.90} & \cellcolor[rgb]{0.980,0.870,0.880}7.37 & \cellcolor[rgb]{0.840,0.920,0.820}0.90 \\
 & Search\,$\downarrow$ & --- & \cellcolor[rgb]{0.980,0.870,0.880}4.89 & \cellcolor[rgb]{0.861,0.927,0.827}1.25 & \cellcolor[rgb]{0.864,0.928,0.828}1.29 & \cellcolor[rgb]{0.868,0.929,0.829}1.36 & \cellcolor[rgb]{0.840,0.920,0.820}\textbf{0.90} & \cellcolor[rgb]{0.990,0.933,0.880}3.81 & \cellcolor[rgb]{0.840,0.920,0.820}0.90 \\
\addlinespace[3pt]
\multirow{2}{1.65cm}{DEEP10M} & Setup\,$\downarrow$ & --- & \cellcolor[rgb]{0.980,0.870,0.880}6.80 & \cellcolor[rgb]{0.980,0.870,0.880}6.80 & \cellcolor[rgb]{0.911,0.944,0.845}2.43 & \cellcolor[rgb]{0.911,0.944,0.845}2.43 & \cellcolor[rgb]{0.840,0.920,0.820}0.74 & \cellcolor[rgb]{0.990,0.933,0.880}5.18 & \cellcolor[rgb]{0.840,0.920,0.820}\textbf{0.74} \\
 & Search\,$\downarrow$ & --- & \cellcolor[rgb]{0.988,0.920,0.880}3.97 & \cellcolor[rgb]{0.840,0.920,0.820}\textbf{0.46} & \cellcolor[rgb]{0.899,0.940,0.840}1.55 & \cellcolor[rgb]{0.895,0.938,0.838}1.47 & \cellcolor[rgb]{0.844,0.921,0.821}0.54 & \cellcolor[rgb]{0.980,0.870,0.880}4.90 & \cellcolor[rgb]{0.845,0.922,0.822}0.56 \\
\addlinespace[3pt]
\multirow{2}{1.65cm}{GLOVE1M} & Setup\,$\downarrow$ & \cellcolor[rgb]{0.842,0.921,0.821}0.14 & \cellcolor[rgb]{0.858,0.926,0.826}1.03 & \cellcolor[rgb]{0.852,0.924,0.824}0.68 & \cellcolor[rgb]{0.981,0.876,0.880}13.01 & \cellcolor[rgb]{0.980,0.870,0.880}13.35 & \cellcolor[rgb]{0.842,0.921,0.821}0.14 & \cellcolor[rgb]{0.858,0.926,0.826}1.00 & \cellcolor[rgb]{0.840,0.920,0.820}\textbf{0.02} \\
 & Search\,$\downarrow$ & \cellcolor[rgb]{0.848,0.923,0.823}0.14 & \cellcolor[rgb]{0.980,0.870,0.880}4.01 & \cellcolor[rgb]{0.872,0.931,0.831}0.55 & \cellcolor[rgb]{0.867,0.929,0.829}0.46 & \cellcolor[rgb]{0.898,0.939,0.839}0.98 & \cellcolor[rgb]{0.847,0.922,0.822}0.14 & \cellcolor[rgb]{0.882,0.934,0.834}0.71 & \cellcolor[rgb]{0.840,0.920,0.820}\textbf{0.02} \\
\addlinespace[3pt]
\multirow{2}{1.65cm}{MSMARCO8M} & Setup\,$\downarrow$ & \cellcolor[rgb]{0.840,0.920,0.820}1.03 & \cellcolor[rgb]{0.990,0.935,0.880}5.16 & \cellcolor[rgb]{0.990,0.935,0.880}5.16 & \cellcolor[rgb]{0.946,0.955,0.861}3.20 & \cellcolor[rgb]{0.980,0.967,0.876}3.74 & \cellcolor[rgb]{0.840,0.920,0.820}\textbf{1.02} & \cellcolor[rgb]{0.980,0.870,0.880}6.77 & \cellcolor[rgb]{0.840,0.920,0.820}1.02 \\
 & Search\,$\downarrow$ & \cellcolor[rgb]{0.840,0.920,0.820}1.03 & \cellcolor[rgb]{0.980,0.870,0.880}5.02 & \cellcolor[rgb]{0.866,0.929,0.829}1.45 & \cellcolor[rgb]{0.868,0.929,0.829}1.49 & \cellcolor[rgb]{0.867,0.929,0.829}1.47 & \cellcolor[rgb]{0.840,0.920,0.820}\textbf{1.02} & \cellcolor[rgb]{0.986,0.907,0.880}4.41 & \cellcolor[rgb]{0.840,0.920,0.820}1.02 \\
\addlinespace[3pt]
\multirow{2}{1.65cm}{T2I10M} & Setup\,$\downarrow$ & \cellcolor[rgb]{0.840,0.920,0.820}\textbf{0.41} & \cellcolor[rgb]{0.980,0.870,0.880}5.83 & \cellcolor[rgb]{0.980,0.870,0.880}5.83 & \cellcolor[rgb]{0.990,0.941,0.880}4.12 & \cellcolor[rgb]{0.989,0.922,0.880}4.65 & \cellcolor[rgb]{0.847,0.922,0.822}0.58 & \cellcolor[rgb]{0.983,0.886,0.880}5.46 & \cellcolor[rgb]{0.849,0.923,0.823}0.63 \\
 & Search\,$\downarrow$ & \cellcolor[rgb]{0.842,0.921,0.821}0.58 & \cellcolor[rgb]{0.987,0.913,0.880}4.13 & \cellcolor[rgb]{0.858,0.926,0.826}0.86 & \cellcolor[rgb]{0.894,0.938,0.838}1.52 & \cellcolor[rgb]{0.894,0.938,0.838}1.52 & \cellcolor[rgb]{0.840,0.920,0.820}\textbf{0.54} & \cellcolor[rgb]{0.980,0.870,0.880}4.92 & \cellcolor[rgb]{0.843,0.921,0.821}0.59 \\
\bottomrule
\end{tabular}
\end{adjustbox}
\end{minipage}
\hfill
\begin{minipage}[t]{0.56\textwidth}
\centering
\captionof{table}{Max setup \& search memory (GiB) on IVF.}
\label{tab:memory-overhead-ivf}
\footnotesize
\setlength{\tabcolsep}{0pt}
\renewcommand{\arraystretch}{1.05}
\renewcommand{\multirowsetup}{\centering}
\begin{adjustbox}{max width=\linewidth}
\begin{tabular}{@{}c@{\hspace{4pt}}c@{\hspace{2.5pt}}c@{\hspace{2.5pt}}c@{\hspace{2.5pt}}c@{\hspace{2.5pt}}c@{\hspace{2.5pt}}c@{\hspace{2.5pt}}c@{\hspace{2.5pt}}c@{\hspace{2.5pt}}c@{\hspace{2.5pt}}c@{\hspace{2.5pt}}c@{\hspace{2.5pt}}c@{\hspace{2.5pt}}c@{}}
\toprule
\textbf{Dataset} & \textbf{Memory} & \rotatebox{90}{\textbf{Quake}} & \rotatebox{90}{\textbf{ConANN}} & \rotatebox{90}{\textbf{Auncel}} & \rotatebox{90}{\textbf{QBAT}} & \rotatebox{90}{\textbf{DARTH+}} & \rotatebox{90}{\textbf{DARTH+LB}} & \rotatebox{90}{\textbf{LIRA}} & \rotatebox{90}{\textbf{LAET}} & \rotatebox{90}{\textbf{PCE-IVFPQ}} & \rotatebox{90}{\textbf{PatienceEE}} & \rotatebox{90}{\textbf{SPANN}} & \rotatebox{90}{\textbf{REM}} \\
\midrule
\multirow{2}{1.65cm}{GIST1M} & Setup\,$\downarrow$ & \cellcolor[rgb]{0.841,0.920,0.820}0.14 & \cellcolor[rgb]{0.891,0.937,0.837}8.75 & \cellcolor[rgb]{0.841,0.920,0.820}0.19 & \cellcolor[rgb]{0.840,0.920,0.820}0.06 & \cellcolor[rgb]{0.860,0.927,0.827}3.41 & \cellcolor[rgb]{0.862,0.927,0.827}3.68 & \cellcolor[rgb]{0.980,0.870,0.880}40.85 & \cellcolor[rgb]{0.854,0.925,0.825}2.46 & \cellcolor[rgb]{0.848,0.923,0.823}1.37 & \cellcolor[rgb]{0.840,0.920,0.820}\textbf{0.02} & \cellcolor[rgb]{0.840,0.920,0.820}0.05 & \cellcolor[rgb]{0.840,0.920,0.820}0.02 \\
 & Search\,$\downarrow$ & \cellcolor[rgb]{0.980,0.870,0.880}5.37 & \cellcolor[rgb]{0.882,0.934,0.834}0.94 & \cellcolor[rgb]{0.846,0.922,0.822}0.15 & \cellcolor[rgb]{0.840,0.920,0.820}\textbf{$<$0.01} & \cellcolor[rgb]{0.857,0.926,0.826}0.38 & \cellcolor[rgb]{0.872,0.931,0.831}0.73 & \cellcolor[rgb]{0.990,0.927,0.880}4.09 & \cellcolor[rgb]{0.849,0.923,0.823}0.21 & \cellcolor[rgb]{0.844,0.921,0.821}0.10 & \cellcolor[rgb]{0.840,0.920,0.820}\textbf{$<$0.01} & \cellcolor[rgb]{0.841,0.920,0.820}0.04 & \cellcolor[rgb]{0.840,0.920,0.820}0.02 \\
\addlinespace[3pt]
\multirow{2}{1.65cm}{UCASELAW7M} & Setup\,$\downarrow$ & \cellcolor[rgb]{0.852,0.924,0.824}1.98 & \cellcolor[rgb]{0.892,0.937,0.837}8.76 & \cellcolor[rgb]{0.841,0.920,0.820}0.22 & \cellcolor[rgb]{0.840,0.920,0.820}0.10 & \cellcolor[rgb]{0.938,0.953,0.857}14.36 & \cellcolor[rgb]{0.938,0.953,0.857}14.36 & \cellcolor[rgb]{0.980,0.870,0.880}40.40 & \cellcolor[rgb]{0.863,0.928,0.828}3.81 & \cellcolor[rgb]{0.852,0.924,0.824}2.06 & \cellcolor[rgb]{0.840,0.920,0.820}\textbf{0.02} & \cellcolor[rgb]{0.840,0.920,0.820}0.02 & \cellcolor[rgb]{0.840,0.920,0.820}0.06 \\
 & Search\,$\downarrow$ & \cellcolor[rgb]{0.883,0.934,0.834}7.18 & \cellcolor[rgb]{0.846,0.922,0.822}0.95 & \cellcolor[rgb]{0.841,0.920,0.820}0.17 & \cellcolor[rgb]{0.840,0.920,0.820}\textbf{$<$0.01} & \cellcolor[rgb]{0.853,0.924,0.824}2.18 & \cellcolor[rgb]{0.846,0.922,0.822}0.97 & \cellcolor[rgb]{0.980,0.870,0.880}39.89 & \cellcolor[rgb]{0.841,0.920,0.820}0.24 & \cellcolor[rgb]{0.841,0.920,0.820}0.12 & \cellcolor[rgb]{0.840,0.920,0.820}\textbf{$<$0.01} & \cellcolor[rgb]{0.840,0.920,0.820}0.01 & \cellcolor[rgb]{0.840,0.920,0.820}0.06 \\
\addlinespace[3pt]
\multirow{2}{1.65cm}{DEEP10M} & Setup\,$\downarrow$ & \cellcolor[rgb]{0.844,0.921,0.821}0.66 & \cellcolor[rgb]{0.896,0.939,0.839}8.74 & \cellcolor[rgb]{0.841,0.920,0.820}0.17 & \cellcolor[rgb]{0.841,0.920,0.820}0.09 & \cellcolor[rgb]{0.899,0.940,0.840}9.09 & \cellcolor[rgb]{0.899,0.940,0.840}9.09 & \cellcolor[rgb]{0.980,0.870,0.880}37.10 & \cellcolor[rgb]{0.843,0.921,0.821}0.50 & \cellcolor[rgb]{0.843,0.921,0.821}0.43 & \cellcolor[rgb]{0.840,0.920,0.820}0.02 & \cellcolor[rgb]{0.840,0.920,0.820}0.02 & \cellcolor[rgb]{0.840,0.920,0.820}\textbf{0.01} \\
 & Search\,$\downarrow$ & \cellcolor[rgb]{0.980,0.870,0.880}5.81 & \cellcolor[rgb]{0.879,0.933,0.833}0.94 & \cellcolor[rgb]{0.846,0.922,0.822}0.14 & \cellcolor[rgb]{0.841,0.920,0.820}0.03 & \cellcolor[rgb]{0.901,0.940,0.841}1.48 & \cellcolor[rgb]{0.877,0.932,0.832}0.91 & \cellcolor[rgb]{0.988,0.920,0.880}4.59 & \cellcolor[rgb]{0.847,0.922,0.822}0.19 & \cellcolor[rgb]{0.844,0.921,0.821}0.10 & \cellcolor[rgb]{0.840,0.920,0.820}\textbf{$<$0.01} & \cellcolor[rgb]{0.840,0.920,0.820}0.01 & \cellcolor[rgb]{0.840,0.920,0.820}\textbf{$<$0.01} \\
\addlinespace[3pt]
\multirow{2}{1.65cm}{GLOVE1M} & Setup\,$\downarrow$ & \cellcolor[rgb]{0.841,0.920,0.820}0.12 & \cellcolor[rgb]{0.900,0.940,0.840}8.68 & \cellcolor[rgb]{0.841,0.920,0.820}0.13 & \cellcolor[rgb]{0.840,0.920,0.820}0.05 & \cellcolor[rgb]{0.969,0.963,0.871}15.36 & \cellcolor[rgb]{0.969,0.963,0.871}15.36 & \cellcolor[rgb]{0.980,0.870,0.880}34.75 & \cellcolor[rgb]{0.843,0.921,0.821}0.48 & \cellcolor[rgb]{0.843,0.921,0.821}0.47 & \cellcolor[rgb]{0.840,0.920,0.820}\textbf{0.01} & \cellcolor[rgb]{0.840,0.920,0.820}0.05 & \cellcolor[rgb]{0.840,0.920,0.820}0.05 \\
 & Search\,$\downarrow$ & \cellcolor[rgb]{0.980,0.870,0.880}5.24 & \cellcolor[rgb]{0.880,0.933,0.833}0.88 & \cellcolor[rgb]{0.845,0.922,0.822}0.11 & \cellcolor[rgb]{0.840,0.920,0.820}\textbf{$<$0.01} & \cellcolor[rgb]{0.911,0.944,0.845}1.47 & \cellcolor[rgb]{0.886,0.935,0.835}1.02 & \cellcolor[rgb]{0.885,0.935,0.835}1.00 & \cellcolor[rgb]{0.847,0.922,0.822}0.17 & \cellcolor[rgb]{0.842,0.921,0.821}0.06 & \cellcolor[rgb]{0.840,0.920,0.820}\textbf{$<$0.01} & \cellcolor[rgb]{0.840,0.920,0.820}0.02 & \cellcolor[rgb]{0.842,0.921,0.821}0.05 \\
\addlinespace[3pt]
\multirow{2}{1.65cm}{MSMARCO8M} & Setup\,$\downarrow$ & \cellcolor[rgb]{0.843,0.921,0.821}0.55 & \cellcolor[rgb]{0.891,0.937,0.837}8.75 & \cellcolor[rgb]{0.841,0.920,0.820}0.20 & \cellcolor[rgb]{0.840,0.920,0.820}0.09 & \cellcolor[rgb]{0.980,0.870,0.880}41.13 & \cellcolor[rgb]{0.980,0.870,0.880}41.13 & \cellcolor[rgb]{0.990,0.956,0.880}24.05 & \cellcolor[rgb]{0.855,0.925,0.825}2.59 & \cellcolor[rgb]{0.849,0.923,0.823}1.49 & \cellcolor[rgb]{0.840,0.920,0.820}0.02 & \cellcolor[rgb]{0.840,0.920,0.820}\textbf{0.02} & \cellcolor[rgb]{0.840,0.920,0.820}0.05 \\
 & Search\,$\downarrow$ & \cellcolor[rgb]{0.905,0.942,0.842}6.19 & \cellcolor[rgb]{0.850,0.923,0.823}0.94 & \cellcolor[rgb]{0.841,0.920,0.820}0.15 & \cellcolor[rgb]{0.840,0.920,0.820}\textbf{$<$0.01} & \cellcolor[rgb]{0.884,0.935,0.835}4.35 & \cellcolor[rgb]{0.850,0.923,0.823}1.00 & \cellcolor[rgb]{0.980,0.870,0.880}23.54 & \cellcolor[rgb]{0.842,0.921,0.821}0.20 & \cellcolor[rgb]{0.841,0.920,0.820}0.13 & \cellcolor[rgb]{0.840,0.920,0.820}\textbf{$<$0.01} & \cellcolor[rgb]{0.840,0.920,0.820}\textbf{$<$0.01} & \cellcolor[rgb]{0.840,0.920,0.820}0.05 \\
\addlinespace[3pt]
\multirow{2}{1.65cm}{T2I10M} & Setup\,$\downarrow$ & \cellcolor[rgb]{0.846,0.922,0.822}0.74 & \cellcolor[rgb]{0.911,0.944,0.845}8.74 & \cellcolor[rgb]{0.841,0.920,0.820}0.13 & \cellcolor[rgb]{0.840,0.920,0.820}0.06 & \cellcolor[rgb]{0.990,0.934,0.880}22.75 & \cellcolor[rgb]{0.990,0.934,0.880}22.75 & \cellcolor[rgb]{0.980,0.870,0.880}31.24 & \cellcolor[rgb]{0.846,0.922,0.822}0.75 & \cellcolor[rgb]{0.843,0.921,0.821}0.45 & \cellcolor[rgb]{0.840,0.920,0.820}0.04 & \cellcolor[rgb]{0.840,0.920,0.820}0.04 & \cellcolor[rgb]{0.840,0.920,0.820}\textbf{$<$0.01} \\
 & Search\,$\downarrow$ & \cellcolor[rgb]{0.987,0.910,0.880}5.94 & \cellcolor[rgb]{0.871,0.930,0.830}0.93 & \cellcolor[rgb]{0.843,0.921,0.821}0.09 & \cellcolor[rgb]{0.840,0.920,0.820}\textbf{$<$0.01} & \cellcolor[rgb]{0.966,0.962,0.869}3.10 & \cellcolor[rgb]{0.877,0.932,0.832}1.10 & \cellcolor[rgb]{0.980,0.870,0.880}7.13 & \cellcolor[rgb]{0.846,0.922,0.822}0.19 & \cellcolor[rgb]{0.843,0.921,0.821}0.10 & \cellcolor[rgb]{0.841,0.920,0.820}0.03 & \cellcolor[rgb]{0.841,0.920,0.820}0.03 & \cellcolor[rgb]{0.840,0.920,0.820}\textbf{$<$0.01} \\
\bottomrule
\end{tabular}
\end{adjustbox}
\end{minipage}
\end{table*}

\subsubsection{Setup Times}
We start by analyzing the setup time of each method, i.e., the total cost before a method can answer declarative recall queries (excluding index creation since all methods are using a common index).
Figure~\ref{fig:setup-times} reports setup times on DEEP10M and T2I10M for HNSW and IVF, breaking them down into individual preparation tasks (in minutes, on a log scale).
Due to space constraints, we provide results for these two datasets, with all results available in our supplementary material~\cite{endorsuppl}.
For HNSW, Ada-Ef is the fastest method to set up, averaging 0.4 min across the datasets it supports (GLOVE1M, MSMARCO8M, and T2I10M, since it does not support L2), as it maps query scores to search effort using only 200 queries.
REM follows at 0.9 min, binary-searching $efSearch$ on 1K tuning queries.
DARTH+ requires 4 min on average to collect training data and train predictors for 10K queries, while PiP requires 6 min to tune its patience and saturation parameters.
LAET and DARTH+LB both require 7 min: the former requires training and tuning, while the latter trains an additional quantile regression model on the same data as DARTH+.
ANNiE-q requires 35 min, while ANNiE-s requires 179 min on average.
Both variants compute $k$-NN graph-related statistics, collect training data across 80K queries, train models, and perform minor search parameter tuning.
ANNiE-s requires significantly longer setup times because it trains larger predictor models across all recall targets to achieve accurate predictions.

Regarding IVF, Quake requires negligible setup time, as it requires neither training nor tuning.
DARTH+, PCE-IVFPQ, and ConANN all require 23 min on average.
Compared to HNSW, IVF search requires more distance calculations to reach the same recall targets, resulting in more training samples for DARTH+.
PCE-IVFPQ trains a more expensive MLP model and tunes its predictions per recall target, while ConANN generates calibration data and adjusts its conformal thresholds per target.
DARTH+LB requires 33 min for the same reasons as in HNSW, while REM requires 34 min due to the larger $nProbe$ search space.
LAET follows at 48 min, requiring training data collection, model training, as well as preliminary search and multiplier per recall target tuning.
LIRA requires 56 min to introduce redundant vectors into IVF partitions, train an MLP model to predict partition probabilities, and tune the probability threshold per recall target.
SPANN requires 116 min to tune its error parameter per recall target, while QBAT requires 174 min to collect training data, train a predictor, and adjust its budget factor.
Auncel requires 254 min, mainly to adjust its geometric error estimation model, multiplier, and margin parameters.
PatienceEE is the most expensive method at 331 min, due to the extensive per-target tuning of its patience and saturation parameters, particularly in IVF.

An orthogonal dimension of method preparation is the availability of groundtruths for the queries of the training and tuning query workloads required by each method, that may not be available and whose generation cost should be considered.
Since we use widely studied datasets with available ground truths, we exclude their generation time from method setup.
When groundtruths are unavailable (e.g., for new datasets), they can be rapidly generated for L2, or unit-normalized inner product, using the exact nearest neighbor search of the DaiSy library~\cite{del2026daisy}.

Figure~\ref{fig:gt-requirements} shows the number of training and tuning vectors required by each method according to the parameter ablation studies reported in the original papers.
For HNSW, this ranges from 200 to 81K: Ada-Ef requires the fewest vectors, while methods training complex models or GBDTs with large parameter configurations (e.g., ANNiE and LAET) require more vectors to converge.
Similar observations hold for IVF (0--81K vectors), where Quake requires no groundtruth, while complex models (e.g., LIRA and PCE-IVFPQ) require more training vectors with groundtruth.
These requirements are not strongly correlated with setup time due to differences in training data collection.
For example, ANNiE collects one sample per groundtruth vector, while DARTH+ extracts multiple samples per vector.

We verified that increasing the number of training and tuning queries increases setup times without significantly improving result quality, while reducing this number improves setup times at the expense of result quality to varying degrees.
Since sensitivity to ground truth availability has been studied in most corresponding publications, ENDOR follows their recommended requirements.

\subsubsection{Memory Overhead}
Tables~\ref{tab:memory-overhead-hnsw} and~\ref{tab:memory-overhead-ivf} report the peak memory overhead of each method during setup and search, on top of the shared HNSW and IVF indexes, respectively.
For HNSW, REM has one of the lowest memory footprints, averaging 0.57 GiB for setup and 0.54 GiB for search.
PiP also has a low footprint, requiring 0.59 GiB for setup and 0.55 GiB for search, since monitoring its patience and saturation parameters requires no complex additional structures.
Ada-Ef requires 0.53 GiB for setup and 0.58 GiB for search, computing the covariance matrix in blocks during setup and mapping query-specific scores to search effort during search.
DARTH+ requires 4.81 GiB for setup and 1.10 GiB for search, while DARTH+LB requires 5.17 GiB and 1.27 GiB, respectively.
LAET requires 4.78 GiB for setup and 3.24 GiB for search due to its predictor models and features.
ANNiE-q requires 4.39 GiB for setup and 0.81 GiB for search, while ANNiE-s requires 4.70 GiB and 4.33 GiB, respectively.

For IVF, PatienceEE, SPANN, REM, QBAT, and Auncel exhibit relatively low memory footprints, introducing negligible search overheads or using small prediction models.
Their average setup overheads are 0.022, 0.033, 0.033, 0.074, and 0.171 GiB, with corresponding search overheads of 0.010, 0.018, 0.030, 0.006, and 0.136 GiB.
PCE-IVFPQ requires 1.04 GiB for setup due to its model and training data collection, but only 0.10 GiB for search.
LAET requires 1.77 GiB for setup and 0.20 GiB for search.
Quake requires 0.70 GiB for setup and 5.96 GiB for search, while ConANN requires 8.74 GiB and 0.93 GiB, respectively.
DARTH+ and DARTH+LB exhibit similar setup footprints (17.68 and 17.73 GiB), requiring 2.16 and 0.95 GiB for search, respectively.
Their elevated memory usage stems from collecting multiple samples per training query and keeping recall prediction models in memory during search.
LIRA exhibits the highest memory footprint, averaging 34.73 GiB for setup and 13.37 GiB for search.
These costs stem from assigning each dataset vector to a redundant partition, processing batches of 1M vectors for each IVF partition during setup, and storing the replicated vectors during search.

\subsubsection{Result Quality for Varying Recall Targets.}
\begin{figure*}
    \begin{minipage}[t]{0.99\textwidth}
        \centering
        \includegraphics[width=0.80\textwidth]{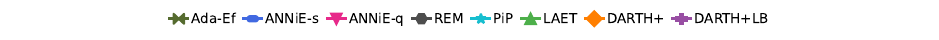}

        \begin{subfigure}[t]{0.16\textwidth}
            \centering
            \includegraphics[width=\textwidth]{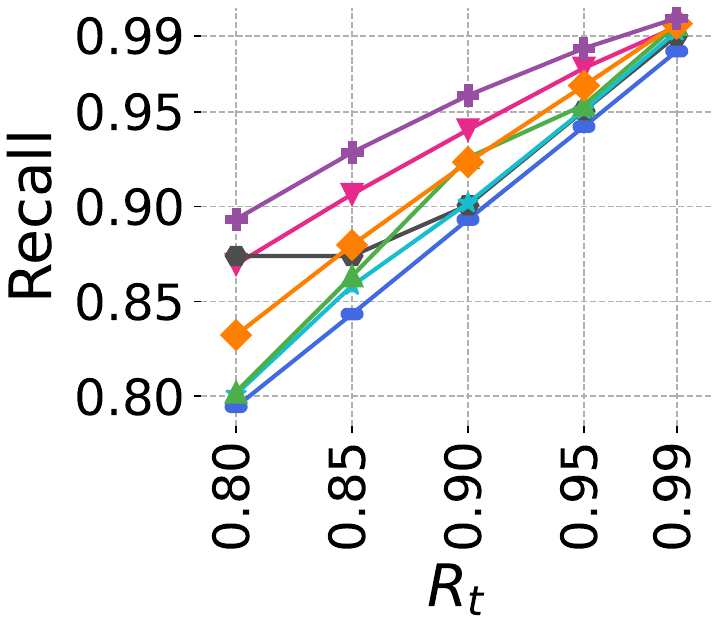}
            \caption{GIST1M}
        \end{subfigure}
        \hfill
        \begin{subfigure}[t]{0.16\textwidth}
            \centering
            \includegraphics[width=\textwidth]{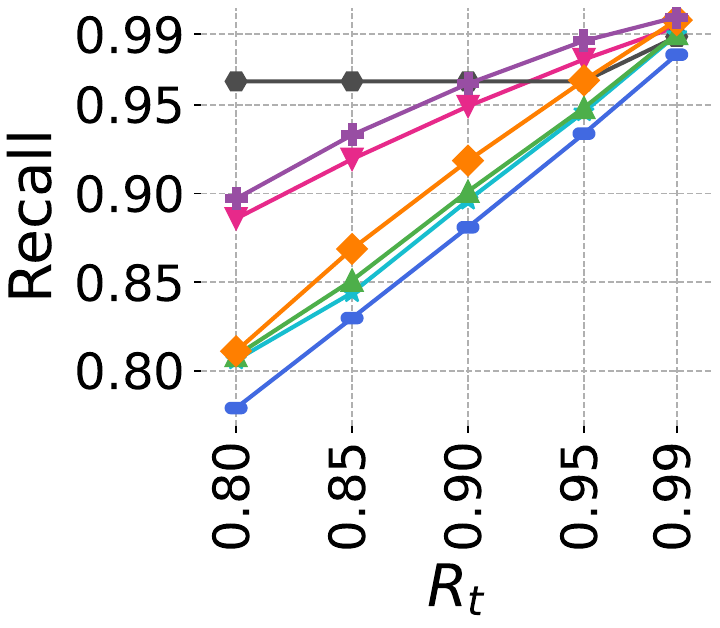}
            \caption{UCASELAW7M}
        \end{subfigure}
        \hfill
        \begin{subfigure}[t]{0.16\textwidth}
            \centering
            \includegraphics[width=\textwidth]{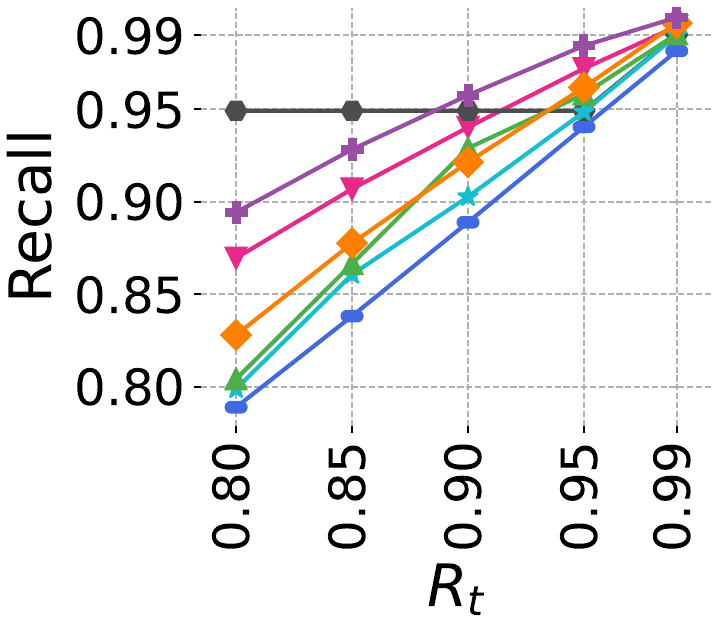}
            \caption{DEEP10M}
        \end{subfigure}
        \hfill
        \begin{subfigure}[t]{0.16\textwidth}
            \centering
            \includegraphics[width=\textwidth]{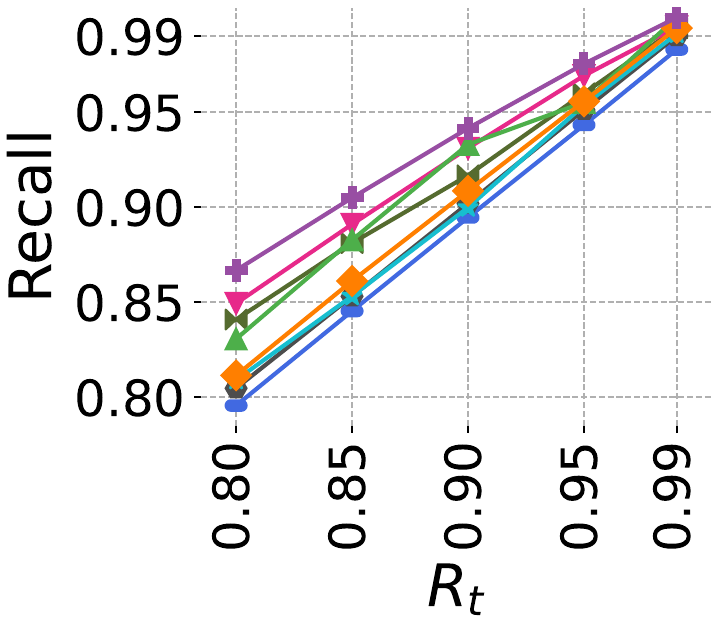}
            \caption{GLOVE1M}
        \end{subfigure}
        \hfill
        \begin{subfigure}[t]{0.16\textwidth}
            \centering
            \includegraphics[width=\textwidth]{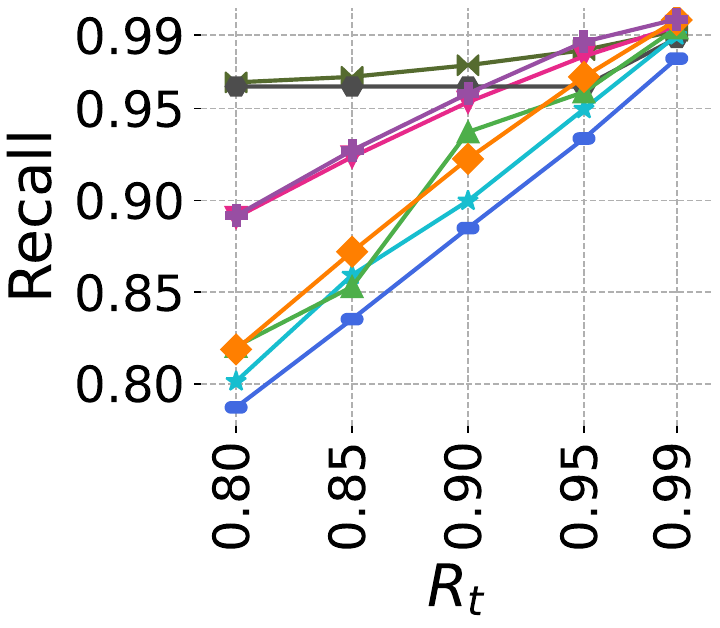}
            \caption{MSMARCO8M}
        \end{subfigure}
        \hfill
        \begin{subfigure}[t]{0.16\textwidth}
            \centering
            \includegraphics[width=\textwidth]{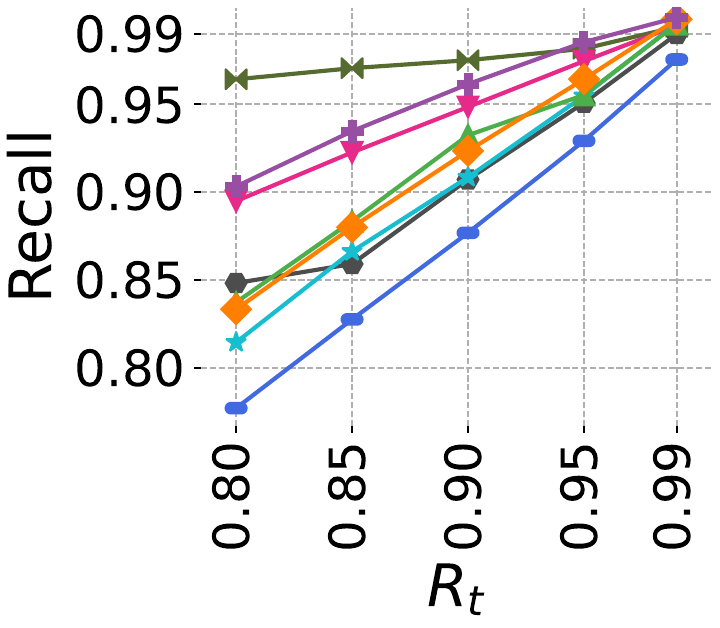}
            \caption{T2I10M}
        \end{subfigure}
    \vspace{-0.3cm}
    \caption{Recall vs.\ $R_t$ on HNSW ($k{=}100$).}
    \label{fig:recall-vs-target-hnsw}
    \end{minipage}

    \begin{minipage}[t]{0.99\textwidth}
        \centering
        \includegraphics[width=0.83\textwidth]{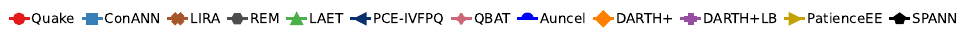}

        \begin{subfigure}[t]{0.16\textwidth}
            \centering
            \includegraphics[width=\textwidth]{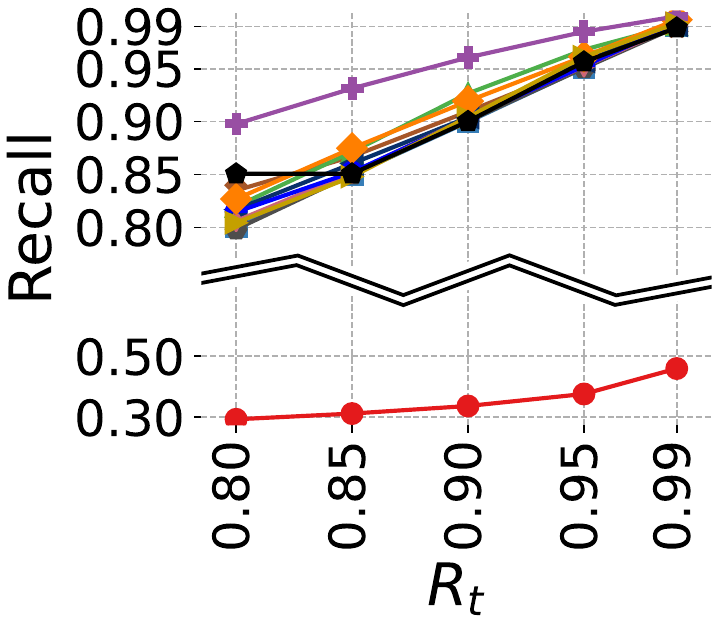}
            \caption{GIST1M}
        \end{subfigure}
        \hfill
        \begin{subfigure}[t]{0.16\textwidth}
            \centering
            \includegraphics[width=\textwidth]{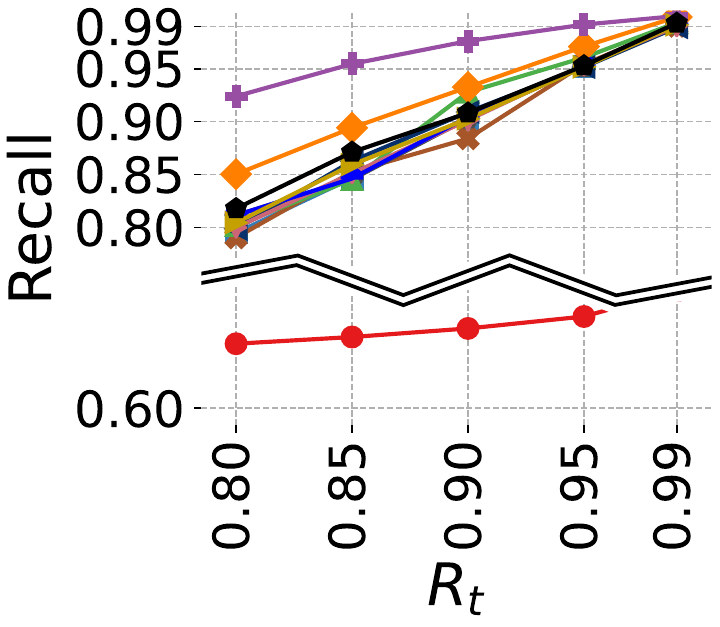}
            \caption{UCASELAW7M}
        \end{subfigure}
        \hfill
        \begin{subfigure}[t]{0.16\textwidth}
            \centering
            \includegraphics[width=\textwidth]{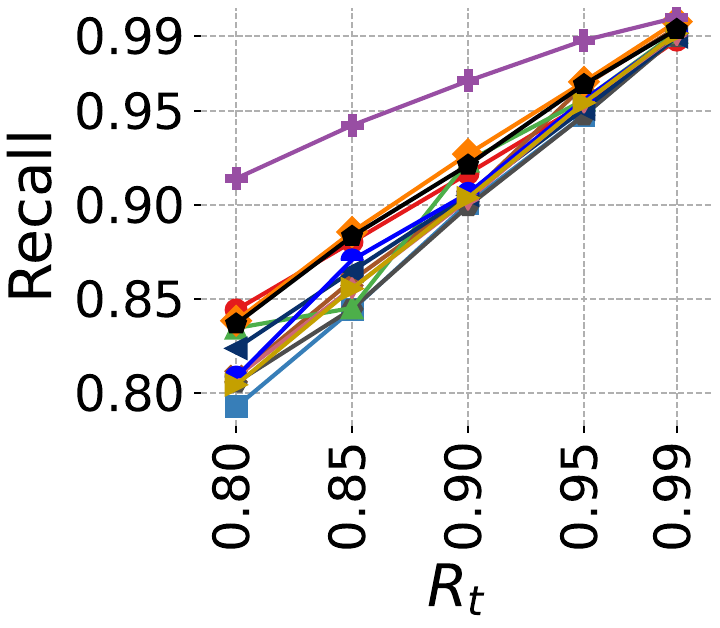}
            \caption{DEEP10M}
        \end{subfigure}
        \hfill
        \begin{subfigure}[t]{0.16\textwidth}
            \centering
            \includegraphics[width=\textwidth]{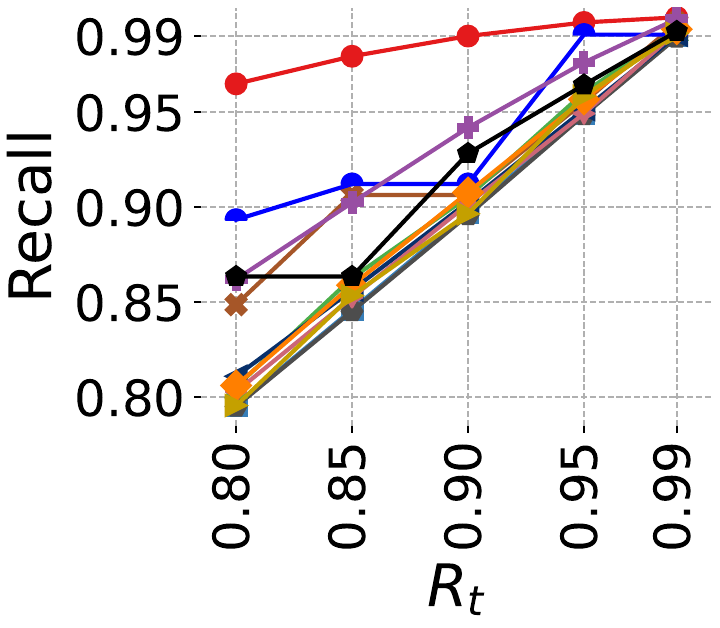}
            \caption{GLOVE1M}
        \end{subfigure}
        \hfill
        \begin{subfigure}[t]{0.16\textwidth}
            \centering
            \includegraphics[width=\textwidth]{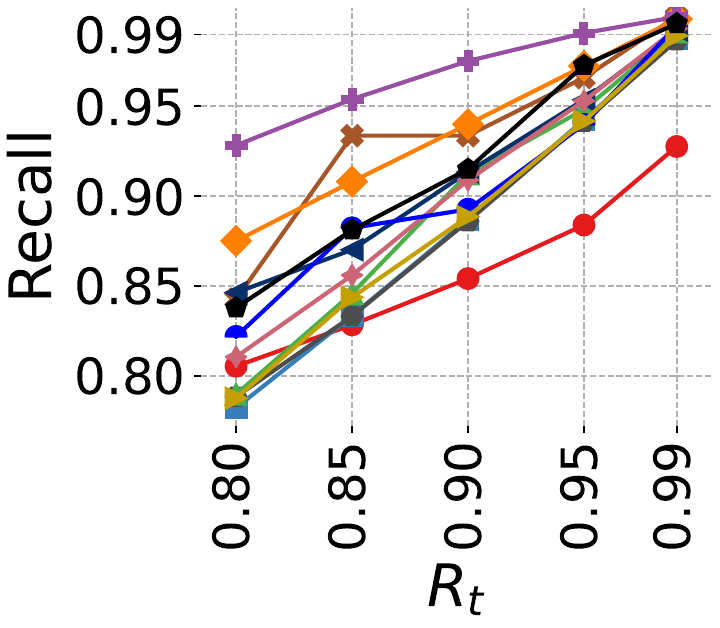}
            \caption{MSMARCO8M}
        \end{subfigure}
        \hfill
        \begin{subfigure}[t]{0.16\textwidth}
            \centering
            \includegraphics[width=\textwidth]{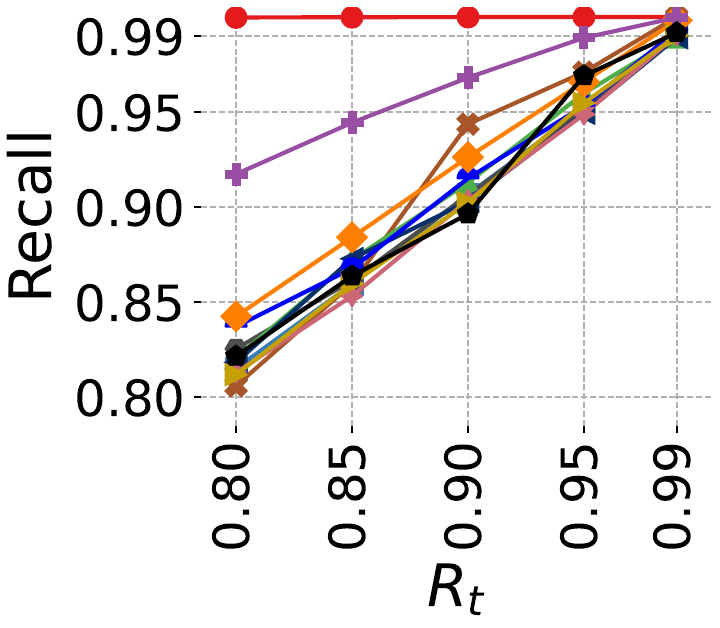}
            \caption{T2I10M}
        \end{subfigure}
    \vspace{-0.3cm}
    \caption{Recall vs.\ $R_t$ on IVF ($k{=}100$).}
    \label{fig:recall-vs-target-ivf}
    \end{minipage}

\end{figure*}

We now study average recall across varying recall targets on our default query workloads for $k=100$, with HNSW results shown in Figure~\ref{fig:recall-vs-target-hnsw}.
Most methods meet or surpass the recall target.
PiP achieves the smallest average deviation from the target across datasets (0.003), followed by ANNiE-s (0.013), LAET (0.014), DARTH+ (0.017), REM (0.039), ANNiE-q (0.042), DARTH+LB (0.053), and Ada-Ef (0.059).

Figure~\ref{fig:recall-vs-target-ivf} presents the IVF results.
REM achieves the smallest deviation (0.001), followed by ConANN and PatienceEE (0.002), QBAT (0.003), PCE-IVFPQ (0.009), LAET (0.010), Auncel (0.014), LIRA (0.016), SPANN (0.017), DARTH+ (0.024), and DARTH+LB (0.061).
Quake exhibits the largest deviation (0.095), often falling below the target on high-dimensional L2 datasets (e.g., UCASELAW7M and GIST1M), which we attribute to the challenges its geometry approach faces in high-dimensional L2 spaces.

We also examine the performance of each method across varying values of $k$ for $R_t=0.95$, observing that most methods maintain consistent average recall.
For HNSW, PiP achieves the smallest average deviation from the target (0.001), followed by REM (0.005), LAET (0.007), ANNiE-s (0.021), DARTH+ (0.024), Ada-Ef (0.026), ANNiE-q (0.027), and DARTH+LB (0.037).
For IVF, QBAT leads (0.001), followed by ConANN and REM (0.002), PCE-IVFPQ and PatienceEE (0.003), LAET (0.008), Auncel (0.009), SPANN (0.015), LIRA (0.018), DARTH+ (0.025), DARTH+LB (0.040), and Quake (0.126).
Due to space constraints, we omit the corresponding figures for varying values of $k$, but make them available in our supplementary material~\cite{endorsuppl}.

\begin{table*}[t]
\centering
\begin{minipage}[t]{0.42\textwidth}
\centering
\captionof{table}{In-depth HNSW results ($k{=}100$, $R_t{=}0.95$).}
\label{tab:hnsw-k100-rt0.95-default}
\scriptsize
\setlength{\tabcolsep}{0pt}
\renewcommand{\arraystretch}{1.05}
\renewcommand{\multirowsetup}{\centering}
\begin{adjustbox}{max width=\linewidth}
\begin{tabular}{@{}c@{\hspace{4pt}}c@{\hspace{2.5pt}}c@{\hspace{2.5pt}}c@{\hspace{2.5pt}}c@{\hspace{2.5pt}}c@{\hspace{2.5pt}}c@{\hspace{2.5pt}}c@{\hspace{2.5pt}}c@{\hspace{2.5pt}}c@{}}
\toprule
\textbf{Dataset} & \textbf{Measure} & \rotatebox{90}{\textbf{Ada-Ef}} & \rotatebox{90}{\textbf{ANNiE-s}} & \rotatebox{90}{\textbf{ANNiE-q}} & \rotatebox{90}{\textbf{DARTH+}} & \rotatebox{90}{\textbf{DARTH+LB}} & \rotatebox{90}{\textbf{PiP}} & \rotatebox{90}{\textbf{LAET}} & \rotatebox{90}{\textbf{REM}} \\
\midrule
\multirow{5}{1.65cm}{GIST1M} & RecW1\%\,$\uparrow$ & --- & \cellcolor[rgb]{0.890,0.937,0.837}0.832& \cellcolor[rgb]{0.854,0.925,0.825}0.889& \cellcolor[rgb]{0.871,0.930,0.830}0.862 & \cellcolor[rgb]{0.840,0.920,0.820}\textbf{0.911} & \cellcolor[rgb]{0.967,0.962,0.870}0.745& \cellcolor[rgb]{0.980,0.870,0.880}0.531 & \cellcolor[rgb]{0.970,0.963,0.871}0.742 \\
 & RecDev\,$\downarrow$ & --- & \cellcolor[rgb]{0.840,0.920,0.820}\textbf{0.024} & \cellcolor[rgb]{0.881,0.934,0.834}0.027 & \cellcolor[rgb]{0.874,0.931,0.831}0.027 & \cellcolor[rgb]{0.990,0.944,0.880}0.035 & \cellcolor[rgb]{0.983,0.887,0.880}0.039& \cellcolor[rgb]{0.980,0.872,0.880}0.040 & \cellcolor[rgb]{0.983,0.888,0.880}0.039 \\
 & RDE${\times}10^{2}$\,$\downarrow$ & --- & \cellcolor[rgb]{0.980,0.870,0.880}0.084& \cellcolor[rgb]{0.900,0.940,0.840}0.037& \cellcolor[rgb]{0.960,0.960,0.867}0.047 & \cellcolor[rgb]{0.840,0.920,0.820}\textbf{0.021} & \cellcolor[rgb]{0.990,0.934,0.880}0.067 & \cellcolor[rgb]{0.985,0.899,0.880}0.077 & \cellcolor[rgb]{0.990,0.934,0.880}0.067 \\
 & RQUT\,$\downarrow$ & --- & \cellcolor[rgb]{0.980,0.870,0.880}0.487& \cellcolor[rgb]{0.866,0.929,0.829}0.089& \cellcolor[rgb]{0.953,0.958,0.864}0.225 & \cellcolor[rgb]{0.840,0.920,0.820}\textbf{0.040} & \cellcolor[rgb]{0.990,0.941,0.880}0.344& \cellcolor[rgb]{0.990,0.962,0.880}0.297 & \cellcolor[rgb]{0.990,0.944,0.880}0.349 \\
 & QPS\,$\uparrow$ & --- & \cellcolor[rgb]{0.990,0.953,0.880}1525& \cellcolor[rgb]{0.981,0.878,0.880}1000& \cellcolor[rgb]{0.930,0.950,0.853}1860 & \cellcolor[rgb]{0.980,0.870,0.880}951 & \cellcolor[rgb]{0.840,0.920,0.820}\textbf{2415}& \cellcolor[rgb]{0.990,0.957,0.880}1518 & \cellcolor[rgb]{0.848,0.923,0.823}2270 \\
\addlinespace[3pt]
\multirow{5}{1.65cm}{UCASELAW7M} & RecW1\%\,$\uparrow$ & --- & \cellcolor[rgb]{0.972,0.964,0.872}0.668& \cellcolor[rgb]{0.869,0.930,0.830}0.787& \cellcolor[rgb]{0.889,0.936,0.836}0.757 & \cellcolor[rgb]{0.840,0.920,0.820}\textbf{0.831} & \cellcolor[rgb]{0.990,0.928,0.880}0.555& \cellcolor[rgb]{0.980,0.870,0.880}0.468 & \cellcolor[rgb]{0.990,0.960,0.880}0.627 \\
 & RecDev\,$\downarrow$ & --- & \cellcolor[rgb]{0.917,0.946,0.848}0.038& \cellcolor[rgb]{0.871,0.930,0.830}0.035 & \cellcolor[rgb]{0.840,0.920,0.820}\textbf{0.033} & \cellcolor[rgb]{0.952,0.957,0.863}0.040 & \cellcolor[rgb]{0.987,0.914,0.880}0.048 & \cellcolor[rgb]{0.980,0.870,0.880}0.051 & \cellcolor[rgb]{0.990,0.955,0.880}0.044 \\
 & RDE${\times}10^{2}$\,$\downarrow$ & --- & \cellcolor[rgb]{0.980,0.870,0.880}0.134& \cellcolor[rgb]{0.885,0.935,0.835}0.052& \cellcolor[rgb]{0.902,0.941,0.841}0.069 & \cellcolor[rgb]{0.840,0.920,0.820}\textbf{0.033} & \cellcolor[rgb]{0.983,0.886,0.880}0.128& \cellcolor[rgb]{0.990,0.941,0.880}0.128 & \cellcolor[rgb]{0.911,0.944,0.845}0.072 \\
 & RQUT\,$\downarrow$ & --- & \cellcolor[rgb]{0.980,0.870,0.880}0.514& \cellcolor[rgb]{0.878,0.933,0.833}0.120& \cellcolor[rgb]{0.950,0.957,0.862}0.220 & \cellcolor[rgb]{0.840,0.920,0.820}\textbf{0.045} & \cellcolor[rgb]{0.990,0.956,0.880}0.322& \cellcolor[rgb]{0.990,0.961,0.880}0.295 & \cellcolor[rgb]{0.946,0.955,0.860}0.214 \\
 & QPS\,$\uparrow$ & --- & \cellcolor[rgb]{0.980,0.870,0.880}1373& \cellcolor[rgb]{0.980,0.871,0.880}1379& \cellcolor[rgb]{0.984,0.891,0.880}1665 & \cellcolor[rgb]{0.980,0.870,0.880}1489 & \cellcolor[rgb]{0.840,0.920,0.820}\textbf{3681}& \cellcolor[rgb]{0.860,0.927,0.827}3490 & \cellcolor[rgb]{0.945,0.955,0.860}2740 \\
\addlinespace[3pt]
\multirow{5}{1.65cm}{DEEP10M} & RecW1\%\,$\uparrow$ & --- & \cellcolor[rgb]{0.945,0.955,0.860}0.813& \cellcolor[rgb]{0.874,0.931,0.831}0.872& \cellcolor[rgb]{0.927,0.949,0.852}0.826 & \cellcolor[rgb]{0.840,0.920,0.820}\textbf{0.907} & \cellcolor[rgb]{0.981,0.877,0.880}0.664& \cellcolor[rgb]{0.980,0.870,0.880}0.657 & \cellcolor[rgb]{0.981,0.877,0.880}0.664 \\
 & RecDev\,$\downarrow$ & --- & \cellcolor[rgb]{0.840,0.920,0.820}\textbf{0.026} & \cellcolor[rgb]{0.861,0.927,0.827}0.028 & \cellcolor[rgb]{0.888,0.936,0.836}0.030 & \cellcolor[rgb]{0.990,0.961,0.880}0.036 & \cellcolor[rgb]{0.982,0.880,0.880}0.044 & \cellcolor[rgb]{0.985,0.902,0.880}0.042 & \cellcolor[rgb]{0.980,0.870,0.880}0.044 \\
 & RDE${\times}10^{2}$\,$\downarrow$ & --- & \cellcolor[rgb]{0.980,0.870,0.880}0.137& \cellcolor[rgb]{0.908,0.943,0.844}0.057& \cellcolor[rgb]{0.967,0.962,0.870}0.076 & \cellcolor[rgb]{0.840,0.920,0.820}\textbf{0.027} & \cellcolor[rgb]{0.990,0.934,0.880}0.107& \cellcolor[rgb]{0.990,0.950,0.880}0.098 & \cellcolor[rgb]{0.990,0.938,0.880}0.106 \\
 & RQUT\,$\downarrow$ & --- & \cellcolor[rgb]{0.980,0.870,0.880}0.502& \cellcolor[rgb]{0.877,0.932,0.832}0.120& \cellcolor[rgb]{0.987,0.969,0.879}0.265 & \cellcolor[rgb]{0.840,0.920,0.820}\textbf{0.050} & \cellcolor[rgb]{0.990,0.950,0.880}0.332& \cellcolor[rgb]{0.985,0.968,0.878}0.263 & \cellcolor[rgb]{0.990,0.947,0.880}0.331 \\
 & QPS\,$\uparrow$ & --- & \cellcolor[rgb]{0.980,0.870,0.880}2908& \cellcolor[rgb]{0.985,0.968,0.878}10380& \cellcolor[rgb]{0.990,0.934,0.880}8515 & \cellcolor[rgb]{0.987,0.910,0.880}6495 & \cellcolor[rgb]{0.840,0.920,0.820}\textbf{17454}& \cellcolor[rgb]{0.901,0.940,0.841}17433 & \cellcolor[rgb]{0.939,0.953,0.858}15440 \\
\addlinespace[3pt]
\multirow{5}{1.65cm}{GLOVE1M} & RecW1\%\,$\uparrow$ & \cellcolor[rgb]{0.849,0.923,0.823}0.885& \cellcolor[rgb]{0.852,0.924,0.824}0.873& \cellcolor[rgb]{0.841,0.920,0.820}0.914& \cellcolor[rgb]{0.849,0.923,0.823}0.885 & \cellcolor[rgb]{0.840,0.920,0.820}\textbf{0.916} & \cellcolor[rgb]{0.855,0.925,0.825}0.864& \cellcolor[rgb]{0.980,0.870,0.880}0.061 & \cellcolor[rgb]{0.855,0.925,0.825}0.861 \\
 & RecDev\,$\downarrow$ & \cellcolor[rgb]{0.847,0.922,0.822}0.020 & \cellcolor[rgb]{0.844,0.921,0.821}0.020& \cellcolor[rgb]{0.862,0.927,0.827}0.023 & \cellcolor[rgb]{0.840,0.920,0.820}\textbf{0.019} & \cellcolor[rgb]{0.895,0.938,0.838}0.027 & \cellcolor[rgb]{0.851,0.924,0.824}0.021& \cellcolor[rgb]{0.980,0.870,0.880}0.053 & \cellcolor[rgb]{0.851,0.924,0.824}0.021 \\
 & RDE${\times}10^{2}$\,$\downarrow$ & \cellcolor[rgb]{0.871,0.930,0.830}0.007 & \cellcolor[rgb]{0.919,0.946,0.849}0.010 & \cellcolor[rgb]{0.853,0.924,0.824}0.005 & \cellcolor[rgb]{0.882,0.934,0.834}0.008 & \cellcolor[rgb]{0.840,0.920,0.820}\textbf{0.004} & \cellcolor[rgb]{0.889,0.936,0.836}0.008& \cellcolor[rgb]{0.980,0.870,0.880}0.025 & \cellcolor[rgb]{0.892,0.937,0.837}0.008 \\
 & RQUT\,$\downarrow$ & \cellcolor[rgb]{0.956,0.959,0.865}0.233& \cellcolor[rgb]{0.980,0.870,0.880}0.498& \cellcolor[rgb]{0.870,0.930,0.830}0.108& \cellcolor[rgb]{0.990,0.966,0.880}0.297 & \cellcolor[rgb]{0.840,0.920,0.820}\textbf{0.052} & \cellcolor[rgb]{0.990,0.948,0.880}0.335& \cellcolor[rgb]{0.858,0.926,0.826}0.087 & \cellcolor[rgb]{0.990,0.943,0.880}0.365 \\
 & QPS\,$\uparrow$ & \cellcolor[rgb]{0.867,0.929,0.829}3800& \cellcolor[rgb]{0.980,0.870,0.880}1993& \cellcolor[rgb]{0.990,0.954,0.880}2807& \cellcolor[rgb]{0.856,0.925,0.825}3609 & \cellcolor[rgb]{0.988,0.917,0.880}2140 & \cellcolor[rgb]{0.840,0.920,0.820}\textbf{4033}& \cellcolor[rgb]{0.989,0.925,0.880}2208 & \cellcolor[rgb]{0.874,0.931,0.831}3740 \\
\addlinespace[3pt]
\multirow{5}{1.65cm}{MSMARCO8M} & RecW1\%\,$\uparrow$ & \cellcolor[rgb]{0.915,0.945,0.847}0.766& \cellcolor[rgb]{0.990,0.948,0.880}0.644& \cellcolor[rgb]{0.858,0.926,0.826}0.843& \cellcolor[rgb]{0.885,0.935,0.835}0.800 & \cellcolor[rgb]{0.840,0.920,0.820}\textbf{0.870} & \cellcolor[rgb]{0.984,0.892,0.880}0.547& \cellcolor[rgb]{0.982,0.881,0.880}0.514 & \cellcolor[rgb]{0.990,0.950,0.880}0.636 \\
 & RecDev\,$\downarrow$ & \cellcolor[rgb]{0.990,0.970,0.880}0.044& \cellcolor[rgb]{0.925,0.948,0.851}0.040& \cellcolor[rgb]{0.863,0.928,0.828}0.036 & \cellcolor[rgb]{0.840,0.920,0.820}\textbf{0.034} & \cellcolor[rgb]{0.914,0.945,0.846}0.039 & \cellcolor[rgb]{0.987,0.913,0.880}0.050& \cellcolor[rgb]{0.980,0.870,0.880}0.053 & \cellcolor[rgb]{0.990,0.941,0.880}0.047 \\
 & RDE${\times}10^{2}$\,$\downarrow$ & \cellcolor[rgb]{0.860,0.927,0.827}0.032& \cellcolor[rgb]{0.980,0.870,0.880}0.123& \cellcolor[rgb]{0.867,0.929,0.829}0.035& \cellcolor[rgb]{0.899,0.940,0.840}0.051 & \cellcolor[rgb]{0.840,0.920,0.820}\textbf{0.024} & \cellcolor[rgb]{0.990,0.942,0.880}0.090& \cellcolor[rgb]{0.990,0.933,0.880}0.104 & \cellcolor[rgb]{0.953,0.958,0.863}0.067 \\
 & RQUT\,$\downarrow$ & \cellcolor[rgb]{0.871,0.930,0.830}0.100& \cellcolor[rgb]{0.980,0.870,0.880}0.490& \cellcolor[rgb]{0.871,0.930,0.830}0.100& \cellcolor[rgb]{0.942,0.954,0.859}0.202 & \cellcolor[rgb]{0.840,0.920,0.820}\textbf{0.043} & \cellcolor[rgb]{0.990,0.959,0.880}0.289 & \cellcolor[rgb]{0.962,0.961,0.867}0.226 & \cellcolor[rgb]{0.948,0.956,0.861}0.209 \\
 & QPS\,$\uparrow$ & \cellcolor[rgb]{0.980,0.870,0.880}957& \cellcolor[rgb]{0.990,0.932,0.880}2042& \cellcolor[rgb]{0.988,0.920,0.880}1808& \cellcolor[rgb]{0.982,0.883,0.880}1443 & \cellcolor[rgb]{0.987,0.913,0.880}1924 & \cellcolor[rgb]{0.934,0.951,0.855}3660& \cellcolor[rgb]{0.899,0.940,0.840}4131 & \cellcolor[rgb]{0.840,0.920,0.820}\textbf{5076} \\
\addlinespace[3pt]
\multirow{5}{1.65cm}{T2I10M} & RecW1\%\,$\uparrow$ & \cellcolor[rgb]{0.974,0.965,0.873}0.449& \cellcolor[rgb]{0.986,0.907,0.880}0.207& \cellcolor[rgb]{0.873,0.931,0.831}0.645& \cellcolor[rgb]{0.990,0.968,0.880}0.427 & \cellcolor[rgb]{0.851,0.924,0.824}\textbf{0.730}& \cellcolor[rgb]{0.982,0.883,0.880}0.146& \cellcolor[rgb]{0.990,0.951,0.880}0.361 & \cellcolor[rgb]{0.980,0.870,0.880}0.113 \\
 & RecDev\,$\downarrow$ & \cellcolor[rgb]{0.990,0.962,0.880}0.047& \cellcolor[rgb]{0.916,0.945,0.847}0.042& \cellcolor[rgb]{0.840,0.920,0.820}\textbf{0.037}& \cellcolor[rgb]{0.915,0.945,0.846}0.041 & \cellcolor[rgb]{0.929,0.950,0.853}0.042 & \cellcolor[rgb]{0.990,0.941,0.880}0.049& \cellcolor[rgb]{0.990,0.953,0.880}0.047 & \cellcolor[rgb]{0.980,0.870,0.880}0.055 \\
 & RDE${\times}10^{2}$\,$\downarrow$ & \cellcolor[rgb]{0.869,0.930,0.830}0.021& \cellcolor[rgb]{0.980,0.870,0.880}0.075& \cellcolor[rgb]{0.876,0.932,0.832}0.023& \cellcolor[rgb]{0.918,0.946,0.848}0.037 & \cellcolor[rgb]{0.840,0.920,0.820}\textbf{0.014} & \cellcolor[rgb]{0.982,0.967,0.876}0.051 & \cellcolor[rgb]{0.964,0.961,0.869}0.047 & \cellcolor[rgb]{0.990,0.946,0.880}0.065 \\
 & RQUT\,$\downarrow$ & \cellcolor[rgb]{0.858,0.926,0.826}0.077& \cellcolor[rgb]{0.980,0.870,0.880}0.476& \cellcolor[rgb]{0.875,0.932,0.832}0.107& \cellcolor[rgb]{0.937,0.952,0.856}0.199 & \cellcolor[rgb]{0.840,0.920,0.820}\textbf{0.045} & \cellcolor[rgb]{0.941,0.954,0.858}0.202& \cellcolor[rgb]{0.988,0.969,0.879}0.261 & \cellcolor[rgb]{0.960,0.960,0.867}0.228 \\
 & QPS\,$\uparrow$ & \cellcolor[rgb]{0.981,0.877,0.880}2219& \cellcolor[rgb]{0.980,0.870,0.880}2006& \cellcolor[rgb]{0.982,0.881,0.880}2353& \cellcolor[rgb]{0.990,0.936,0.880}3960 & \cellcolor[rgb]{0.983,0.888,0.880}2357 & \cellcolor[rgb]{0.961,0.960,0.867}6220& \cellcolor[rgb]{0.840,0.920,0.820}\textbf{9253} & \cellcolor[rgb]{0.847,0.922,0.822}9026 \\
\bottomrule
\end{tabular}
\end{adjustbox}
\end{minipage}
\hfill
\begin{minipage}[t]{0.56\textwidth}
\centering
\captionof{table}{In-depth IVF results ($k{=}100$, $R_t{=}0.95$).}
\label{tab:ivf-k100-rt0.95-default}
\scriptsize
\setlength{\tabcolsep}{0pt}
\renewcommand{\arraystretch}{1.05}
\renewcommand{\multirowsetup}{\centering}
\begin{adjustbox}{max width=\linewidth}
\begin{tabular}{@{}c@{\hspace{4pt}}c@{\hspace{2.5pt}}c@{\hspace{2.5pt}}c@{\hspace{2.5pt}}c@{\hspace{2.5pt}}c@{\hspace{2.5pt}}c@{\hspace{2.5pt}}c@{\hspace{2.5pt}}c@{\hspace{2.5pt}}c@{\hspace{2.5pt}}c@{\hspace{2.5pt}}c@{\hspace{2.5pt}}c@{\hspace{2.5pt}}c@{}}
\toprule
\textbf{Dataset} & \textbf{Measure} & \rotatebox{90}{\textbf{Quake}} & \rotatebox{90}{\textbf{ConANN}} & \rotatebox{90}{\textbf{Auncel}} & \rotatebox{90}{\textbf{QBAT}} & \rotatebox{90}{\textbf{DARTH+}} & \rotatebox{90}{\textbf{DARTH+LB}} & \rotatebox{90}{\textbf{LIRA}} & \rotatebox{90}{\textbf{LAET}} & \rotatebox{90}{\textbf{PCE-IVFPQ}} & \rotatebox{90}{\textbf{PatienceEE}} & \rotatebox{90}{\textbf{SPANN}} & \rotatebox{90}{\textbf{REM}} \\
\midrule
\multirow{5}{1.65cm}{GIST1M} & RecW1\%\,$\uparrow$ & \cellcolor[rgb]{0.980,0.870,0.880}0.075 & \cellcolor[rgb]{0.889,0.936,0.836}0.736 & \cellcolor[rgb]{0.877,0.932,0.832}0.775 & \cellcolor[rgb]{0.876,0.932,0.832}0.780 & \cellcolor[rgb]{0.861,0.927,0.827}0.830 & \cellcolor[rgb]{0.840,0.920,0.820}\textbf{0.904} & \cellcolor[rgb]{0.975,0.965,0.874}0.523 & \cellcolor[rgb]{0.914,0.945,0.846}0.665 & \cellcolor[rgb]{0.871,0.930,0.830}0.796 & \cellcolor[rgb]{0.871,0.930,0.830}0.796 & \cellcolor[rgb]{0.990,0.943,0.880}0.352 & \cellcolor[rgb]{0.888,0.936,0.836}0.739 \\
 & RecDev\,$\downarrow$ & \cellcolor[rgb]{0.980,0.870,0.880}0.574 & \cellcolor[rgb]{0.848,0.923,0.823}0.045 & \cellcolor[rgb]{0.844,0.921,0.821}0.036 & \cellcolor[rgb]{0.842,0.921,0.821}0.032 & \cellcolor[rgb]{0.841,0.920,0.820}0.030 & \cellcolor[rgb]{0.844,0.921,0.821}0.037 & \cellcolor[rgb]{0.848,0.923,0.823}0.045 & \cellcolor[rgb]{0.848,0.923,0.823}0.046 & \cellcolor[rgb]{0.840,0.920,0.820}\textbf{0.027} & \cellcolor[rgb]{0.844,0.921,0.821}0.036 & \cellcolor[rgb]{0.852,0.924,0.824}0.055 & \cellcolor[rgb]{0.848,0.923,0.823}0.046 \\
 & RDE${\times}10^{2}$\,$\downarrow$ & \cellcolor[rgb]{0.980,0.870,0.880}2.598 & \cellcolor[rgb]{0.845,0.922,0.822}0.078 & \cellcolor[rgb]{0.846,0.922,0.822}0.085 & \cellcolor[rgb]{0.846,0.922,0.822}0.089 & \cellcolor[rgb]{0.844,0.921,0.821}0.066 & \cellcolor[rgb]{0.840,0.920,0.820}\textbf{0.024} & \cellcolor[rgb]{0.847,0.922,0.822}0.100 & \cellcolor[rgb]{0.843,0.921,0.821}0.060 & \cellcolor[rgb]{0.845,0.922,0.822}0.079 & \cellcolor[rgb]{0.844,0.921,0.821}0.062 & \cellcolor[rgb]{0.990,0.963,0.880}1.420 & \cellcolor[rgb]{0.845,0.922,0.822}0.078 \\
 & RQUT\,$\downarrow$ & \cellcolor[rgb]{0.980,0.870,0.880}0.994 & \cellcolor[rgb]{0.920,0.947,0.849}0.341 & \cellcolor[rgb]{0.923,0.948,0.850}0.347 & \cellcolor[rgb]{0.926,0.949,0.852}0.356 & \cellcolor[rgb]{0.895,0.938,0.838}0.268 & \cellcolor[rgb]{0.840,0.920,0.820}\textbf{0.052} & \cellcolor[rgb]{0.892,0.937,0.837}0.255 & \cellcolor[rgb]{0.874,0.931,0.831}0.184 & \cellcolor[rgb]{0.905,0.942,0.842}0.300 & \cellcolor[rgb]{0.894,0.938,0.838}0.262 & \cellcolor[rgb]{0.878,0.933,0.833}0.201 & \cellcolor[rgb]{0.926,0.949,0.851}0.355 \\
 & QPS\,$\uparrow$ & \cellcolor[rgb]{0.840,0.920,0.820}\textbf{1276} & \cellcolor[rgb]{0.988,0.917,0.880}288 & \cellcolor[rgb]{0.990,0.950,0.880}510 & \cellcolor[rgb]{0.990,0.950,0.880}509 & \cellcolor[rgb]{0.990,0.941,0.880}442 & \cellcolor[rgb]{0.984,0.894,0.880}171 & \cellcolor[rgb]{0.980,0.870,0.880}47 & \cellcolor[rgb]{0.985,0.901,0.880}205 & \cellcolor[rgb]{0.986,0.906,0.880}230 & \cellcolor[rgb]{0.990,0.945,0.880}466 & \cellcolor[rgb]{0.985,0.900,0.880}200 & \cellcolor[rgb]{0.989,0.926,0.880}332 \\
\addlinespace[3pt]
\multirow{5}{1.65cm}{UCASELAW7M} & RecW1\%\,$\uparrow$ & \cellcolor[rgb]{0.982,0.882,0.880}0.086 & \cellcolor[rgb]{0.990,0.964,0.880}0.419 & \cellcolor[rgb]{0.990,0.961,0.880}0.402 & \cellcolor[rgb]{0.990,0.968,0.880}0.441 & \cellcolor[rgb]{0.894,0.938,0.838}0.673 & \cellcolor[rgb]{0.840,0.920,0.820}\textbf{0.854} & \cellcolor[rgb]{0.980,0.870,0.880}0.045 & \cellcolor[rgb]{0.981,0.967,0.876}0.469 & \cellcolor[rgb]{0.974,0.965,0.873}0.486 & \cellcolor[rgb]{0.988,0.969,0.879}0.455 & \cellcolor[rgb]{0.990,0.952,0.880}0.361 & \cellcolor[rgb]{0.990,0.960,0.880}0.398 \\
 & RecDev\,$\downarrow$ & \cellcolor[rgb]{0.980,0.870,0.880}0.253 & \cellcolor[rgb]{0.858,0.926,0.826}0.057 & \cellcolor[rgb]{0.853,0.924,0.824}0.053 & \cellcolor[rgb]{0.852,0.924,0.824}0.052 & \cellcolor[rgb]{0.840,0.920,0.820}\textbf{0.042} & \cellcolor[rgb]{0.843,0.921,0.821}0.045 & \cellcolor[rgb]{0.871,0.930,0.830}0.069 & \cellcolor[rgb]{0.853,0.924,0.824}0.053 & \cellcolor[rgb]{0.844,0.921,0.821}0.045 & \cellcolor[rgb]{0.857,0.926,0.826}0.056 & \cellcolor[rgb]{0.855,0.925,0.825}0.055 & \cellcolor[rgb]{0.859,0.926,0.826}0.058 \\
 & RDE${\times}10^{2}$\,$\downarrow$ & \cellcolor[rgb]{0.980,0.870,0.880}1.576 & \cellcolor[rgb]{0.864,0.928,0.828}0.179 & \cellcolor[rgb]{0.867,0.929,0.829}0.195 & \cellcolor[rgb]{0.868,0.929,0.829}0.207 & \cellcolor[rgb]{0.850,0.923,0.823}0.090 & \cellcolor[rgb]{0.840,0.920,0.820}\textbf{0.024} & \cellcolor[rgb]{0.935,0.952,0.855}0.562 & \cellcolor[rgb]{0.862,0.927,0.827}0.166 & \cellcolor[rgb]{0.866,0.929,0.829}0.191 & \cellcolor[rgb]{0.864,0.928,0.828}0.178 & \cellcolor[rgb]{0.870,0.930,0.830}0.220 & \cellcolor[rgb]{0.865,0.928,0.828}0.183 \\
 & RQUT\,$\downarrow$ & \cellcolor[rgb]{0.980,0.870,0.880}0.827 & \cellcolor[rgb]{0.906,0.942,0.843}0.242 & \cellcolor[rgb]{0.907,0.942,0.843}0.243 & \cellcolor[rgb]{0.904,0.941,0.842}0.237 & \cellcolor[rgb]{0.879,0.933,0.833}0.159 & \cellcolor[rgb]{0.840,0.920,0.820}\textbf{0.029} & \cellcolor[rgb]{0.878,0.933,0.833}0.157 & \cellcolor[rgb]{0.889,0.936,0.836}0.192 & \cellcolor[rgb]{0.919,0.946,0.848}0.270 & \cellcolor[rgb]{0.912,0.944,0.845}0.254 & \cellcolor[rgb]{0.897,0.939,0.839}0.218 & \cellcolor[rgb]{0.906,0.942,0.843}0.242 \\
 & QPS\,$\uparrow$ & \cellcolor[rgb]{0.840,0.920,0.820}\textbf{805} & \cellcolor[rgb]{0.983,0.886,0.880}73 & \cellcolor[rgb]{0.986,0.908,0.880}144 & \cellcolor[rgb]{0.982,0.884,0.880}66 & \cellcolor[rgb]{0.982,0.882,0.880}61 & \cellcolor[rgb]{0.980,0.870,0.880}22 & \cellcolor[rgb]{0.980,0.871,0.880}26 & \cellcolor[rgb]{0.983,0.888,0.880}79 & \cellcolor[rgb]{0.982,0.882,0.880}62 & \cellcolor[rgb]{0.987,0.913,0.880}163 & \cellcolor[rgb]{0.982,0.882,0.880}61 & \cellcolor[rgb]{0.983,0.889,0.880}82 \\
\addlinespace[3pt]
\multirow{5}{1.65cm}{DEEP10M} & RecW1\%\,$\uparrow$ & \cellcolor[rgb]{0.888,0.936,0.836}0.765 & \cellcolor[rgb]{0.958,0.959,0.866}0.622 & \cellcolor[rgb]{0.898,0.939,0.839}0.737 & \cellcolor[rgb]{0.903,0.941,0.841}0.726 & \cellcolor[rgb]{0.878,0.932,0.833}0.794 & \cellcolor[rgb]{0.840,0.920,0.820}\textbf{0.899} & \cellcolor[rgb]{0.980,0.870,0.880}0.227 & \cellcolor[rgb]{0.941,0.954,0.858}0.654 & \cellcolor[rgb]{0.957,0.959,0.865}0.625 & \cellcolor[rgb]{0.925,0.948,0.851}0.684 & \cellcolor[rgb]{0.939,0.953,0.857}0.658 & \cellcolor[rgb]{0.982,0.967,0.876}0.578 \\
 & RecDev\,$\downarrow$ & \cellcolor[rgb]{0.842,0.921,0.821}0.036 & \cellcolor[rgb]{0.987,0.914,0.880}0.057 & \cellcolor[rgb]{0.880,0.933,0.833}0.040 & \cellcolor[rgb]{0.850,0.923,0.823}0.037 & \cellcolor[rgb]{0.840,0.920,0.820}\textbf{0.035} & \cellcolor[rgb]{0.879,0.933,0.833}0.040 & \cellcolor[rgb]{0.980,0.870,0.880}0.061 & \cellcolor[rgb]{0.964,0.961,0.869}0.046 & \cellcolor[rgb]{0.859,0.926,0.826}0.037 & \cellcolor[rgb]{0.961,0.960,0.867}0.046 & \cellcolor[rgb]{0.905,0.942,0.842}0.042 & \cellcolor[rgb]{0.983,0.886,0.880}0.060 \\
 & RDE${\times}10^{2}$\,$\downarrow$ & \cellcolor[rgb]{0.990,0.955,0.880}0.156 & \cellcolor[rgb]{0.990,0.949,0.880}0.165 & \cellcolor[rgb]{0.990,0.968,0.880}0.141 & \cellcolor[rgb]{0.990,0.963,0.880}0.147 & \cellcolor[rgb]{0.938,0.953,0.857}0.108 & \cellcolor[rgb]{0.840,0.920,0.820}\textbf{0.034} & \cellcolor[rgb]{0.980,0.870,0.880}0.241 & \cellcolor[rgb]{0.990,0.962,0.880}0.147 & \cellcolor[rgb]{0.989,0.926,0.880}0.193 & \cellcolor[rgb]{0.990,0.968,0.880}0.140 & \cellcolor[rgb]{0.973,0.964,0.872}0.128 & \cellcolor[rgb]{0.990,0.948,0.880}0.166 \\
 & RQUT\,$\downarrow$ & \cellcolor[rgb]{0.980,0.870,0.880}0.333 & \cellcolor[rgb]{0.982,0.883,0.880}0.317 & \cellcolor[rgb]{0.985,0.899,0.880}0.298 & \cellcolor[rgb]{0.982,0.885,0.880}0.315 & \cellcolor[rgb]{0.990,0.942,0.880}0.240 & \cellcolor[rgb]{0.840,0.920,0.820}\textbf{0.045} & \cellcolor[rgb]{0.941,0.954,0.858}0.150 & \cellcolor[rgb]{0.986,0.906,0.880}0.290 & \cellcolor[rgb]{0.981,0.877,0.880}0.324 & \cellcolor[rgb]{0.983,0.889,0.880}0.310 & \cellcolor[rgb]{0.990,0.958,0.880}0.210 & \cellcolor[rgb]{0.984,0.897,0.880}0.301 \\
 & QPS\,$\uparrow$ & \cellcolor[rgb]{0.990,0.932,0.880}1221 & \cellcolor[rgb]{0.990,0.952,0.880}1583 & \cellcolor[rgb]{0.922,0.947,0.850}2478 & \cellcolor[rgb]{0.987,0.969,0.879}1942 & \cellcolor[rgb]{0.959,0.960,0.866}2175 & \cellcolor[rgb]{0.988,0.918,0.880}1035 & \cellcolor[rgb]{0.980,0.870,0.880}439 & \cellcolor[rgb]{0.990,0.970,0.880}1920 & \cellcolor[rgb]{0.990,0.941,0.880}1390 & \cellcolor[rgb]{0.840,0.920,0.820}\textbf{3402} & \cellcolor[rgb]{0.990,0.952,0.880}1583 & \cellcolor[rgb]{0.973,0.964,0.873}2056 \\
\addlinespace[3pt]
\multirow{5}{1.65cm}{GLOVE1M} & RecW1\%\,$\uparrow$ & \cellcolor[rgb]{0.840,0.920,0.820}\textbf{0.977} & \cellcolor[rgb]{0.898,0.939,0.839}0.872 & \cellcolor[rgb]{0.985,0.899,0.880}0.592 & \cellcolor[rgb]{0.899,0.940,0.840}0.869 & \cellcolor[rgb]{0.888,0.936,0.836}0.889 & \cellcolor[rgb]{0.871,0.930,0.830}0.921 & \cellcolor[rgb]{0.923,0.948,0.850}0.840 & \cellcolor[rgb]{0.990,0.935,0.880}0.662 & \cellcolor[rgb]{0.893,0.938,0.838}0.880 & \cellcolor[rgb]{0.915,0.945,0.847}0.849 & \cellcolor[rgb]{0.980,0.870,0.880}0.539 & \cellcolor[rgb]{0.898,0.939,0.839}0.871 \\
 & RecDev\,$\downarrow$ & \cellcolor[rgb]{0.988,0.921,0.880}0.047 & \cellcolor[rgb]{0.847,0.922,0.822}0.021 & \cellcolor[rgb]{0.986,0.904,0.880}0.050 & \cellcolor[rgb]{0.847,0.922,0.822}0.021 & \cellcolor[rgb]{0.840,0.920,0.820}\textbf{0.020} & \cellcolor[rgb]{0.895,0.938,0.838}0.028 & \cellcolor[rgb]{0.864,0.928,0.828}0.023 & \cellcolor[rgb]{0.937,0.952,0.856}0.032 & \cellcolor[rgb]{0.842,0.921,0.821}0.020 & \cellcolor[rgb]{0.891,0.937,0.837}0.027 & \cellcolor[rgb]{0.980,0.870,0.880}0.055 & \cellcolor[rgb]{0.851,0.924,0.824}0.021 \\
 & RDE${\times}10^{2}$\,$\downarrow$ & \cellcolor[rgb]{0.840,0.920,0.820}\textbf{0.001} & \cellcolor[rgb]{0.980,0.871,0.880}0.016 & \cellcolor[rgb]{0.891,0.937,0.837}0.004 & \cellcolor[rgb]{0.980,0.872,0.880}0.016 & \cellcolor[rgb]{0.987,0.911,0.880}0.013 & \cellcolor[rgb]{0.959,0.960,0.866}0.007 & \cellcolor[rgb]{0.986,0.908,0.880}0.014 & \cellcolor[rgb]{0.988,0.920,0.880}0.013 & \cellcolor[rgb]{0.983,0.887,0.880}0.015 & \cellcolor[rgb]{0.988,0.918,0.880}0.013 & \cellcolor[rgb]{0.980,0.870,0.880}0.016 & \cellcolor[rgb]{0.980,0.871,0.880}0.016 \\
 & RQUT\,$\downarrow$ & \cellcolor[rgb]{0.840,0.920,0.820}\textbf{0.000} & \cellcolor[rgb]{0.982,0.879,0.880}0.409 & \cellcolor[rgb]{0.863,0.928,0.828}0.041 & \cellcolor[rgb]{0.982,0.881,0.880}0.405 & \cellcolor[rgb]{0.990,0.941,0.880}0.290 & \cellcolor[rgb]{0.870,0.930,0.830}0.053 & \cellcolor[rgb]{0.990,0.936,0.880}0.303 & \cellcolor[rgb]{0.975,0.965,0.873}0.195 & \cellcolor[rgb]{0.984,0.895,0.880}0.380 & \cellcolor[rgb]{0.990,0.934,0.880}0.307 & \cellcolor[rgb]{0.960,0.960,0.867}0.177 & \cellcolor[rgb]{0.980,0.870,0.880}0.425 \\
 & QPS\,$\uparrow$ & \cellcolor[rgb]{0.990,0.956,0.880}117 & \cellcolor[rgb]{0.866,0.929,0.829}160 & \cellcolor[rgb]{0.984,0.896,0.880}90 & \cellcolor[rgb]{0.864,0.928,0.828}160 & \cellcolor[rgb]{0.891,0.937,0.837}150 & \cellcolor[rgb]{0.988,0.916,0.880}97 & \cellcolor[rgb]{0.980,0.870,0.880}80 & \cellcolor[rgb]{0.990,0.948,0.880}112 & \cellcolor[rgb]{0.860,0.927,0.827}162 & \cellcolor[rgb]{0.840,0.920,0.820}\textbf{169} & \cellcolor[rgb]{0.963,0.961,0.868}131 & \cellcolor[rgb]{0.874,0.931,0.831}157 \\
\addlinespace[3pt]
\multirow{5}{1.65cm}{MSMARCO8M} & RecW1\%\,$\uparrow$ & \cellcolor[rgb]{0.981,0.874,0.880}0.317 & \cellcolor[rgb]{0.986,0.904,0.880}0.380 & \cellcolor[rgb]{0.990,0.936,0.880}0.457 & \cellcolor[rgb]{0.990,0.956,0.880}0.519 & \cellcolor[rgb]{0.924,0.948,0.851}0.658 & \cellcolor[rgb]{0.840,0.920,0.820}\textbf{0.821} & \cellcolor[rgb]{0.980,0.870,0.880}0.308 & \cellcolor[rgb]{0.990,0.963,0.880}0.543 & \cellcolor[rgb]{0.990,0.927,0.880}0.430 & \cellcolor[rgb]{0.990,0.944,0.880}0.480 & \cellcolor[rgb]{0.967,0.962,0.870}0.597 & \cellcolor[rgb]{0.985,0.899,0.880}0.371 \\
 & RecDev\,$\downarrow$ & \cellcolor[rgb]{0.980,0.870,0.880}0.095 & \cellcolor[rgb]{0.972,0.964,0.872}0.066 & \cellcolor[rgb]{0.942,0.954,0.859}0.061 & \cellcolor[rgb]{0.876,0.932,0.832}0.050 & \cellcolor[rgb]{0.840,0.920,0.820}\textbf{0.042} & \cellcolor[rgb]{0.852,0.924,0.824}0.044 & \cellcolor[rgb]{0.892,0.937,0.837}0.053 & \cellcolor[rgb]{0.899,0.940,0.840}0.055 & \cellcolor[rgb]{0.865,0.928,0.828}0.047 & \cellcolor[rgb]{0.930,0.950,0.853}0.060 & \cellcolor[rgb]{0.865,0.928,0.828}0.047 & \cellcolor[rgb]{0.980,0.967,0.876}0.067 \\
 & RDE${\times}10^{2}$\,$\downarrow$ & \cellcolor[rgb]{0.980,0.870,0.880}0.621 & \cellcolor[rgb]{0.952,0.957,0.863}0.265 & \cellcolor[rgb]{0.955,0.958,0.865}0.272 & \cellcolor[rgb]{0.910,0.943,0.845}0.198 & \cellcolor[rgb]{0.869,0.930,0.830}0.106 & \cellcolor[rgb]{0.840,0.920,0.820}\textbf{0.035} & \cellcolor[rgb]{0.912,0.944,0.845}0.200 & \cellcolor[rgb]{0.941,0.954,0.858}0.248 & \cellcolor[rgb]{0.908,0.943,0.844}0.195 & \cellcolor[rgb]{0.947,0.956,0.861}0.258 & \cellcolor[rgb]{0.873,0.931,0.831}0.116 & \cellcolor[rgb]{0.956,0.959,0.865}0.272 \\
 & RQUT\,$\downarrow$ & \cellcolor[rgb]{0.980,0.870,0.880}0.562 & \cellcolor[rgb]{0.970,0.963,0.871}0.269 & \cellcolor[rgb]{0.990,0.968,0.880}0.306 & \cellcolor[rgb]{0.969,0.963,0.871}0.268 & \cellcolor[rgb]{0.896,0.939,0.839}0.157 & \cellcolor[rgb]{0.840,0.920,0.820}\textbf{0.035} & \cellcolor[rgb]{0.897,0.939,0.839}0.161 & \cellcolor[rgb]{0.990,0.969,0.880}0.301 & \cellcolor[rgb]{0.964,0.961,0.869}0.261 & \cellcolor[rgb]{0.990,0.967,0.880}0.307 & \cellcolor[rgb]{0.892,0.937,0.837}0.149 & \cellcolor[rgb]{0.968,0.963,0.870}0.266 \\
 & QPS\,$\uparrow$ & \cellcolor[rgb]{0.988,0.918,0.880}22 & \cellcolor[rgb]{0.934,0.951,0.855}48 & \cellcolor[rgb]{0.844,0.921,0.821}66 & \cellcolor[rgb]{0.990,0.963,0.880}36 & \cellcolor[rgb]{0.990,0.930,0.880}25 & \cellcolor[rgb]{0.980,0.870,0.880}11 & \cellcolor[rgb]{0.982,0.880,0.880}13 & \cellcolor[rgb]{0.891,0.937,0.837}55 & \cellcolor[rgb]{0.966,0.962,0.869}43 & \cellcolor[rgb]{0.840,0.920,0.820}\textbf{67} & \cellcolor[rgb]{0.980,0.871,0.880}11 & \cellcolor[rgb]{0.957,0.959,0.866}44 \\
\addlinespace[3pt]
\multirow{5}{1.65cm}{T2I10M} & RecW1\%\,$\uparrow$ & \cellcolor[rgb]{0.840,0.920,0.820}\textbf{1.000} & \cellcolor[rgb]{0.990,0.947,0.880}0.449 & \cellcolor[rgb]{0.990,0.968,0.880}0.560 & \cellcolor[rgb]{0.990,0.937,0.880}0.395 & \cellcolor[rgb]{0.951,0.957,0.863}0.664 & \cellcolor[rgb]{0.885,0.935,0.835}0.838 & \cellcolor[rgb]{0.980,0.870,0.880}0.140 & \cellcolor[rgb]{0.974,0.965,0.873}0.608 & \cellcolor[rgb]{0.990,0.932,0.880}0.367 & \cellcolor[rgb]{0.989,0.970,0.879}0.573 & \cellcolor[rgb]{0.980,0.967,0.876}0.593 & \cellcolor[rgb]{0.990,0.946,0.880}0.443 \\
 & RecDev\,$\downarrow$ & \cellcolor[rgb]{0.990,0.966,0.880}0.050 & \cellcolor[rgb]{0.989,0.925,0.880}0.055 & \cellcolor[rgb]{0.924,0.948,0.851}0.046 & \cellcolor[rgb]{0.980,0.967,0.876}0.049 & \cellcolor[rgb]{0.840,0.920,0.820}\textbf{0.039} & \cellcolor[rgb]{0.874,0.931,0.831}0.042 & \cellcolor[rgb]{0.980,0.870,0.880}0.060 & \cellcolor[rgb]{0.895,0.938,0.838}0.044 & \cellcolor[rgb]{0.912,0.944,0.845}0.045 & \cellcolor[rgb]{0.962,0.961,0.868}0.048 & \cellcolor[rgb]{0.934,0.951,0.855}0.046 & \cellcolor[rgb]{0.988,0.916,0.880}0.056 \\
 & RDE${\times}10^{2}$\,$\downarrow$ & \cellcolor[rgb]{0.840,0.920,0.820}\textbf{0.000} & \cellcolor[rgb]{0.987,0.914,0.880}0.059 & \cellcolor[rgb]{0.990,0.928,0.880}0.055 & \cellcolor[rgb]{0.980,0.870,0.880}0.072 & \cellcolor[rgb]{0.990,0.963,0.880}0.039 & \cellcolor[rgb]{0.879,0.933,0.833}0.012 & \cellcolor[rgb]{0.983,0.887,0.880}0.067 & \cellcolor[rgb]{0.989,0.926,0.880}0.055 & \cellcolor[rgb]{0.983,0.886,0.880}0.067 & \cellcolor[rgb]{0.990,0.932,0.880}0.053 & \cellcolor[rgb]{0.990,0.954,0.880}0.043 & \cellcolor[rgb]{0.987,0.913,0.880}0.059 \\
 & RQUT\,$\downarrow$ & \cellcolor[rgb]{0.840,0.920,0.820}\textbf{0.000} & \cellcolor[rgb]{0.987,0.913,0.880}0.260 & \cellcolor[rgb]{0.985,0.897,0.880}0.281 & \cellcolor[rgb]{0.982,0.881,0.880}0.303 & \cellcolor[rgb]{0.990,0.938,0.880}0.221 & \cellcolor[rgb]{0.866,0.929,0.829}0.035 & \cellcolor[rgb]{0.924,0.948,0.850}0.100 & \cellcolor[rgb]{0.988,0.921,0.880}0.250 & \cellcolor[rgb]{0.980,0.870,0.880}0.317 & \cellcolor[rgb]{0.985,0.899,0.880}0.279 & \cellcolor[rgb]{0.990,0.963,0.880}0.173 & \cellcolor[rgb]{0.987,0.911,0.880}0.263 \\
 & QPS\,$\uparrow$ & \cellcolor[rgb]{0.980,0.870,0.880}28 & \cellcolor[rgb]{0.889,0.936,0.836}752 & \cellcolor[rgb]{0.882,0.934,0.834}779 & \cellcolor[rgb]{0.990,0.945,0.880}340 & \cellcolor[rgb]{0.967,0.962,0.870}541 & \cellcolor[rgb]{0.990,0.929,0.880}251 & \cellcolor[rgb]{0.981,0.876,0.880}53 & \cellcolor[rgb]{0.889,0.936,0.836}752 & \cellcolor[rgb]{0.990,0.953,0.880}383 & \cellcolor[rgb]{0.840,0.920,0.820}\textbf{937} & \cellcolor[rgb]{0.990,0.934,0.880}278 & \cellcolor[rgb]{0.929,0.950,0.853}637 \\
\bottomrule
\end{tabular}
\end{adjustbox}
\end{minipage}
\end{table*}

\subsubsection{Beyond Average Recall Analysis}
So far, we have compared methods by average recall, following standard ANNS evaluation practices~\cite{aumuller2020annbenchmarks,simhadri2024bigannresults,zhang2026vecbench,azizi2025benchmark,lu2026depth}.
However, since declarative recall aims to meet the target for individual queries, measures beyond average recall are necessary to reveal how structural differences affect method performance.
Tables~\ref{tab:hnsw-k100-rt0.95-default} and~\ref{tab:ivf-k100-rt0.95-default} report these measures (Section~\ref{sec:quality-measures}) for HNSW and IVF, respectively, using default workloads, $k=100$, and $R_t=0.95$.
Results are color-coded from red (worst) to green (best), with the best value per row in bold and arrows indicating the preferred direction.

Overall, DARTH+ variants dominate result quality across both index types.
DARTH+LB achieves the best RecW1\% (0.861 and 0.873 for HNSW and IVF), RQUT (0.046 and 0.042), and RDE (0.020 and 0.022), sharing the best HNSW RDE with Ada-Ef.
DARTH+ achieves the lowest RecDev on both indexes (0.031 and 0.035), sharing first place with ANNiE-q on HNSW.
Despite its superior RecW1\% and RQUT, DARTH+LB exhibits higher RecDev due to its conservative lower-bound predictor.
On HNSW, ANNiE-q and Ada-Ef also perform well across result quality measures.
ANNiE-s exhibits the worst RQUT (0.494) and RDE (0.094), and has the lowest QPS (1974).

REM, LAET, and PiP achieve the highest QPS (6244--6382), but exhibit considerably lower per-query result quality, with LAET achieving the worst RecW1\% (0.432).

For IVF, PatienceEE and Auncel achieve the highest QPS (867 and 678), but trail DARTH+ variants in result quality.
DARTH+ offers a good quality--throughput trade-off (566 QPS), while the more conservative DARTH+LB sacrifices throughput (265 QPS).
Quake exhibits the worst RecDev (0.176), RDE (0.825), and RQUT (0.453).
Even though LIRA and SPANN achieve relatively low RQUT (0.188), they exhibit poor RecW1\%, particularly LIRA (0.347), which also achieves the lowest QPS (110).

These results demonstrate that average recall alone can lead to misleading comparisons, hiding substantial differences in per-query result quality and quality--throughput trade-offs.
Similar trends persist across values of $k$ and recall targets, with full results available in our supplementary material~\cite{endorsuppl}.

\begin{figure*}[t]
    \begin{minipage}[t]{0.49\textwidth}
        \centering
        \includegraphics[width=0.74\linewidth]{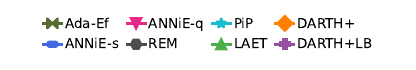}

        \begin{subfigure}[t]{0.32\linewidth}
            \centering
            \includegraphics[width=\textwidth]{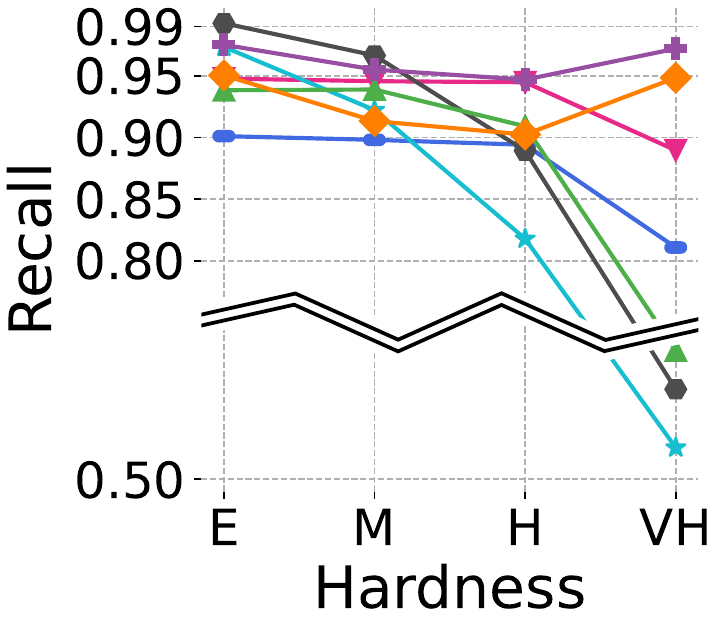}
            \caption{DEEP10M, $R_t{=}0.90$}
        \end{subfigure}%
        \hfill
        \begin{subfigure}[t]{0.32\linewidth}
            \centering
            \includegraphics[width=\textwidth]{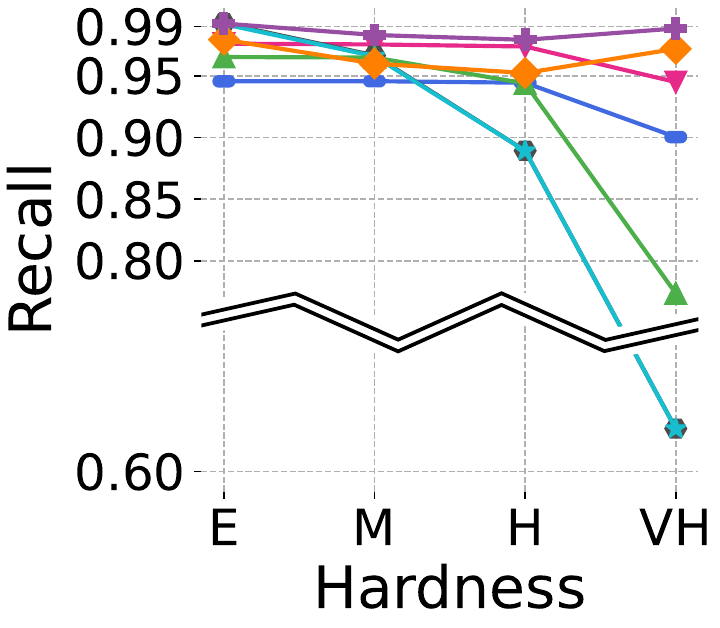}
            \caption{DEEP10M, $R_t{=}0.95$}
        \end{subfigure}%
        \hfill
        \begin{subfigure}[t]{0.32\linewidth}
            \centering
            \includegraphics[width=\textwidth]{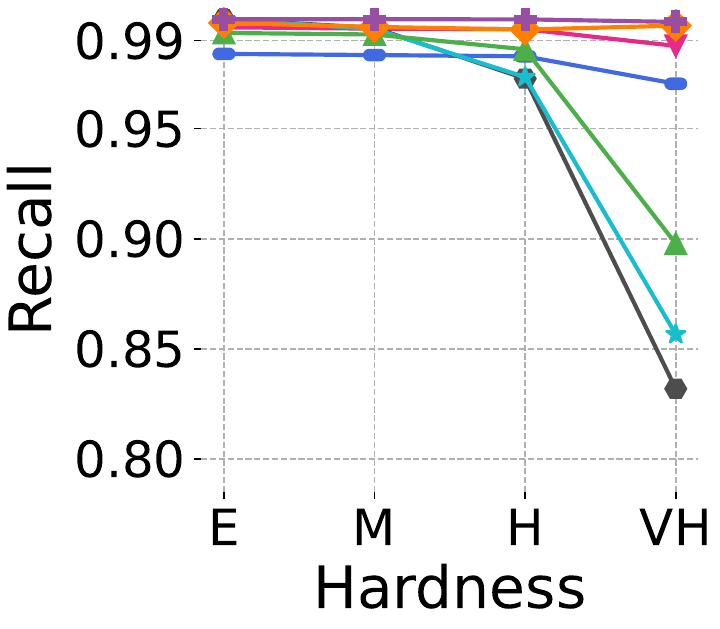}
            \caption{DEEP10M, $R_t{=}0.99$}
        \end{subfigure}

        \medskip

        \begin{subfigure}[t]{0.32\linewidth}
            \centering
            \includegraphics[width=\textwidth]{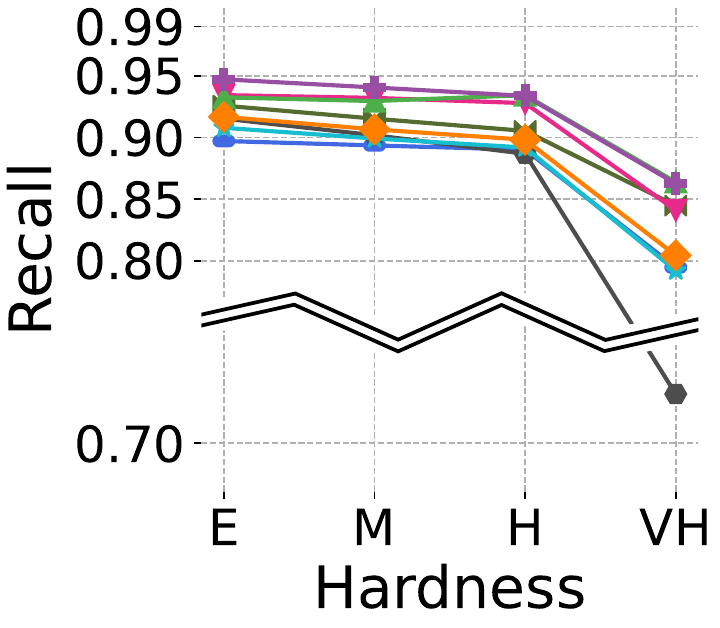}
            \caption{GLOVE1M, $R_t{=}0.90$}
        \end{subfigure}%
        \hfill
        \begin{subfigure}[t]{0.32\linewidth}
            \centering
            \includegraphics[width=\textwidth]{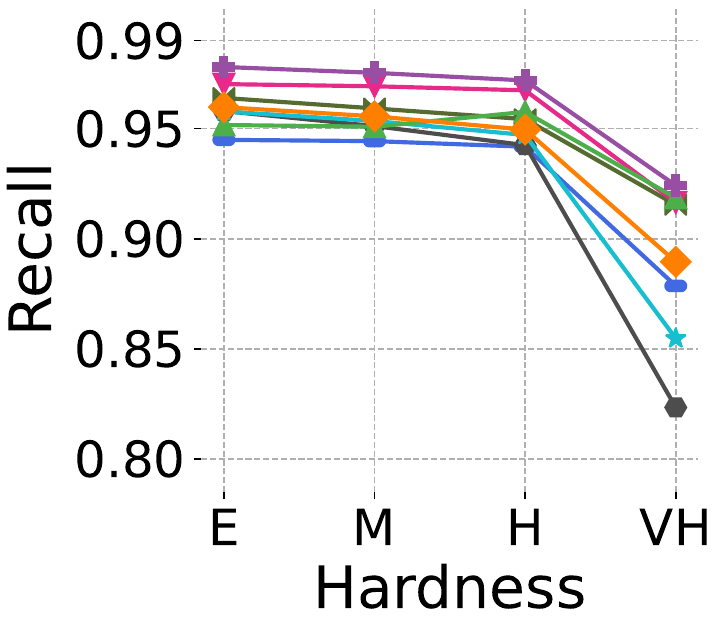}
            \caption{GLOVE1M, $R_t{=}0.95$}
        \end{subfigure}%
        \hfill
        \begin{subfigure}[t]{0.32\linewidth}
            \centering
            \includegraphics[width=\textwidth]{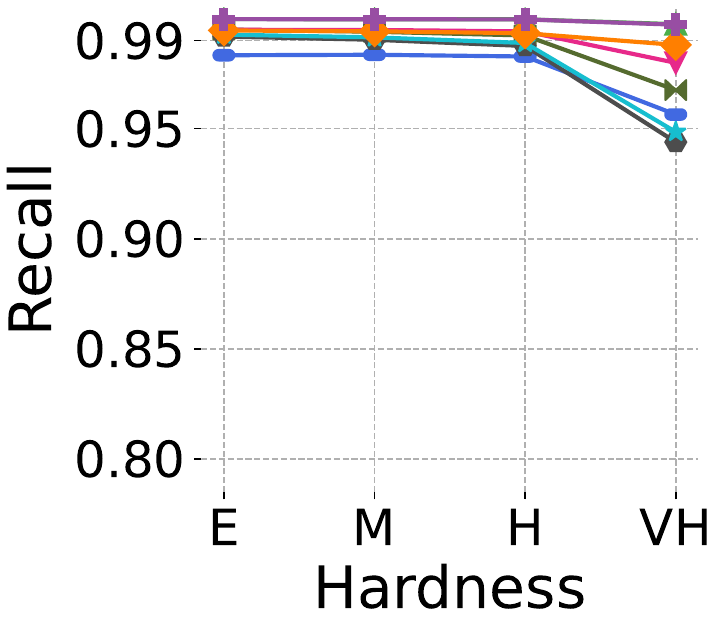}
            \caption{GLOVE1M, $R_t{=}0.99$}
        \end{subfigure}
        \vspace{-0.3cm}
        \caption{HNSW Recall v.~hardness ($k{=}100$; $R_t \in \{0.9, 0.95, 0.99\}$)}
        \label{fig:recall-vs-hardness-hnsw}
    \end{minipage}%
    \hfill
    \begin{minipage}[t]{0.49\textwidth}
        \centering
        \includegraphics[width=0.96\linewidth]{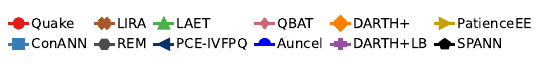}

        \begin{subfigure}[t]{0.32\linewidth}
            \centering
            \includegraphics[width=\textwidth]{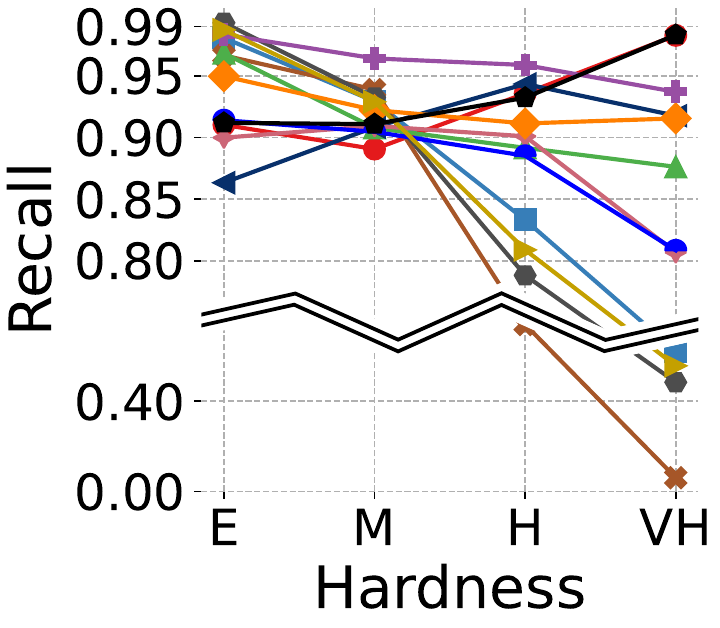}
            \caption{DEEP10M, $R_t{=}0.90$}
        \end{subfigure}%
        \hfill
        \begin{subfigure}[t]{0.32\linewidth}
            \centering
            \includegraphics[width=\textwidth]{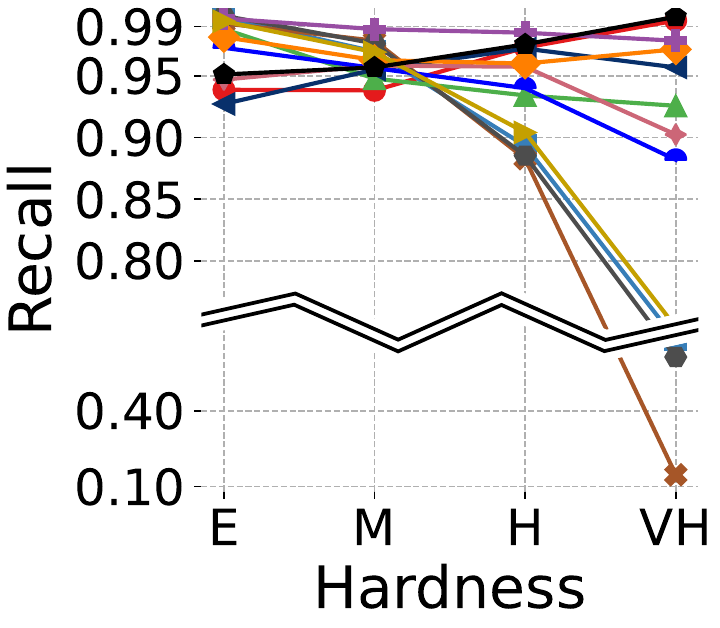}
            \caption{DEEP10M, $R_t{=}0.95$}
        \end{subfigure}%
        \hfill
        \begin{subfigure}[t]{0.32\linewidth}
            \centering
            \includegraphics[width=\textwidth]{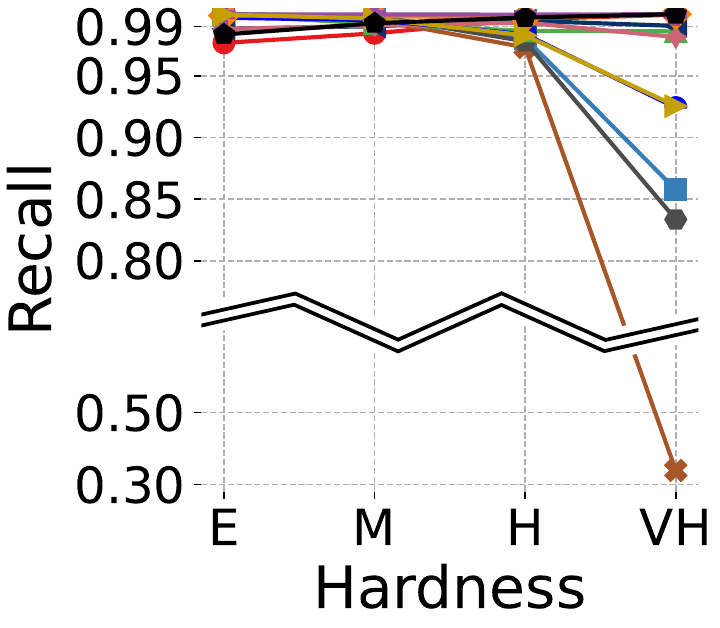}
            \caption{DEEP10M, $R_t{=}0.99$}
        \end{subfigure}

        \medskip

        \begin{subfigure}[t]{0.32\linewidth}
            \centering
            \includegraphics[width=\textwidth]{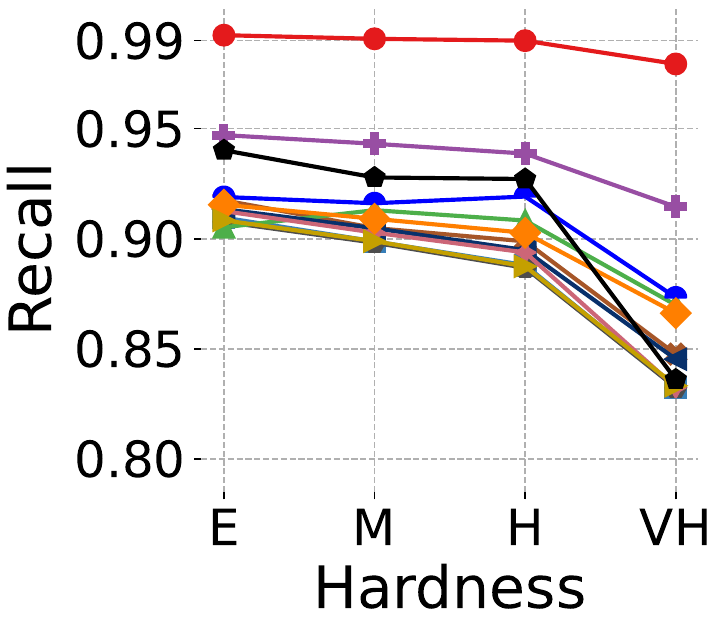}
            \caption{GLOVE1M, $R_t{=}0.90$}
        \end{subfigure}%
        \hfill
        \begin{subfigure}[t]{0.32\linewidth}
            \centering
            \includegraphics[width=\textwidth]{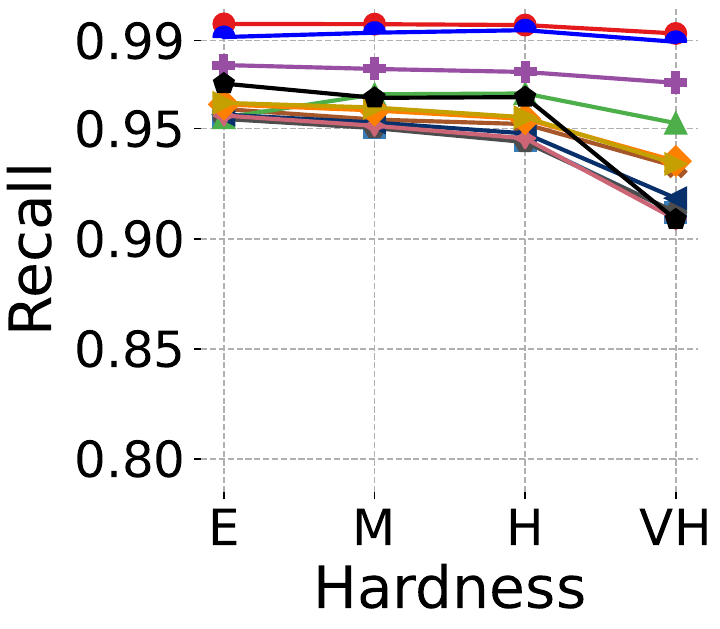}
            \caption{GLOVE1M, $R_t{=}0.95$}
        \end{subfigure}%
        \hfill
        \begin{subfigure}[t]{0.32\linewidth}
            \centering
            \includegraphics[width=\textwidth]{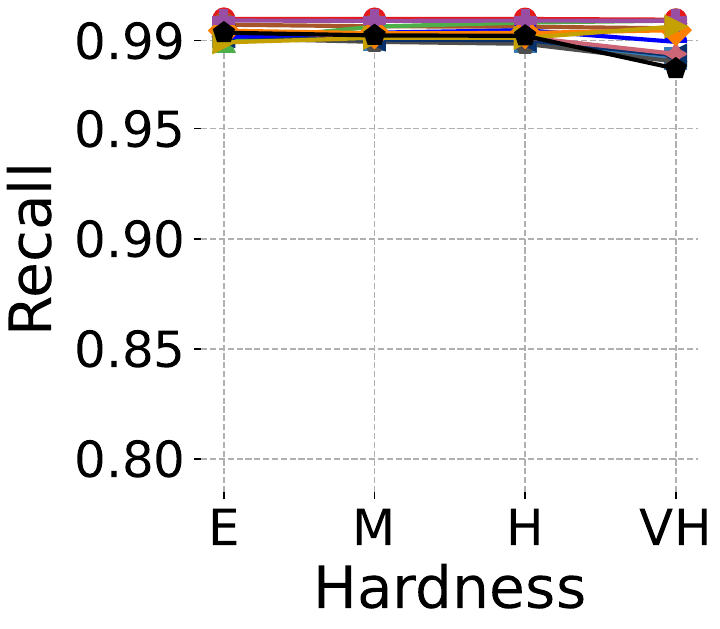}
            \caption{GLOVE1M, $R_t{=}0.99$}
        \end{subfigure}
        \vspace{-0.3cm}
        \caption{IVF Recall v.~hardness ($k{=}100$; $R_t \in \{0.90, 0.95, 0.99\}$)}
        \label{fig:recall-vs-hardness-ivf}
    \end{minipage}
\end{figure*}

\subsubsection{Result Quality for Varying Query Hardness}
We now study method performance on workloads of increasing query hardness.
Methods are set up using the original training and validation queries and evaluated on the easy (E), medium (M), hard (H), and very hard (VH) workloads without reconfiguration.
We evaluate DEEP10M and GLOVE1M for $k=100$ and $R_t\in\{0.90,0.95,0.99\}$.
Results for other configurations are similar and available in our supplementary material~\cite{endorsuppl}.

The average recall results for HNSW methods are presented in Figure~\ref{fig:recall-vs-hardness-hnsw}(a--c for DEEP10M, d--f for GLOVE1M).
We also report here pairs of (recall deviation from the target, ratio of queries under the
recall target RQUT), averaged across recall targets for some methods.
All methods maintain stable result quality across E and M queries, but most exhibit performance degradation on H and VH queries.
On DEEP10M, DARTH+LB, ANNiE-q, and DARTH+ are the most stable methods.
For H queries, DARTH+LB achieves (0.029, 0.068), ANNiE-q (0.025, 0.107), and DARTH+ (0.003, 0.278).
ANNiE-s falls slightly below the target recall by 0.006 but exhibits elevated RQUT meaning around 45\% of its queries are below the target.
REM and PiP perform the worst, with recall deviations of 0.030 and 0.053 and RQUT values of 0.614 and 0.729, respectively.
For VH queries, DARTH+LB achieves (0.040, 0.012), followed by DARTH+ (0.026, 0.094).
ANNiE-q remains close to the target recall with recall deviation/RQUT of (0.006, 0.404), while ANNiE-s exhibits considerably lower quality (0.053, 0.788).
LAET, REM, and PiP perform the worst, achieving (0.155, 0.974), (0.241, 0.997), and (0.263, 0.997), respectively.

On GLOVE1M, DARTH+LB, LAET, and ANNiE-q are the most stable methods.
For H queries, DARTH+LB achieves (0.022, 0.062), LAET (0.017, 0.053), and ANNiE-q (0.016, 0.122), with LAET achieving the lowest RQUT.
Ada-Ef and DARTH+ remain close to the target but exhibit higher RQUT, achieving (0.004, 0.278) and (0, 0.322), respectively.
PiP, REM, and ANNiE-s fall below the target, achieving (0.004, 0.394), (0.008, 0.459), and (0.008, 0.521).
For VH queries, DARTH+LB (0.019, 0.530) and LAET (0.020, 0.525) remain the most stable.
ANNiE-q and Ada-Ef achieve (0.034, 0.787) and (0.037, 0.786), while DARTH+ exhibits a larger negative deviation but lower RQUT (0.053, 0.745).
ANNiE-s, PiP, and REM perform the worst, achieving (0.070, 0.964), (0.082, 0.972), and (0.117, 0.990), respectively.

The IVF results are presented in Figure~\ref{fig:recall-vs-hardness-ivf}(a--c for DEEP10M, d--f for GLOVE1M).
On DEEP10M, most of the methods are unstable (with the exception of the DARTH+ variants, PCE-IVFPQ, SPANN and Quake) on H and VH queries across the $R_t$, even some falling below average recall on E and M queries.
On H queries, DARTH+LB achieves the lowest RQUT (0.034, 0.035), followed by PCE-IVFPQ (0.023, 0.129), SPANN (0.022, 0.129), and Quake (0.021, 0.142).
DARTH+ (0.009, 0.228) and QBAT (0.004, 0.289) remain closer to the target but exhibit higher RQUT.
LAET (0.009, 0.384) and Auncel (0.010, 0.434) fall slightly below the target, while ConANN (0.044, 0.623), PatienceEE (0.048, 0.639), REM (0.063, 0.677), and LIRA (0.081, 0.464) exhibit larger deviations.
For VH queries, SPANN (0.047, 0.007) and Quake (0.046, 0.001) achieve remarkably low RQUT, followed by DARTH+LB (0.025, 0.085) and DARTH+ (0.016, 0.154).
PCE-IVFPQ remains close to the target (0.008, 0.260), but exhibits higher RQUT.
LAET (0.017, 0.432), QBAT (0.050, 0.716), and Auncel (0.075, 0.876) exhibit progressively lower quality.
PatienceEE (0.209, 0.984), ConANN (0.226, 0.993), REM (0.303, 0.996), and LIRA (0.765, 0.998) perform the worst.

On GLOVE1M, Quake, DARTH+LB, and Auncel are the most stable IVF methods.
For H queries, Quake achieves (0.049, 0), followed by DARTH+LB (0.024, 0.042) and Auncel (0.023, 0.134).
SPANN (0.015, 0.178) and LAET (0.011, 0.185) also exceed the target, while DARTH+ (0.003, 0.285) and LIRA (0.002, 0.280) remain close to it but exhibit higher RQUT.
PatienceEE (0.002, 0.367), PCE-IVFPQ (0.002, 0.387), QBAT (0.003, 0.378), ConANN (0.006, 0.426), and REM (0.007, 0.448) fall slightly below the target.
For VH queries, Quake maintains the lowest RQUT (0.044, 0.001), followed by DARTH+LB (0.015, 0.128) and Auncel (0.004, 0.227), with the latter remaining particularly close to the target.
LAET (0.006, 0.351), DARTH+ (0.015, 0.484), and LIRA (0.021, 0.473) fall below the target, followed by PatienceEE (0.025, 0.530) and PCE-IVFPQ (0.031, 0.730).
ConANN, QBAT, and REM fall below the target by 0.038, exhibiting RQUT values of 0.763, 0.743, and 0.783, respectively.
Interestingly, SPANN exhibits the largest negative deviation (0.039) and a low RQUT of 0.348.

\subsubsection{Scalability Study}
\begin{figure*}
    \begin{minipage}[t]{0.99\textwidth}
        \centering
        \includegraphics[width=0.80\textwidth]{figures/plots/methods_legend_indexHNSW.pdf}

        \begin{subfigure}[t]{0.16\textwidth}
            \centering
            \includegraphics[width=\textwidth]{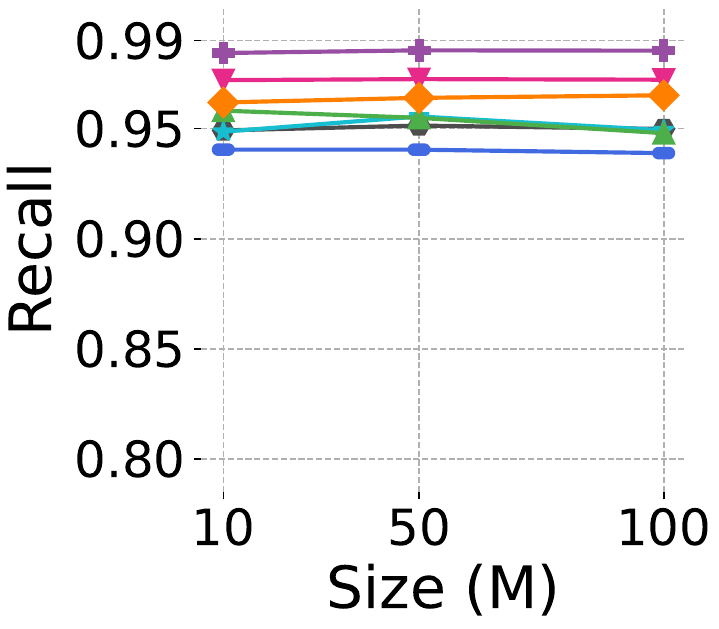}
            \caption{DEEP, Recall}
        \end{subfigure}
        \hfill
        \begin{subfigure}[t]{0.16\textwidth}
            \centering
            \includegraphics[width=\textwidth]{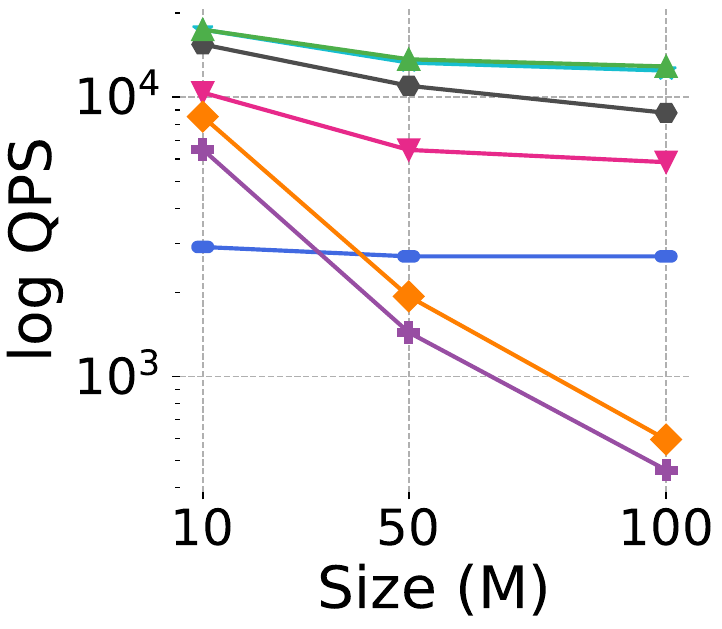}
            \caption{DEEP, QPS}
        \end{subfigure}
        \hfill
        \begin{subfigure}[t]{0.16\textwidth}
            \centering
            \includegraphics[width=\textwidth]{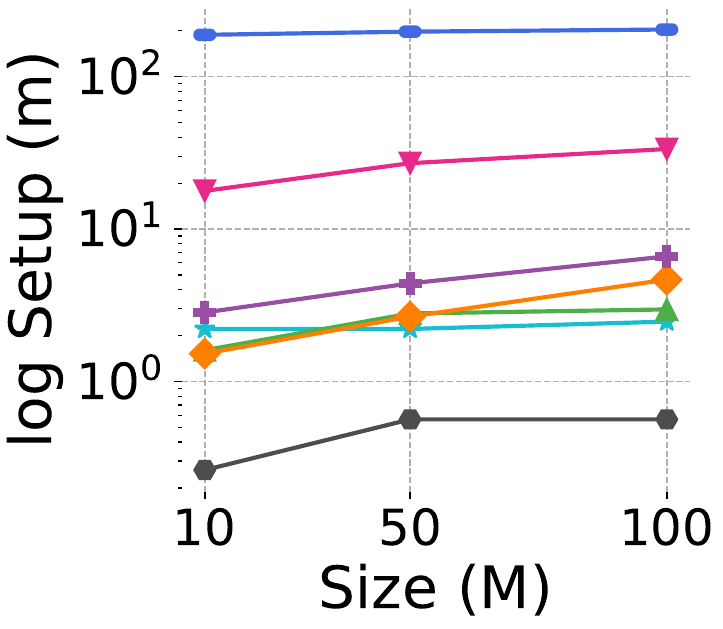}
            \caption{DEEP, Setup}
        \end{subfigure}
        \hfill
        \begin{subfigure}[t]{0.16\textwidth}
            \centering
            \includegraphics[width=\textwidth]{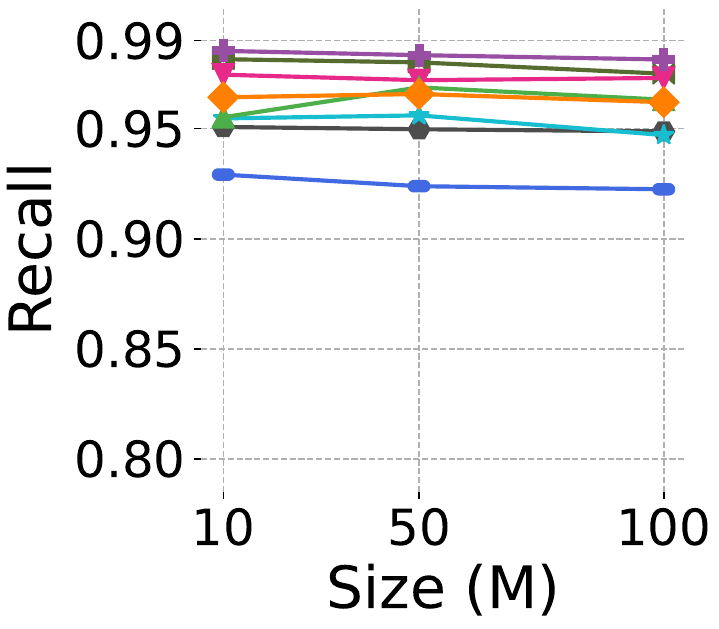}
            \caption{T2I, Recall}
        \end{subfigure}
        \hfill
        \begin{subfigure}[t]{0.16\textwidth}
            \centering
            \includegraphics[width=\textwidth]{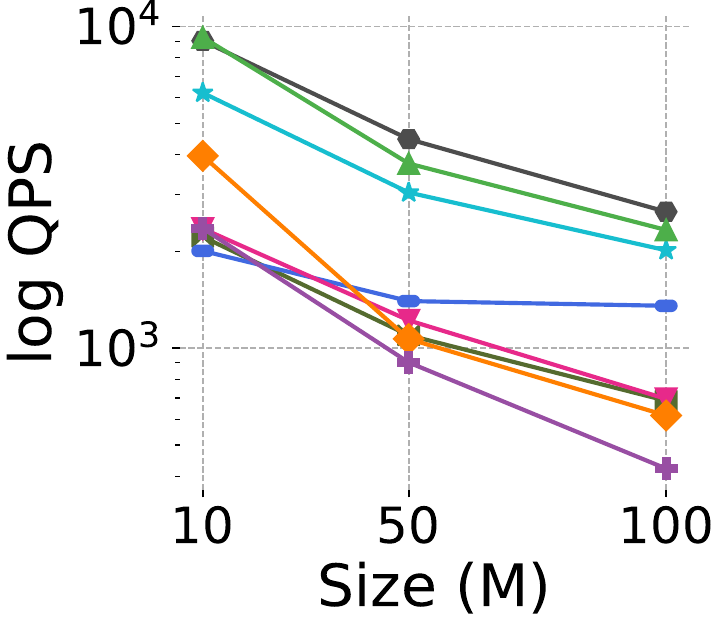}
            \caption{T2I, QPS}
        \end{subfigure}
        \hfill
        \begin{subfigure}[t]{0.16\textwidth}
            \centering
            \includegraphics[width=\textwidth]{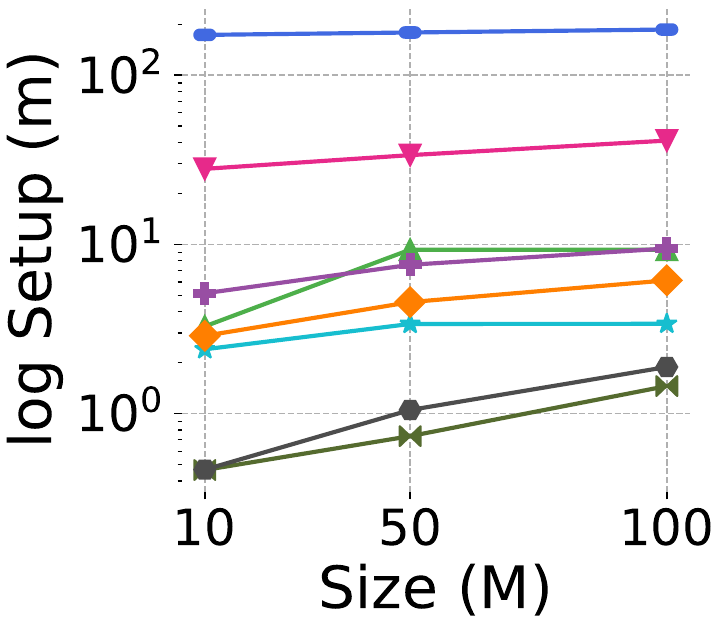}
            \caption{T2I, Setup}
        \end{subfigure}
    \vspace{-0.3cm}
    \caption{Scalability across dataset size on HNSW ($k{=}100$, $R_t{=}0.95$).}
    \label{fig:scalability-hnsw}
    \end{minipage}

    \medskip

    \begin{minipage}[t]{0.99\textwidth}
        \centering
        \includegraphics[width=0.83\textwidth]{figures/plots/methods_legend_indexIVF.pdf}

        \begin{subfigure}[t]{0.16\textwidth}
            \centering
            \includegraphics[width=\textwidth]{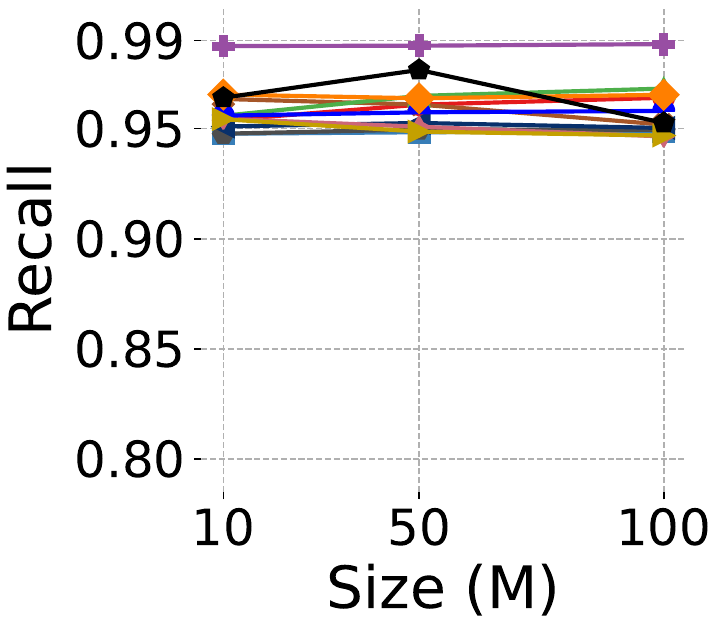}
            \caption{DEEP, Recall}
        \end{subfigure}
        \hfill
        \begin{subfigure}[t]{0.16\textwidth}
            \centering
            \includegraphics[width=\textwidth]{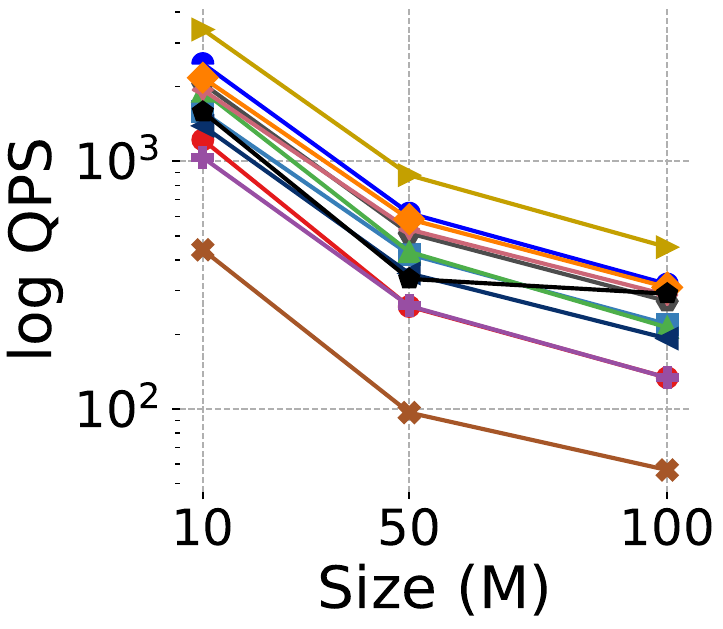}
            \caption{DEEP, QPS}
        \end{subfigure}
        \hfill
        \begin{subfigure}[t]{0.16\textwidth}
            \centering
            \includegraphics[width=\textwidth]{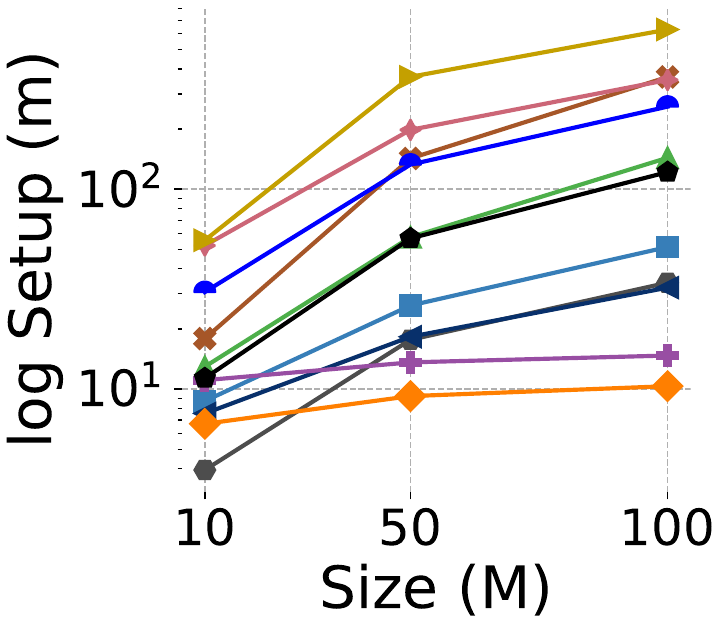}
            \caption{DEEP, Setup}
        \end{subfigure}
        \hfill
        \begin{subfigure}[t]{0.16\textwidth}
            \centering
            \includegraphics[width=\textwidth]{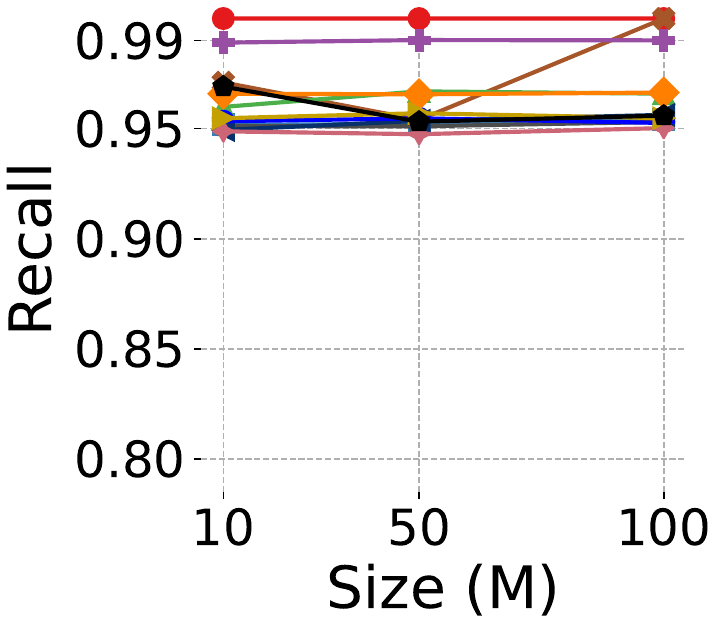}
            \caption{T2I, Recall}
        \end{subfigure}
        \hfill
        \begin{subfigure}[t]{0.16\textwidth}
            \centering
            \includegraphics[width=\textwidth]{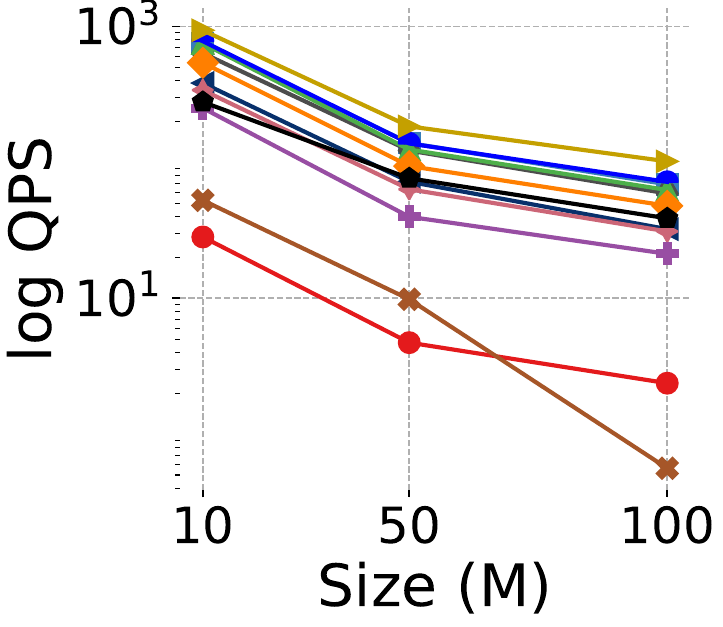}
            \caption{T2I, QPS}
        \end{subfigure}
        \hfill
        \begin{subfigure}[t]{0.16\textwidth}
            \centering
            \includegraphics[width=\textwidth]{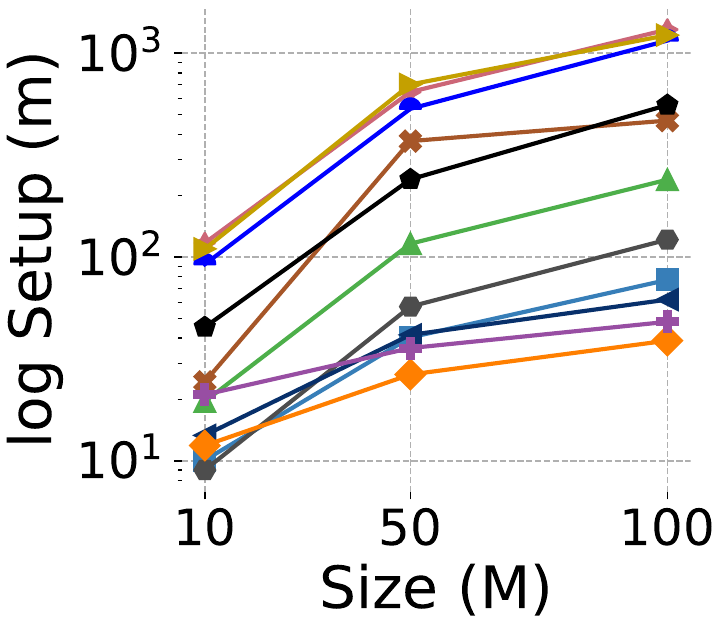}
            \caption{T2I, Setup}
        \end{subfigure}
    \vspace{-0.3cm}
    \caption{Scalability across dataset size on IVF ($k{=}100$, $R_t{=}0.95$).}
    \label{fig:scalability-ivf}
    \end{minipage}
\end{figure*}

Figures~\ref{fig:scalability-hnsw} and~\ref{fig:scalability-ivf} report recall, QPS, and setup time on DEEP and T2I across dataset sizes of 10M, 50M, and 100M.
Recall and QPS are reported for $k=100$ and $R_t=0.95$, setup includes all configurations, while we report comparison ratios of 100M to 10M.

On DEEP with HNSW, recall remains stable, with the largest span observed for LAET (0.010).
REM achieves 15{,}440, 10{,}978, and 8{,}783 QPS at 10M, 50M, and 100M, respectively.
ANNiE-s maintains 2{,}700--2{,}900 QPS ($0.93\times$), while DARTH+ and DARTH+LB decrease to 595 and 462 QPS ($0.07\times$).
At 100M, REM, PiP, LAET, DARTH+, and DARTH+LB require approximately 0.6--7 min for setup.
ANNiE-s's estimated setup time increases from 188 to 204 min.

On T2I with HNSW, recall spans range from 0.002 (REM and ANNiE-q) to 0.014 (LAET).
ANNiE-q and DARTH+LB remain above the target (0.972--0.974 and 0.981--0.985), while ANNiE-s remains below it (0.922--0.929).
QPS decreases for all methods, with ANNiE-s, DARTH+, and DARTH+LB retaining $0.68\times$, $0.16\times$, and $0.18\times$ their 10M throughput, respectively.
At 100M, REM, LAET, and PiP achieve 2{,}655, 2{,}330, and 2{,}015 QPS, compared to 617 for DARTH+ and 422 for DARTH+LB.
REM and PiP require approximately 2 and 3 min for setup, while the times are 41 and 186 min for ANNiE-q and ANNiE-s.

For IVF on DEEP, recall varies by at most 0.024 (SPANN).
DARTH+LB maintains approximately 0.988 recall, while ConANN and REM remain close to the target (0.948--0.950).
QPS decreases across methods, with SPANN retaining $0.18\times$ its 10M throughput, and LAET and Quake retaining $0.11\times$.
At 100M, PatienceEE leads with 450 QPS, followed by Auncel (320) and DARTH+ (310), while LIRA achieves 57 QPS.
Setup costs also increase across methods, with DARTH+ and DARTH+LB requiring 10 and 15 min, compared to 365 for LIRA and 630 for PatienceEE.
With a fixed partition count, larger datasets produce longer IVF lists, increasing search and setup costs depending on each method's search effort and setup procedure.
DARTH+ variants sample training traces more sparsely at 100M, maintaining approximately the same number of samples per query as at 10M, so model-training costs do not increase with dataset size.

On T2I with IVF, Quake maintains 1.000 recall, while DARTH+ and DARTH+LB remain near 0.966 and 0.990.
LIRA exhibits the largest recall span (0.046), increasing from 0.954 at 50M to 1.000 at 100M, where it scans all partitions and achieves approximately 1 QPS.
Quake similarly achieves only 2 QPS at 100M despite its high recall.
SPANN and PatienceEE retain the largest fractions of their 10M throughput ($0.14\times$ and $0.11\times$), with PatienceEE also achieving the highest QPS at 100M (102).
Setup times at 100M range from 39 and 48 min for DARTH+ and DARTH+LB to 1{,}227 and 1{,}308 min for PatienceEE and QBAT, due the increased cost of scanning longer IVF lists during training and tuning.

\subsubsection{Implementation Backends}
ENDOR implements all methods on FAISS-HNSW and FAISS-IVF for fair comparisons using a common backend.
Although most methods already use FAISS, ANNiE and Ada-Ef provide hnswlib-based implementations~\cite{annieRepo,adaefRepo,hnswlib}, with the Ada-Ef repository also providing a C++ port of PiP.
We compare these implementations against ENDOR's FAISS-based versions, providing the full results in our supplementary material~\cite{endorsuppl}.
Both backends achieve very similar result quality but differ in QPS, setup time, and memory usage.
Compared to hnswlib, FAISS-based PiP achieves 31\% higher QPS, 46\% faster setup, and 57\% and 59\% lower setup and search memory, respectively.
Ada-Ef achieves 19\% higher QPS but 20\% slower setup, and 61\% and 58\% lower memory usage.
ANNiE-q achieves 4.3\% higher QPS, 17\% slower setup, and 5.4\% and 46\% lower memory usage, while ANNiE-s achieves 17\% higher QPS, 23\% slower setup, and 6.7\% and 18\% lower memory usage, respectively.
Overall, FAISS maintains comparable result quality and QPS while reducing memory usage.
We attribute these differences to both low-level implementation specifics (e.g., different underlying data structures despite similar algorithmic designs) and the characteristics of each early termination method.

\vspace{-0.5cm}
\subsection{Takeaways and Open Problems}

\subsubsection{Best Performers}
\begin{figure}[tb]
    \centering
    \includegraphics[width=0.9\linewidth]{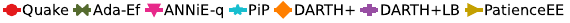}

    \begin{subfigure}[t]{0.49\linewidth}
        \centering
        \includegraphics[width=\linewidth]{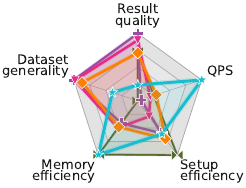}
        \caption{HNSW}
        \label{fig:recommendation-hnsw}
    \end{subfigure}
    \hfill
    \begin{subfigure}[t]{0.49\linewidth}
        \centering
        \includegraphics[width=\linewidth]{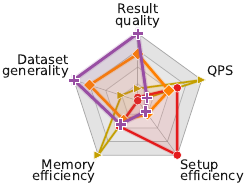}
        \caption{IVF}
        \label{fig:recommendation-ivf}
    \end{subfigure}
    \vspace{-0.4cm}
    \caption{Takeaway comparison of ENDOR's methods.}
    \vspace{-0.4cm}
    \label{fig:recommendation-map}
\end{figure}

Figure~\ref{fig:recommendation-map} summarizes our insights for HNSW and IVF through five pillars: result quality, QPS, setup efficiency, memory efficiency, and dataset generality.
Result quality combines RecW1\%, RQUT, RecDev, and RDE across default and hardness-aware workloads, while generality captures robustness across distance measures and dataset sizes (10M--100M).
Scores incorporate all recall targets and values of $k$, are averaged across datasets, and normalized per pillar, with the best method on the outer ring and the worst at the center.
We include methods excelling in at least one pillar; full maps are available in our supplementary material~\cite{endorsuppl}.

On HNSW, the methods that stand out are DARTH+, DARTH+LB, Ada-Ef, ANNiE-q, and PiP.
DARTH+ variants achieve excellent result quality and generalization across datasets and distance measures by directly predicting recall rather than proxies, learning the relationship between search state and achieved recall.
DARTH+LB further improves result quality through conservative lower-bound predictions, at the expense of QPS.
Both variants require model training and additional memory for their predictors during search.
Ada-Ef achieves the best setup efficiency, relying on few training queries without extensive tuning, and high result quality by mapping query hardness scores to $efSearch$ values (although its scoring mechanism does not support L2).
ANNiE-q achieves high result quality and generalization by incorporating graph-specific hardness through structural features in its predictor model, with quantile regression making budget estimation more conservative.
These benefits come at the expense of QPS, setup time, and memory efficiency.
Finally, PiP achieves high QPS and excellent memory efficiency through minimal changes to HNSW search, but exhibits relatively low result quality and poor generalization, while its patience parameters require extensive tuning.

Results on IVF lead to similar insights, with DARTH+ variants, PatienceEE, and Quake standing out.
PatienceEE, PiP's patience-based counterpart for IVF, achieves excellent QPS and memory efficiency, but suffers from extensive tuning requirements and poor result quality.
Quake achieves excellent setup efficiency, requiring virtually no tuning or training, but its premature termination contributes to both high QPS and low result quality, failing to meet accuracy targets.
Finally, DARTH+ variants exhibit similar trade-offs as in HNSW, achieving excellent result quality and generalization across datasets at the expense of heavier training requirements and lower QPS.

Overall, method-specific memory overheads are generally modest relative to index size, particularly for the best-performing methods, while setup is a one-time deployment cost amortized across subsequent queries.
Focusing on dataset generality, result quality, and QPS, the methods that stand out across HNSW and IVF are ANNiE-q, PiP, PatienceEE, Ada-Ef, DARTH+, and DARTH+LB.

\subsubsection{Open Problems}
ENDOR's takeaways reveal open problems and promising research directions.
Hardness-aware budget-estimation methods (e.g., ANNiE-q and Ada-Ef) achieve good result quality but primarily target $k$-NN graphs, motivating their extension to IVF and Ada-Ef's extension to the popular L2 distance.
Geometry-based methods, such as Quake, show potential due to their minimal setup requirements but require improved termination mechanisms.
Work in these directions could lead to significant advances in the field.
Another promising direction is declarative recall for filtered ANNS~\cite{lu2026depth,chronis2025filteredtutorial}, where, to the best of our knowledge, VADER~\cite{chatzakis2026vader}, which builds on DARTH+, is the only method natively supporting such a feature.

\section{Conclusions}
\label{sec:conclusion}
We present ENDOR, the first systematic benchmark and evaluation pipeline for declarative recall methods in ANNS, providing insights into their performance across datasets and configurations.
We open-source ENDOR, with the goal to become the standard reference for evaluating early termination methods, a practical tool for selecting methods on new datasets based on deployment requirements, and an evidence-based guide for future work in this area.

\begin{acks}
Work supported by EU Horizon project DataGEMS ($101188416$).
Manos Chatzakis is supported with a PhD  Scholarship from the Onassis Foundation.
We thank Azedine Mani, Head of the IT team (UFR Mathématiques et Informatique, Université Paris Cité), for his pivotal role in creating and making available computational resources essential to this work.
Numerical computations were performed using the SCAPAD/DANTE platform of IPGP.
\end{acks}

\bibliographystyle{ACM-Reference-Format}
\bibliography{references}

\end{document}